\documentclass[a4paper,twocolumn,10pt]{quantumarticle}
\pdfoutput=1
\usepackage[T1]{fontenc}
\usepackage{amsmath,amssymb,amsfonts}
\usepackage{graphicx}
\usepackage{tikz}
\usepackage{accents}
\usetikzlibrary{calc,decorations.pathreplacing}
\graphicspath{{figures/}}
\usepackage{hyperref}
\usepackage{braket}
\usepackage[numbers,sort&compress]{natbib}
\DeclareRobustCommand\openone{\leavevmode\hbox{\small1\normalsize\kern-.33em1}}
\newenvironment{ruledtabular}{\par\centering\begin{minipage}{\linewidth}\centering\hrule\vspace{1.5pt}\hrule\vspace{3pt}}{\vspace{3pt}\hrule\vspace{1.5pt}\hrule\end{minipage}\par}

\usetikzlibrary{decorations.markings,arrows.meta}

\newcommand{\regsum}{\mathop{\accentset{\resizebox{1.4\width}{0.8\height}{$\sim$}}{\sum}}}

\newcommand{\Tr}{\operatorname{Tr}}
\newcommand{\Var}{\operatorname{Var}}
\newcommand{\E}{\mathbb{E}}
\newcommand{\Dch}{\sigma_{\rm diag}}%

\definecolor{cStab}{HTML}{1f6fb2}
\definecolor{cCliff}{HTML}{c2185b}
\definecolor{cGauss}{HTML}{d1622b}
\definecolor{cProd}{HTML}{0097a7}
\definecolor{cMPS}{HTML}{b8860b}
\definecolor{cZbal}{HTML}{37474f}
\definecolor{cZrnd}{HTML}{8d6e63}
\newcommand{\lsw}[2][line width=1.6pt]{\tikz[baseline=-0.6ex]\draw[#2,#1] (0,0)--(0.42,0);}

\usepackage[normalem]{ulem}

\makeatletter
\renewcommand*\section{\@startsection{section}{1}{\z@}{-3.5ex \@plus -1ex \@minus -.2ex}{2.3ex \@plus.2ex}{\normalfont\Large\sffamily\raggedright}}
\renewcommand*\subsection{\@startsection{subsection}{2}{\z@}{-3.25ex\@plus -1ex \@minus -.2ex}{1.5ex \@plus .2ex}{\normalfont\large\sffamily\raggedright}}
\renewcommand*\subsubsection{\@startsection{subsubsection}{3}{\z@}{-3.25ex\@plus -1ex \@minus -.2ex}{1.5ex \@plus .2ex}{\normalfont\normalsize\sffamily\raggedright}}
\makeatother

\begin{document}

\title{The Steep Approach to Haar: Resource flows of typical superpositions}

\author{Graham Kells}
\affiliation{Department of Physics, Science Building, Maynooth
University, Maynooth, Co. Kildare W23 F2H6, Ireland}
\affiliation{Hamilton Institute, Eolas Building, Maynooth University, Maynooth, Co. Kildare W23 A3HY, Ireland}
\affiliation{Dublin Institute for Advanced Studies, School of
Theoretical Physics, 10 Burlington Road, Dublin, Co. Dublin D04 C932, Ireland}
\affiliation{Rinn Quantum National Research Centre, Ireland}

\author{Damien Quinn}
\affiliation{Department of Physics, Science Building, Maynooth
University, Maynooth, Co. Kildare W23 F2H6, Ireland}

\author{Joshuah T. Heath}
\affiliation{Department of Physics, Science Building, Maynooth
University, Maynooth, Co. Kildare W23 F2H6, Ireland}
\affiliation{Hamilton Institute, Eolas Building, Maynooth University, Maynooth, Co. Kildare W23 A3HY, Ireland}

\author{Andrew Urilyon}
\affiliation{Department of Physics, Science Building, Maynooth
University, Maynooth, Co. Kildare W23 F2H6, Ireland}

\maketitle

\begin{abstract}
\noindent We develop a general framework that describes how quantum resources grow when random states are superposed.
We apply this framework to typical superpositions of three classes of states: product, stabilizer, and fermionic Gaussian states.
From a few class-specific inputs, our framework yields growth laws for the standard resource measures of entanglement, non-stabilizerness, and fermionic non-Gaussianity. Whenever a resource grows, it does so logarithmically in the number of components, over a window determined by the properties of the ensemble. These growth laws place the three classes into a single three-dimensional resource volume, which similarly includes random matrix-product states with the bond dimension now acting as the resource "dial". To incorporate fermionic non-Gaussianity fully, we introduce the covariance R\'enyi entropy (CRE), a logarithmic counterpart of the fermionic antiflatness (FAF). Within the resource volume, the last bits of each class's own resource cost exponentially many components (or an exponential bond dimension) as the measure approaches its symmetry-restricted Haar value. The approach to Haar typicality is therefore steep for every class we consider.

\end{abstract}
\section{Introduction}
\label{sec:intro}

Specifying a generic state of $N$ qubits takes exponentially many amplitudes. However, some classes of states are characterized by polynomially many parameters, and these states can be simulated efficiently on a classical computer. For example, stabilizer states are determined by the $N$ generators of their stabilizer groups~\cite{gottesman1997,AaronsonGottesman2004}, fermionic Gaussian states by their covariance matrices~\cite{Valiant2002,TerhalDiVincenzo2002,BravyiPhysRevA2005}, and matrix-product states (MPS) by chains of matrices whose width $\chi$ (the {bond dimension}) caps the entanglement across every cut~\cite{Schollwock2011}. For each class, there is a property which can be viewed as a necessary (but not necessarily sufficient) resource for universal quantum computation~\cite{Nielsen2006May,Plesch2011Mar,Aaronson2016Jul,Hu2020Sep,Whitfield2022Jan}: non-stabilizerness or \emph{stabilizer magic}~\cite{Gottesman1998Jul,Bravyi2005Feb,Veitch2014Jan,Howard2017Mar,leone2022,Projansky2024Aug}, fermionic non-Gaussianity or \emph{fermionic magic}~\cite{Hebenstreit2019May,Projansky2024Aug,DiasQuantum2024,Sierant2026Jan}, and \emph{entanglement}~\cite{HorodeckiRMP2009}. These three enumerated properties can therefore be understood as a metric for the corresponding resources available to each class. Free states, for a given class, are characterized as having zero class-specific resource, but can be quite rich in the resource metric for other classes~\cite{Page1993Aug,leone2022,Collura_2026}. Superposition is the natural "resource dial" for all three classes, as an $m$-component superposition of free states $\ket{\Psi_m}=\sum_{i=1}^m \lambda_i\ket{\psi_i}$ is, generically, free in none of the resource metrics~\cite{Goldstein2006Feb,Reimann2007Oct,Wilde2017Feb,TypicalEntanglement}.

\begin{figure}[t!]
\centering
\hspace*{0.06\columnwidth}\includegraphics[width=0.79\columnwidth]{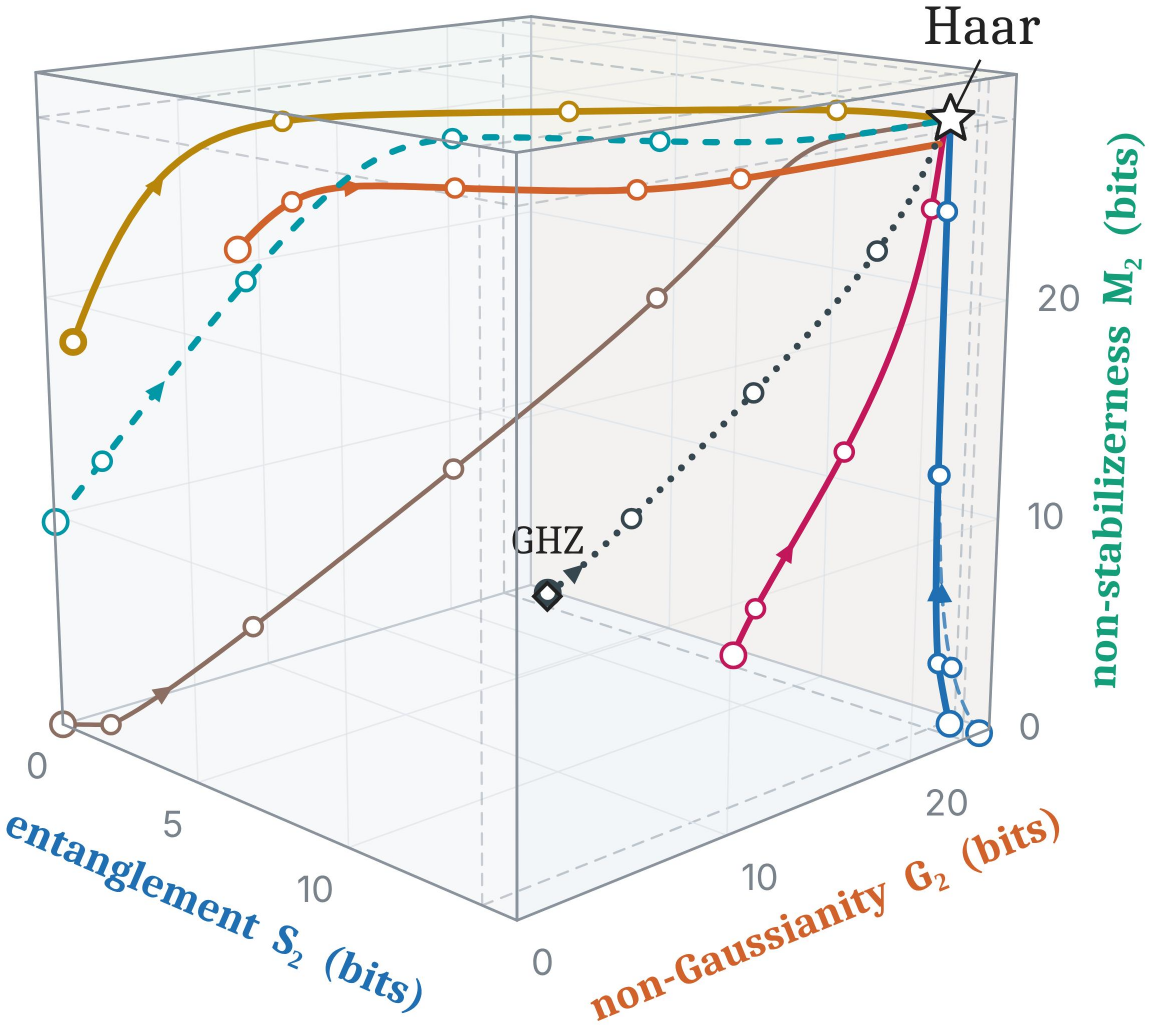}\\[3pt]
{\scriptsize\setlength{\tabcolsep}{0pt}
\begin{tabular*}{\linewidth}{@{\extracolsep{\fill}}l@{\;}l l@{\;}l@{}}
\lsw{cStab} & generic stabilizer ($m$) & \lsw{cCliff} & reduced-rank stabilizer ($m$)\\
\lsw[dashed,line width=0.9pt]{cStab} & max-EE stabilizer ($m$) & \lsw{cGauss} & Gaussian ($m$)\\
\lsw[line width=1.6pt,dash pattern=on 2.6pt off 2.2pt]{cProd} & product ($m$) & \lsw{cMPS} & random MPS ($\chi$)\\
\lsw{cZrnd} & $Z$-basis, random ($m$) & \lsw[line width=1.8pt,line cap=round,dash pattern=on 0pt off 3.2pt]{cZbal} & $Z$-basis, balanced ($m$)\\
\end{tabular*}}
\caption{The resource volume for $N=30$ qubits. The entanglement $S_2$, non-stabilizerness $M_2$, and fermionic non-Gaussianity $G_2$ each end at its Haar value (denoted by a star). Every curve is a superposition of random free (i.e., resourceless) components. Each line follows the resource as the number of components $m$ in the superposition grows. The only exception are random matrix-product states, where the resource line follows the bond dimension $\chi$. The large open circles denote $m=1$, the small open circles mark $m$ (or $\chi$) at $2,16,256,$ and $4096$, and dashed lines on the faces mark the Haar values.
}
\label{fig:cube}
\end{figure}

In this paper, we introduce a single general construction  for characterizing the growth laws of each resource measure along superpositions of several well-known free classes. The construction splits the witness defining each measure into a Haar floor and an excess that is diluted with increasing components in the superposition. Using the number of components $m$ as a common dial, we can render the resource measure's growth as curves in a resource volume (see Fig.~\ref{fig:cube}). This puts the classes on a common footing and shows the resource flow each class takes towards Haar typicality, which is near-maximal in every measure and a proxy for quantum advantage~\cite{Page1993Aug,Iaconis2021Feb,leone2022,Sierant2026Jan}. We also outline how a similar structure underlies random MPS, where the bond dimension acts as the dial. This allows us to place MPS in the same resource volume. Their purity~\cite{haferkamp2021} and non-stabilizerness~\cite{chen2024rmps,lami2025cmps} have been computed with transfer matrices, and their fermionic antiflatness by sampling~\cite{Sierant2026Jan}. In App.~\ref{app:mps_tm} we recount these results within a common framework, in which the splitting of the leading eigenvalues plays the part of the diluted excess, and derive in closed form, for long chains, the exponent $\beta_1=2$ with which the fermionic deficit closes.

Our construction for typical superpositions starts from the observation that every standard resource measure (non-stabilizerness, fermionic non-Gaussianity, and entanglement) can be written as the logarithm of a witness that is a sum of $k$-th powers of expectation values over a set of strings. For random free components~\cite{Smith2006Dec,Koenig2014Dec,Struchalin2021Jan,Magan2016Jan,BoutinPRR2021,Bhattacharjee2021Dec,bhk,Yu2023Jan,swietek2026onebody,Turkeshi2026Sep}, the mean witness splits into a Haar floor, set by the fixed strings and the cross terms between components,
and the excess of a single component, which the superposition dilutes by $m^{1-k}$ at equal weights.  While the diluted excess dominates, the measure climbs as $(k-1)\log_2m$ bits. The $\log_2m$ scaling law for entanglement of random sub-maximally entangled components~\cite{TypicalEntanglement} is an example of the $k=2$ case, while the $3\log_2m$ scaling law for the stabilizer R\'enyi entropy of random stabilizer components~\cite{Heath2026} is an example of the $k=4$ case. As we will see, the fermionic measure follows a $k=2$ law.

The established measures of fermionic non-Gaussianity, such as the fermionic antiflatness (FAF)~\cite{Sierant2026Jan}, are linear in the purity of the one-particle covariance matrix, whereas the entanglement and non-stabilizerness measures are logarithms of their witnesses. {Because the superposition dilutes an excess that is exponential in the system size only polynomially in $m$}, a linear measure saturates after polynomially many components (see Fig.~\ref{fig:third}(a)).  We therefore introduce the \emph{covariance R\'enyi entropy} $G_2$ (CRE), the logarithm of the covariance purity offset by its Haar floor, in analogy with the stabilizer R\'enyi entropy (SRE).  It vanishes for Gaussian states, and grows as the logarithm of the number of Gaussian terms for superpositions of random Gaussian states. As the CRE is built solely from the one-body data, it shares the general limitations of other covariance-based measures~\cite{Sierant2026Jan,Tarabunga2026cov,Coffman2025,Gupta2026}.

Fig.~\ref{fig:cube} shows the resulting resource flows in the \emph{resource volume}. This volume is the cube spanned by the entanglement entropy $S_2$, the stabilizer R\'enyi entropy $M_2$, and the covariance R\'enyi entropy $G_2$. Each flow starts on the face where its class is free: $M_2=0$ for superpositions of stabilizer states and $G_2=0$ for superpositions of Gaussian states. All flows end close to the Haar corner, shown in the top right of Fig.~\ref{fig:cube}. On each axis the measure climbs as $(k-1)\log_2m$ for as long as the diluted excess of the witness stays above its Haar floor.

A random stabilizer state is almost maximally entangled, so its entanglement witness has essentially no excess to dilute and $S_2$ barely moves as the number of components in the superposition increases. Its non-stabilizer witness, in contrast, carries the maximal possible excess, and $M_2$ grows at slope three from zero toward its extensive Haar value ($\simeq N-2$), which is reached only with exponentially many components. A random Gaussian state is entangled at less than the maximal density, so $S_2$ and $G_2$ both climb at slope one ($k=2$), and again exponentially many components are needed to close the gap to their Haar values. The non-stabilizer witness of a Gaussian state lies only polynomially above the floor, so $M_2$ starts just $O(\log N)$ bits below its Haar value and closes this gap after polynomially many components.

The paper is organised as follows.  Section~\ref{sec:defs} defines the three measures and their witnesses.  Section~\ref{sec:dial} derives the growth law under superposition for the cases of entanglement, non-stabilizerness, and non-Gaussianity. Section~\ref{sec:volume} builds the resource volume from the laws, including the random-MPS curve.  Section~\ref{sec:outlook} discusses the results. Appendix~\ref{app:mps_tm} contains the random-MPS calculation, and Apps.~\ref{app:general_k}--\ref{app:products} the derivations behind Secs.~\ref{sec:dial} and~\ref{sec:volume}.

\section{The witnesses}
\label{sec:defs}
The three resource metrics discussed in this work are each defined by a witness. {The three witnesses share a common structure (see Table~\ref{tab:grid}), with each witness running from its maximal free value down to a Haar floor.} We work with $N$ qubits, or $N$ fermionic modes under the Jordan--Wigner mapping, with Hilbert-space dimension $D=2^N$ and local dimension $d=2$ unless otherwise stated. All measures are in bits. The \emph{Haar floor} of a witness is the value taken on the Haar ensemble, the \emph{Haar value} of a measure is the measure evaluated at that floor ($N-2$ generically for $M_2$, or $N-3$ in a definite-parity sector), and the \emph{ceiling} of a measure is its maximum. The ceiling of a measure lies above its Haar value.

\subsection{The entanglement witness}
For a pure state, the second R\'enyi entanglement entropy across a cut $A|B$
is\footnote{We measure the above in bits, where Ref.~\cite{TypicalEntanglement} writes the same quantity in nats.}:
\begin{equation}
S_2=-\log_2\Tr\rho_A^2,\qquad \rho_A=\Tr_B\ket\psi\!\bra\psi.
\label{eq:s2_def}
\end{equation}
 It vanishes if and only if the state is a product across the cut ({the free states of the entanglement resource theory~\cite{ChitambarGour2019}), and is invariant under local unitaries $U(D_A)\times U(D_B)$ (free operations).}
 A Haar-random state is fixed at the Page value $S_2\sim |A|-O(1)$, and a random MPS of bond dimension $\chi\gg1$ at the area-law value $S_2=\log_2\bigl(\chi d/(d{+}1)\bigr)$~\cite{TypicalEntanglement,haferkamp2021}.

\begin{figure}[t]
\centering
\includegraphics[width=\columnwidth]{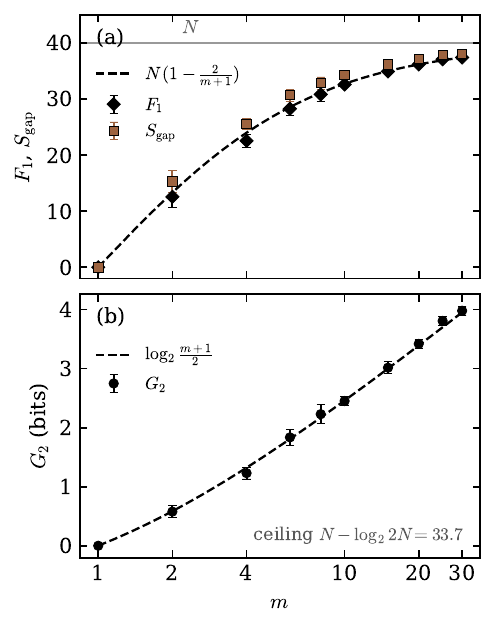}
\caption{The fermionic resource flow for an $m$-component superposition of Slater determinants, with $N=40$, half-filling, and random-coefficient weights. (a)~Two linear measures of fermionic non-Gaussianity: the first fermionic antiflatness $F_1=N-\sum_\nu\varepsilon_\nu^2$ and the gap entropy $S_{\rm gap}=\sum_\nu h_2\bigl(\frac{1+\varepsilon_\nu}{2}\bigr)$, where $h_2$ is the binary entropy and $\epsilon_{\nu}\in [0,1]$ are the magnitudes of the covariance matrix's paired eigenvalues. The former follows the parameter-free form $F_1=N(1-\tfrac2{m+1})$, and both measures approach their maximum $N$ to within $7\%$ at $m=30$. (b)~$G_2$ [Eq.~\eqref{eq:G}] of the same states increases with a slope of approximately one (fitted $1.03$) and is still far below its ceiling $N-\log_2(2N)$.}
\label{fig:third}
\end{figure}

\subsection{The non-stabilizer witness}

We measure non-stabilizerness by the stabilizer R\'enyi entropy (SRE)~\cite{leone2022}, which at R\'enyi index $\alpha=2$ is
\begin{subequations}
\begin{equation}
M_2(|\psi\rangle)=N-\log_2W_{\rm stab}(|\psi\rangle)
\end{equation}
\begin{equation}
W_{\rm stab}(|\psi\rangle)=\sum_{P\in\mathbb P_N}\langle \psi| P|\psi\rangle^4
\label{eq:sre_def}
\end{equation}
\end{subequations}
where $\mathbb P_N=\{\openone,X,Y,Z\}^{\otimes N}$ is the set of the $4^N$ Pauli (equivalently Majorana) strings on $N$ sites, and the non-stabilizer witness is the summed \emph{fourth moment} of the Pauli spectrum.
$M_2$ vanishes if and only if the state is a stabilizer state ($W_{\rm stab}=2^N$). The non-stabilizer witness is blind to Clifford unitaries (which permute the Pauli strings up to a sign), and $M_2$ takes the Haar value $\log_2\![({D+3})/{4}]\approx N-2$ for typical states, or $N-3$ in a definite-parity sector~\cite{Heath2026}. The ceiling of $M_2$ lies about one bit higher, at $M_2\le\log_2[({D+1})/{2}]$~\cite{leone2022}.  A random Gaussian state sits within $O(\log_2 N)$ of the Haar value, $M_2\simeq N-\tfrac32\log_2N$~\cite{Collura_2026,Heath2026,Turkeshi2026Sep}, which follows from a random-matrix description of such states~\cite{bhk}.

\subsection{The non-Gaussian witness}
The one-body data of a fermionic state is encoded into the Majorana covariance matrix,
\begin{equation}
M_{ij}=\tfrac{\mathrm i}{2}\braket{[\gamma_i,\gamma_j]}=\braket{\mathrm{i}\gamma_i\gamma_j}
\qquad(i\neq j),
\label{eq:cov_def}
\end{equation}
a real antisymmetric $2N\times2N$ matrix.  An orthogonal rotation of the Majorana basis separates it into a direct sum of $2\times2$ blocks with entries $\pm\varepsilon_\nu$, where $\varepsilon_\nu\in[0,1]$ (App.~\ref{app:cov_purity}).
For a state with fixed particle number, $\varepsilon_\nu=|1-2\lambda_\nu|$, in terms of occupation eigenvalues $\lambda_\nu$.  A pure state is Gaussian if and only if \emph{every} mode is pure, i.e. $\varepsilon_\nu=1$ for all $\nu$.

From the single-particle spectrum, we may define the \emph{covariance purity}, given by
\begin{equation}
\langle\varepsilon^2\rangle\equiv\frac1N\sum_{\nu}\varepsilon_\nu^2
=\frac{1}{N}\sum_{i<j}\braket{\mathrm{i}\gamma_i\gamma_j}^2
\in[0,1],
\label{eq:wferm_def}
\end{equation}
{The two forms of the above are given by $\Tr[M^{\!\top}\!M]/2N$ evaluated in the {canonical basis} and in the Majorana basis (App.~\ref{app:cov_purity}). This quantity is equal to one if and only if the state is Gaussian, and is blind to the free (Gaussian) unitaries, which only rotate $M\mapsto OMO^{\!\top}$.}%

The most studied measure of this spectrum is the fermionic antiflatness (FAF)~\cite{Sierant2026Jan,swietek2026onebody,Tarabunga2026cov}, given by $F_n=N-\tfrac12\Tr[(M^{\!\top}\!M)^n]$.  At $n=1$, this quantity is given by $F_1=N(1-\langle\varepsilon^2\rangle)=\sum_\nu(1-\varepsilon_\nu^2)$, the sum of the purity deficits of the modes, which vanishes on a Gaussian state and is exponentially close to $N$ on a Haar state.  The FAF is also the fermionic entropy of Ref.~\cite{LeoneBittel2026}, where it is proved to be a strong pure-state Gaussian monotone.

For the covariance purity the witness is a sum of squares over the $N(2N{-}1)$ Majorana bilinears
\begin{equation}
W_{\rm ferm}\equiv\sum_{i<j}\braket{\mathrm{i}\gamma_i\gamma_j}^2
=\sum_\nu\varepsilon_\nu^2=N\langle\varepsilon^2\rangle .
\label{eq:sigferm_def}
\end{equation}
In a Gaussian state, $W_{\rm ferm} = N$ is the number of bilinears carrying $\braket{\mathrm{i}\gamma_i\gamma_j}=\pm1$ in its canonical basis, just as $W_{\rm stab}=D$ counts the group elements of a stabilizer state. The witness falls to $0$ on a \emph{covariance-free} state, one whose covariance matrix vanishes, $M=0$. A generic stabilizer state is covariance-free, since its stabilizer group generically contains no Majorana bilinear (App.~\ref{app:stab_faf}), and so, at half filling, are the maximally antiflat states of Ref.~\cite{Gupta2026}, which are equal superpositions of Slater determinants with disjoint supports at fixed particle number. The GHZ state of Sec.~\ref{sec:ghz} is a covariance-free stabilizer state without fixed particle number.
Under Haar averaging every bilinear carries the weight $1/(D{+}1)$, so the floor is the string count times this weight (App.~\ref{app:step_ferm}):
\begin{equation}
\E_{\rm Haar}W_{\rm ferm}=\frac{N(2N{-}1)}{D{+}1}\simeq\frac{N(2N{-}1)}{D} ,
\label{eq:ferm_floor}
\end{equation}
Note that the fermionic floor is exponentially small in $N$, whereas the Pauli floors are of order one (i.e., $W_{\rm stab} \to 4$).

The non-stabilizerness is the logarithm of its witness measured from the free value, $M_2=\log_2(D/W_{\rm stab})$.  The same logarithm of the fermionic witness, $\log_2(N/W_{\rm ferm})=-\log_2\langle\varepsilon^2\rangle$, diverges on covariance-free states (App.~\ref{app:stab_faf}).
Adding the Haar floor of Eq.~\eqref{eq:ferm_floor} as an offset to \emph{both} the free reference and the witness removes the divergence and defines the \emph{covariance R\'enyi entropy} (CRE),
\begin{equation}
\begin{split}
G_2&\equiv\log_2\frac{N+N(2N{-}1)/D}{W_{\rm ferm}+N(2N{-}1)/D}\\
&=-\log_2\frac{\langle\varepsilon^2\rangle+(2N{-}1)/D}{1+(2N{-}1)/D}\\
&\equiv -\log_2\frac1N \regsum_{\nu}\varepsilon_\nu^2 ,\\
\regsum_\nu\varepsilon_\nu^2&\equiv\frac{\sum_\nu\varepsilon_\nu^2+N(2N{-}1)/D}{1+(2N{-}1)/D} .
\end{split}
\label{eq:G}
\end{equation}
The regularized sum adds the Haar floor to the sum of squares while keeping its free value at $N$. The CRE is thus minus the logarithm of the mean purity of the modes, regulated by the Haar weight $(2N{-}1)/D$ so that it stays finite on covariance-free states. Since $\log_2[1+(2N{-}1)/D]=O(N/D)$, it equals $-\log_2[\langle\varepsilon^2\rangle+(2N{-}1)/D]$ up to an exponentially small shift.

The three resource metrics now share one form: namely, the negative logarithm of a witness, which is identified as the properly normalized $k$-th moment:
\begin{subequations}
\begin{equation}
S_2=-\log_2\Tr\rho_A^2,
\end{equation}
\begin{equation}
M_2=-\log_2\frac1D\sum_P\braket{P}^4,
\end{equation}
\begin{equation}
G_2=-\log_2\frac1N\regsum_\nu\varepsilon_\nu^2.
\label{eq:three_renyi}
\end{equation}
\end{subequations}
We identify $W_{\textrm{ferm}}$ as the unregularized, or equivalently unnormalized, non-Gaussian witness. The normalized moments inside the logarithms of Eq.~\eqref{eq:three_renyi} equal one on the free states. Note that, on a covariance-free state ($W_{\rm ferm}=0$) the regulated form stays finite, with
\begin{equation}
G_2\le G_2^{\rm stab}=\log_2\frac{D+2N{-}1}{2N{-}1}\approx
N-\log_2 2N
\label{eq:G_ceiling}
\end{equation}
at the ceiling. A Haar state at $W_{\rm ferm}\simeq N(2N{-}1)/D$ sits one bit below the ceiling, so a generic stabilizer state is \emph{more} non-Gaussian than a Haar state, whose covariance is small, but nonzero.

\begin{table*}[t]
\caption{The three resource theories of simulable states as one construction. For each resource, the free group leaves invariant a witness $W$, the sum of the $k$-th powers of the expectation values of the strings in the string set $\mathbb S$. $W$ takes its maximal value ($D_A$, $D$, $N$) on the free states and falls to the Haar floor of Eq.~\eqref{eq:floors}; the measures $S_2$, $M_2$ and $G_2$ are the logarithms of $W$ measured from its free value (regulated by the Haar floor for $G_2$).}
\label{tab:grid}
\begin{ruledtabular}
\begin{tabular}{lccc}
 & entanglement & non-stabilizerness & fermionic non-Gaussianity \\
\hline
free states & product across $A|B$ & stabilizer & Gaussian \\
free group & $U(D_A)\times U(D_{\bar A})$ & Clifford & Gaussian $O(2N)$ \\
power $k$ & $2$ & $4$ & $2$ \\
string set $\mathbb S$ & $4^{|A|}$ Paulis on $A$ & $4^N$ Paulis & $N(2N{-}1)$ Majorana bilinears \\
witness $W$ & $D_A\Tr\rho_A^2$ & $\sum_P\langle P\rangle^4$
 & $\sum_{i<j}\langle\mathrm{i}\gamma_i\gamma_j\rangle^2=N\langle\varepsilon^2\rangle$ \\
\end{tabular}
\end{ruledtabular}
\end{table*}

\section{The superposition dial}
\label{sec:dial}

\subsection{General form for the resource witness}

Our goal is to describe how the resources of random states grow with the number of components in a superposition. We take a superposition $\ket{\Psi_m}=\sum_a \lambda_a\ket{\psi_a}$ of components drawn independently from the free ensemble, with $\lambda_a=e^{i\varphi_a}\sqrt{p_a}$, weights $p_a\ge0$ with $\sum_ap_a=1$, and independent uniform phases $\varphi_a$.  The weights enter through their norms $\|p\|_l=\bigl(\sum_ap_a^l\bigr)^{1/l}$, with $\|p\|_k^k=\sum_ap_a^k$.
At equal weights $\|p\|_l^k=m^{k/l-k}$, so that $\|p\|_k^k=m^{1-k}$.  For a single Hermitian string $O$ of the string set $\mathbb S$ of Table~\ref{tab:grid} ($O^2=\openone$) the expectation splits into two channels,

\begin{align}
   \braket{O}_{\Psi_m}\equiv \langle \Psi|O|\Psi\rangle&=\underbrace{\sum_a p_a X_a}_{\sigma_{\rm diag}}+\underbrace{\sum_{a\neq b}\lambda_a^*\lambda_b X_{ab}}_{\sigma_{\rm off}}\label{eq:channels3}
\end{align}
where we follow the notation of Ref.~\cite{Heath2026}, with $X_a=\braket{\psi_a|O|\psi_a}$ and $X_{ab}=\braket{\psi_a|O|\psi_b}$, and call the two terms the diagonal and off-diagonal channels.

The phase average keeps a term only when its bra and ket labels agree as multisets. We write $\E$ for the combined average over the phases and the free ensemble, with a subscript when only one of the two is meant, and $\langle W\rangle\equiv\E\,W$. For convenience we normalize the weights, $\sum_ap_a=1$, rather than each realization.  The components are not orthogonal, so this leads to an average error of order $1/D$, which is also the accuracy of the other statements in this paper. The growth laws below are for the mean witness $\langle W\rangle$, and a measure quoted from them is the logarithm of that mean, the \emph{annealed} value, such as $N-\log_2\langle W_{\rm stab}\rangle$ for the non-stabilizerness.  Each measure is the negative of the logarithm of its witness up to a constant, so by Jensen's inequality the annealed value is a lower bound on the mean of the measure.

A \emph{fixed} string is a string in $\mathbb{S}$ with $\braket{O}=\pm1$ on every state of the family: namely, the identity, and, when every component lies in one symmetry sector, the symmetry operator (e.g., fermion parity for components of definite parity).  There are $n_{\rm fix}$ fixed strings, and the sector they define has dimension $D_{\rm sec}=D/n_{\rm fix}$. The remaining $|\widetilde{\mathbb S}|=|\mathbb S|-n_{\rm fix}$ strings form the \emph{filtered} string set $\widetilde{\mathbb S}$, which for the non-stabilizer witness is the filtered Pauli group $\widetilde{\mathbb P}_N$ of Ref.~\cite{Heath2026}.  On a filtered string, the diagonal correlator $X_a=\braket{\psi_a|O|\psi_a}$ is random over the free ensemble.

\begin{figure}[t]
\centering\resizebox{\columnwidth}{!}{\begin{tikzpicture}[
  dot/.style={circle,fill=black,inner sep=1.6pt},
  op/.style={draw,rounded corners=1.5pt,inner sep=3pt,font=\small},
  sch/.style={draw,fill=black!12,rounded corners=1.5pt,inner sep=3pt,font=\small},
  lb/.style={font=\small},
  sl/.style={font=\scriptsize},
  arc/.style={
    line width=0.85pt,
    postaction={
      decorate,
      decoration={
        markings,
        mark=at position 0.68 with {
          \arrow{
            Stealth[
              round,
              length=2.2mm,
              width=2mm
            ]
          }
        }
      }
    }
  },
  >=latex
]

\def\R{0.55}

\node[dot] (a1) at (0,\R) {};
\node[dot] (b1) at (0,-\R) {};

\node[above=5pt] at (a1) {$a$};
\node[below=5pt] at (b1) {$b$};

\draw[arc]
  (a1) arc[start angle=90,end angle=-90,radius=\R];

\draw[arc]
  (b1) arc[start angle=-90,end angle=-270,radius=\R];

\node at (0.95,0.25) {\normalsize $X_{ab}$};
\node at (-0.95,-0.25) {\normalsize $X_{ba}$};

\node[lb] at (1.75,0) {$=$};
\node[lb] (l1) at (2.6,0) {$\langle\psi_a|$};
\node[op] (o1) at (3.4,0) {$O$};
\node[op] (r1) at (4.5,0) {$\rho_b$};
\node[op] (o2) at (5.6,0) {$O$};
\node[lb] (k1) at (6.45,0) {$|\psi_a\rangle$};
\draw (l1)--(o1)--(r1)--(o2)--(k1);
\draw[->] (4.5,-0.42) -- (4.5,-1.08)
  node[midway,right=2pt,sl,align=left]
  {$\E_b$: free orbit\\$\Rightarrow$ Schur};
\node[lb] (l2) at (2.6,-1.55) {$\langle\psi_a|$};
\node[op] (o3) at (3.4,-1.55) {$O$};
\node[sch] (r2) at (4.5,-1.55) {$\Pi_{\rm sec}/D_{\rm sec}$};
\node[op] (o4) at (5.6,-1.55) {$O$};
\node[lb] (k2) at (6.45,-1.55) {$|\psi_a\rangle$};
\draw (l2)--(o3)--(r2)--(o4)--(k2);
\node[lb] at (7.35,-1.55) {$=\;v$};
\end{tikzpicture}}

\caption{The off diagonal-overlap average, Eq.~\eqref{eq:schur_pair}.  A matched cross pair fuses into $\braket{\psi_a|O\rho_bO|\psi_a}$, so the pair depends on component $b$ only through $\rho_b$.  Averaging over the free orbit replaces $\rho_b$ by $\E[\rho_b]$, which Schur's lemma fixes to $\Pi_{\rm sec}/D_{\rm sec}$, and $O^2=\openone$ leaves $v=1/D_{\rm sec}$ on every filtered string that acts within the sector, for every wavefunction class and every $m$. Summed over the string set, this flat value gives the Haar floor, Eq.~\eqref{eq:haarcount}.}
\label{fig:schur}
\end{figure}
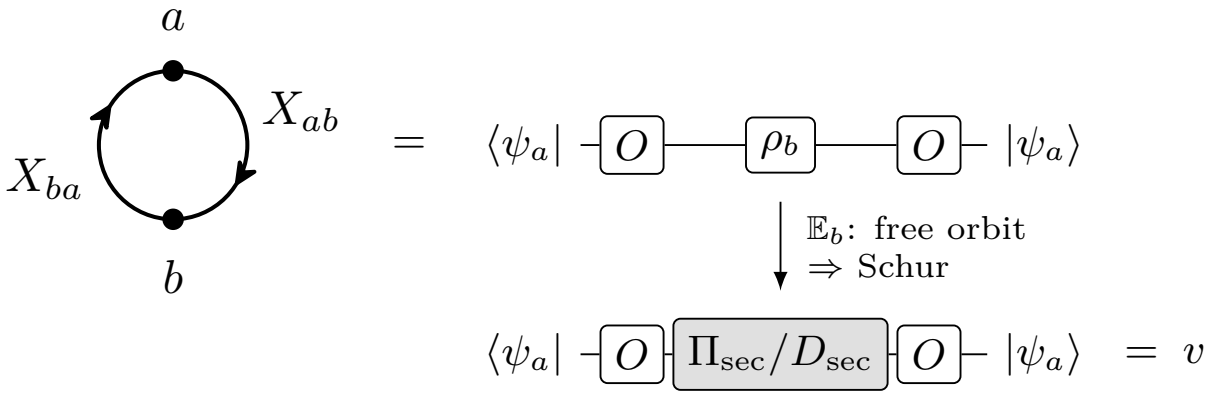

The free ensemble of each witness (Table~\ref{tab:grid}) is an orbit of the free group, so the average of a component over it, $\E\ket{\psi_b}\!\bra{\psi_b}$, commutes with every free unitary.  The group acts irreducibly on the sector the components occupy, and Schur's lemma~\cite{georgi,Serre,Etingof2009Jan} then fixes this average to $\Pi_{\rm sec}/D_{\rm sec}$, the sector projector divided by the sector dimension.  Tracing out $\bar A$ gives $\E\rho_b^A=\openone/D_A$. For every filtered string that acts within the sector and whatever was superposed, sandwiching with a string gives
\begin{equation}
\E_b\bigl|X_{ab}\bigr|^2
=\frac{\braket{\psi_a|O\,\Pi_{\rm sec}O|\psi_a}}{D_{\rm sec}}
=\frac1{D_{\rm sec}}\equiv v ,
\label{eq:schur_pair}
\end{equation}
since component $b$ enters $|X_{ab}|^2$ once as a ket and once as a bra and $O^2=\openone$ (Fig.~\ref{fig:schur}).  The same average gives $\mu_1=\Tr[O\,\Pi_{\rm sec}]/D_{\rm sec}=0$ on every filtered string, {\it including Majorana bilinears}.  In a definite-parity sector the group is irreducible only within the sector.
We emphasize that the above argument makes no reference to the Pauli group, and holds equally for the local unitaries on $A$, for the Clifford group, and for the Gaussian group $O(2N)$, and thus the same flat value $v$ enters all three witnesses.

Every witness of Table~\ref{tab:grid} is a sum $W=\sum_O\braket{O}^k$ over the state class' string set, so the growth law follows from the $k$-th moment of $\braket{O}$ in the superposition where $k=2$ or $4$. The growth of the metric depends on the components of the superposition through their diagonal moments $\mu_n$ and on the off-diagonal overlaps through the flat value $v$ (see App.~\ref{app:general_k} and Ref.~\cite{Heath2026}). We are therefore able to define a general form for the ensemble-averaged witness for an $m$-component superposition of typical states:
\begin{equation}
\langle W(m)\rangle\;=\{a-(b+c)\}\|p\|_k^k + b\|p\|_2^4 +c\label{eq:growth_law}
\end{equation}
where $b=0$ whenever $k=2$ and there is a remainder $O(n_{\rm fix}^22^{-N})$ at every order in $1/m$, which has been checked by exact enumeration. For $k=4$, $b$ is the part of the excess carried by the second moments $\mu_2$ of the single-component string expectations (Sec.~\ref{sec:mag_law}). The constant $a=\langle W(1)\rangle$ is the average witness for a single component in the superposition, and $c=W_{\rm Haar}$ is the Haar floor of Eq.~\eqref{eq:haarcount}, built from the cross-component string expectations. The excess $\Delta W\equiv a-c$ of a single component over the Haar floor carries all of the $m$-dependence.

Equation~\eqref{eq:growth_law} generalises the result of Ref.~\cite{Heath2026} to entanglement and non-Gaussianity. For the latter, the law holds for the unregulated witness $W_{\rm ferm}$. For each class of states, the floor $W_{\rm Haar}$ is the witness of Haar components. Beyond each fixed string (each of which contributes one), the filtered strings contribute the Gaussian value $(k-1)!!\,v^{k/2}$, and thus
\begin{equation}
W_{\rm Haar}\equiv n_{\rm fix}+(k-1)!!\,|\widetilde{\mathbb S}|\,v^{k/2} ,
\label{eq:haarcount}
\end{equation}
which on the full space, $v=1/D$, gives
\begin{equation}
\begin{aligned}
W_{\rm Haar}^{\rm ent}&=1+\frac{D_A^2-1}{D}\simeq1+\frac{D_A}{D_{\bar A}},\\
W_{\rm Haar}^{\rm stab}&=1+3\,\frac{D^2-1}{D^2}\simeq4,\\
W_{\rm Haar}^{\rm ferm}&=\frac{N(2N{-}1)}{D},
\end{aligned}
\label{eq:floors}
\end{equation}
In a definite-parity sector, where the parity string is fixed as well and $v=2/D$, the non-stabilizer floor becomes $8$ and the non-Gaussian floor doubles while the entanglement floor is unchanged (App.~\ref{app:floor}).

At equal weights the diluted excess meets the floor at
\begin{equation}
m^\ast=r^{-1/(k-1)},
\label{eq:crossover}
\end{equation}
with $r\equiv(W_{\rm Haar}+w_0)/\Delta W$, where $w_0=N(2N{-}1)/D$ is the regulator of Eq.~\eqref{eq:G} for the fermionic witness and $w_0=0$ for the other two, so the law needs components whose excess is large against the floor, $r\ll1$, which we call \emph{orthogonal for the witness}; at $k=4$ the coefficient $\Delta W-b$ takes the place of $\Delta W$.  Independent random states are always orthogonal as vectors, with overlaps of order $2^{-N/2}$, but the condition falls on the data each witness is built from, the reduced states, the Pauli spectrum or the covariance matrix, so the same pair of components can meet it for one witness and fail it for another.  On the measure, $\log_2(W^{\rm free}/W)$, the dilution of the excess is a climb of $(k-1)\log_2m$, or $2\log_2m$ where the $b$ term leads, which ends at the Haar value of the measure, below its ceiling (Sec.~\ref{sec:defs}).  The entanglement, non-stabilizerness and non-Gaussianity laws of Secs.~\ref{sec:ent_law}, \ref{sec:mag_law} and~\ref{sec:ferm_law} are its three cases.

\subsection{Entanglement of typical superpositions}
\label{sec:ent_law}

For the entanglement witness, $k=2$ and the strings are the Pauli strings on the cut $A$. Thus,

\begin{equation}
    W_{\rm ent}=\sum_{P\in\mathbb P_A}\braket{P}^2=D_A\Tr\rho_A^2,
\end{equation}
Recalling that $b=0$ for $k=2$, Eq.~\eqref{eq:growth_law} then reads
\begin{equation}
\langle W_{\rm ent}(m)\rangle=W_{\rm Haar}+\|p\|_2^2\,\Delta W
\label{eq:k2_mean}
\end{equation}
In terms of reduced states~\cite{TypicalEntanglement}, the witness is built from the \emph{self-overlaps} $\Tr(\rho_a^A)^2$, the purities of the components, and the \emph{cross-overlaps} $\Tr(\rho_a^A\rho_b^A)$ of different components. On the logarithmic scale, we write $\langle S_2(m)\rangle\equiv|A|-\log_2\langle W_{\rm ent}(m)\rangle$, and we denote $r=W_{\rm Haar}/\Delta W$. At equal weights Eq.~\eqref{eq:k2_mean} then gives
\begin{equation}
\begin{aligned}
\langle S_2(m)\rangle&=\langle S_2(1)\rangle+\log_2m-\log_2\frac{1+mr}{1+r}\\
&\simeq\langle S_2(1)\rangle+\log_2m\qquad(m\ll m^\ast=1/r),
\end{aligned}
\label{eq:s2_law}
\end{equation}
The condition $r\ll1$ is equivalent to \emph{two-sided orthogonality}~\cite{GourPRA2007,TypicalEntanglement}: both cross-overlaps of two independent components are small against their self-overlap (the mean purity $2^{-\langle S_2(1)\rangle}$), which holds whenever the entanglement density falls short of the maximal value $r\simeq2^{\langle S_2(1)\rangle-|A|}=e^{-c_\perp|A|}$. Here, $c_\perp=\ln2-s_2$ is the shortfall of the density $s_2$ (in nats per site), so the window $m^\ast=e^{c_\perp|A|}$ is exponential in $|A|$.  A maximally entangled component has $\Delta W\approx0$ and nothing to dilute, which is why random stabilizer components gain no entanglement.

\subsection{Non-stabilizerness of typical superpositions}
\label{sec:mag_law}

For the non-stabilizer witness~\cite{Heath2026}, the strings are the $4^N$ Pauli strings, $k=4$, and the Haar floor is $4n_{\rm fix}$, with $n_{\rm fix}=1$ on the full space and $2$ in a parity sector [Eq.~\eqref{eq:floors}].  The part of the excess that the second moments carry is $b=6(Q-2n_{\rm fix})$, with $Q=\sum_P\mu_2^2$ the class-dependent sum of squared second moments (App.~\ref{app:cumulants})~\cite{Heath2026}. At equal weights,
\begin{equation}
\langle W_{\rm stab}(m)\rangle=4 n_{\rm fix}+\frac{b}{m^2}+\frac{\Delta W-b}{m^3}
\label{eq:mag_law}
\end{equation}
where, for the non-stabilizer witness, the excess is given by $\Delta W=\langle W_{\rm stab}(1)\rangle-4n_{\rm fix}$.  A random stabilizer state has $\langle W_{\rm stab}(1)\rangle=2^N$ and, as a $3$-design~\cite{Webb2016,Zhu2017}, $b=-12/(2^N{+}1)=O(2^{-N})$~\cite{Heath2026}, and thus the SRE climbs at slope $3$ from zero over the exponential window $m^\ast=2^{(N-2)/3}$.  A random Gaussian state has $\langle W_{\rm stab}(1)\rangle\simeq\tfrac{\sqrt\pi}{4}N^{3/2}$ and $b\simeq6\sqrt{\pi N}$~\cite{bhk,Heath2026}, so its window is only polynomial, $m^\ast\to0.38\sqrt N$, and since $b$ is comparable to $\Delta W$ at accessible sizes the approach to the Haar value runs at slope $2$, the decay of the $b/m^2$ term~\cite{Heath2026}. A Haar component sits at the floor and has no excess. Note that, for computational-basis components, every component is a $\pm1$ eigenstate of the same $2^N$ $Z$-strings, $\mu_2=1$, and $b=6(2^N-2)$ outweighs the floor and the diluted excess. As such, $M_2=2\log_2m-\log_2\!\bigl(6-\tfrac5m\bigr)$, which is exact for equal weights of basis states with distinct pair sums~\cite{Heath2026}.  For the purity, the same components are maximally orthogonal, $c_\perp=\ln2$, and the entanglement law runs over its full window $2^{|A|}$.

\subsection{Fermionic non-Gaussianity of typical superpositions}
\label{sec:ferm_law}

For the non-Gaussian witness, the strings are the $N(2N{-}1)$ Majorana bilinears and $k=2$. Thus, there is no $b$ term and Eq.~\eqref{eq:growth_law} reads
\begin{equation}
\langle W_{\rm ferm}(m)\rangle=W_{\rm Haar}+\|p\|_2^2\,\Delta W ,
\label{eq:ferm_mdial}
\end{equation}
with $\Delta W=\langle W_{\rm ferm}(1)\rangle-W_{\rm Haar}$ (App.~\ref{app:step_ferm}).  Every Gaussian component sits at $W_{\rm ferm}=N$, and since a Gaussian state has a definite fermion parity we take the components of a superposition in one parity sector, where $W_{\rm Haar}=2N(2N{-}1)/D$ [Eq.~\eqref{eq:floors}] and $\Delta W=N-W_{\rm Haar}$. On the logarithmic scale and taking $\langle G_2(m)\rangle$ to be the value of Eq.~\eqref{eq:G} at $\langle W_{\rm ferm}(m)\rangle$ and $r=(W_{\rm Haar}+w_0)/\Delta W\simeq6N/2^N$, Eq.~\eqref{eq:ferm_mdial} for an equal-weight superposition yields
\begin{equation}
\begin{aligned}
\langle G_2(m)\rangle&=\log_2m-\log_2\frac{1+mr}{1+r}\\
&\simeq\log_2m\qquad(m\ll m^\ast=1/r\simeq2^N/6N),
\end{aligned}
\label{eq:g2_law}
\end{equation}
 The condition $r\ll1$ holds at every size, because the excess of a Gaussian component is the whole free value $N$ while the floor is exponentially small, so on this axis every Gaussian component is orthogonal for the witness.  Beyond $m^\ast$ the growth saturates at $\log_2[(1+r)/r]\simeq N-\log_26N$. This is the Haar value of $G_2$ in the parity sector, which is $\log_2\tfrac32$ bits below the full-space value $N-\log_24N$.

Slater determinants dilute in the same way as above, but towards a floor set by the filling:
\begin{equation}
\langle W_{\rm ferm}(m)\rangle=\|p\|_2^2\,N+\bigl(1-\|p\|_2^2\bigr)\,
N\Bigl(1-\frac{2n}{N}\Bigr)^{\!2}.
\label{eq:slater_mdial}
\end{equation}
The above is correct up to corrections of order $1/D_n$, with $D_n=\binom Nn$ (App.~\ref{app:slater}).  The particle number fixes the mean of each on-site bilinear to $2n/N-1$, and this mean survives the ensemble average and sets the floor, which is the sharp bound $F_1\le4n(N-n)/N$ on the antiflatness at fixed filling of Ref.~\cite{Gupta2026}, reached there by a flat one-body density matrix.  At half filling the floor vanishes to this order, and $G_2$ climbs at slope one as for generic Gaussian components [Fig.~\ref{fig:third}(b)].

Along the flows, $G_2$ counts the terms of the superposition.  For any weights Eq.~\eqref{eq:ferm_mdial} gives $\langle W_{\rm ferm}\rangle\ge\|p\|_2^2N\ge N/m$, so
\begin{equation}
G_2\;\le\;\log_2\frac{1+(2N{-}1)/D}{1/m}\;\simeq\;\log_2m ,
\label{eq:rank_track}
\end{equation}
with equality throughout the growth window at equal weights.  Because the superposition is itself a decomposition into $m$ Gaussian terms, the Gaussian rank $R_{\rm G}$ that prices Wick-based simulation~\cite{DiasQuantum2024} obeys $R_{\rm G}\le m\simeq2^{\langle G_2\rangle}$ along these flows.  Built from the one-body data alone, $G_2$ is not itself a simulation cost and gives no lower bound on the rank of an individual state (App.~\ref{app:grank}).  The linear measure $F_1=N-W_{\rm ferm}$ follows from the same laws (App.~\ref{app:linlog}): $\E F_1(m)=4(1-\|p\|_2^2)\,n(N-n)/N$ at filling $n$, which reproduces the result of Ref.~\cite{swietek2026onebody} for Dirichlet weights and extends it to any weight profile and any filling.  Like every linear measure it saturates after polynomially many components, where $G_2$ is still climbing [Fig.~\ref{fig:third}(b)].

\begin{table*}[t]
\caption{The growth laws behind the flows of Fig.~\ref{fig:cube}, one row per canonical class and one column per measure, with the window of the dial over which each law holds beneath it. All growth laws in $m$ are at equal weights. $\delta X\equiv X^{\rm Haar}-X$ is the deficit of a measure from its Haar value. Details are in the main text and Apps.~\ref{app:ratios}, \ref{app:mps}, and~\ref{app:beta}.
}
\label{tab:laws}
\begin{ruledtabular}
\footnotesize\setlength{\tabcolsep}{4pt}
\begin{tabular}{@{}llll@{}}
class (dial) & entanglement $S_2$ & non-stabilizerness $M_2$ & fermionic non-Gaussianity $G_2$ \\
\hline
stabilizer ($m$) & $\delta S=\frac{\Var(2^\delta)}{8\ln2}\|p\|_4^4$~\cite{TypicalEntanglement} & $2^{-M_2}-2^{-M_2^{\rm Haar}}\simeq\|p\|_4^4$~\cite{Heath2026} & $G_2=G_2^{\rm stab}-\log_2(2-\|p\|_2^2)$ \\
\quad\emph{window} & relaxes as $m^{-3}$ & $m\lesssim2^{(N-2)/3}$ & relaxes as $m^{-1}$ \\[3pt]
Gaussian ($m$) & $S_2(1)+\log_2m$~\cite{TypicalEntanglement} & $\delta M\simeq\log_2\bigl[1+\tfrac{b}{8m^2}\bigr]$ from $N-3$ & $\log_2m$ \\
\quad\emph{window} & $m\lesssim e^{c_\perp|A|}$ & $m\ge2$ & $m\lesssim2^N/6N$ \\[3pt]
product ($m$) & $\log_2m$ & $N\log_2\tfrac54+3\log_2m$ & $\log_2m+\log_2\tfrac{N}{N-1}$ \\
\quad\emph{window} & $m\lesssim2^{|A|}$ & $m\lesssim(6/5)^N/6$ & $m\lesssim2^N/4N$ \\[3pt]
random MPS ($\chi$) & $\log_2\frac{\chi d}{d+1}$~\cite{TypicalEntanglement,haferkamp2021} & $\delta M=\frac{9N}{4\ln2\,\chi^2}$~\cite{lami2025cmps} & $2\log_2\chi-\log_2\tfrac52$ \\
\quad\emph{window} & $\chi\ll d^{N/2}$ & $\chi\gtrsim\sqrt N$ & $\chi\lesssim\sqrt{5/(8N)}\,2^{N/2}$ \\
\end{tabular}
\end{ruledtabular}
\end{table*}

\section{The resource volume}
\label{sec:volume}

The resource triplet $(S_2,M_2,G_2)$ spans the volume of Fig.~\ref{fig:cube}, where they are used as coordinates. In Table~\ref{tab:laws} the combined entries for each row characterize a parametric curve corresponding to the specified class.  The remaining curves of Fig.~\ref{fig:cube}, the reduced-rank and maximum entanglement entropy (max-EE) stabilizer flows and the $Z$-basis flows, follow from laws given in Secs.~\ref{sec:plane} and~\ref{sec:ghz}.  The three laws of a row share the dial, so together they trace the flow of that class as the dial grows. For unequal weights the quadratic witnesses depend on $\|p\|_2^2$ whereas the non-stabilizerness depends on both $\|p\|_2^4$ and $\|p\|_4^4$. The independent random-coefficient ensemble of Fig.~\ref{fig:third} has $\E\|p\|_2^2=2/(m{+}1)$, with the fermionic non-Gaussianity climbing as $G_2=\log_2\frac{m+1}{2}$.

On every route the dial needed to reach the Haar value of the class's own resource is exponential in $N$: $m\simeq2^{(N-2)/3}$ for the SRE of stabilizer superpositions, $m\simeq2^N/6N$ for the CRE of Gaussian superpositions, $m\simeq2^{|A|}$ for the entanglement of product superpositions, and $\chi\simeq d^{|A|}$ for that of random MPS.
Only product components are deficient in all three resources at once, and the states at the exact zero of all three (the computational-basis products) are precisely the components that fail the condition of a small $r$ (Sec.~\ref{sec:mag_law}). All of the flows end at the Haar corner or, for the Gaussian flow, within a bit of it.  Section~\ref{sec:plane} derives the non-stabilizerness--entanglement plane, Sec.~\ref{sec:faces} the two faces containing the non-Gaussian axis, Sec.~\ref{sec:ghz} the flat-covariance corner, and Sec.~\ref{sec:mps} the random-MPS curve.

\subsection{Non-stabilizerness--entanglement plane}
\label{sec:plane}

\subsubsection{The superposition line}

The $S_2$ and $M_2$ laws of product components in Table~\ref{tab:laws} share the dial $m$. Eliminating it between the gains $\Delta X(m)\equiv X(m)-X(1)$ of the two measures yields the superposition line:
\begin{equation}
\Delta M_2(m)=3\,\Delta S_2(m),
\label{eq:slope3}
\end{equation}
The same line is followed by every sub-maximally entangled class whose non-stabilizer excess is a dominant fourth cumulant.
Gaussian components start at $S_2(1)\approx\tfrac12S_2^{\rm Haar}$ and $M_2(1)\simeq N-\tfrac32\log_2N$
(on the Gaussian Page curve of Ref.~\cite{bhk}), and round onto the parity-resolved Haar values ($N-3$ at definite parity and $N-2$ at mixed parity).
Superpositions of generic single-site product states, which are $\chi=1$ matrix-product states with $S_2(1)=0$ but $M_2(1)=N\log_2\tfrac54\approx0.32N$, climb at slope $3$ from the left edge within an exponential window, while products of single-qubit $T$-type magic states~\cite{Bravyi2005Feb}, each rotated by an independent random single-qubit Clifford, whose witness excess sits in second moments, climb at slope $2$. Both classes stay below the line $M_2=N\log_2\tfrac32+2S_2$ (App.~\ref{app:products}).  Reaching the Haar value $M_2=N-2$ below this line costs extensive entanglement, $S_2\ge[(1-\log_2\tfrac32)N-2]/2\approx0.21N$ bits.  Non-stabilizerness close to its Haar value at sub-extensive entanglement therefore stays out of reach of every superposition flow of Fig.~\ref{fig:cube}, while random MPS reach the Haar value (Sec.~\ref{sec:mps}).

\subsubsection{The anti-correlation contour}

\begin{figure*}[t]
\centering
\includegraphics[width=0.325\textwidth]{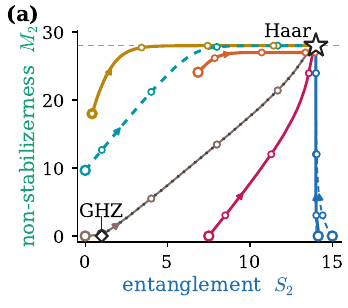}\hfill
\includegraphics[width=0.325\textwidth]{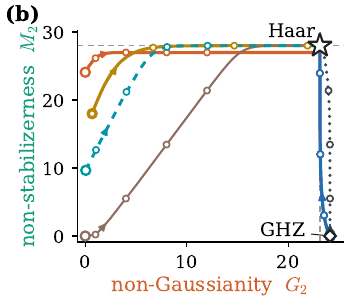}\hfill
\includegraphics[width=0.325\textwidth]{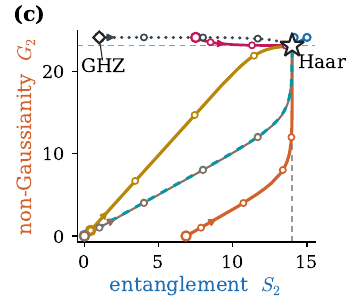}\\[3pt]
{\footnotesize\setlength{\tabcolsep}{0pt}
\begin{tabular*}{\linewidth}{@{\extracolsep{\fill}}l@{\;}l l@{\;}l l@{\;}l l@{\;}l@{}}
\lsw{cStab} & generic stabilizer ($m$) & \lsw[dashed,line width=0.9pt]{cStab} & max-EE stabilizer ($m$) & \lsw{cCliff} & reduced-rank stabilizer ($m$) & \lsw{cGauss} & Gaussian ($m$)\\
\lsw[line width=1.6pt,dash pattern=on 2.6pt off 2.2pt]{cProd} & product ($m$) & \lsw{cMPS} & random MPS ($\chi$) & \lsw{cZrnd} & $Z$-basis, random ($m$) & \lsw[line width=1.8pt,line cap=round,dash pattern=on 0pt off 3.2pt]{cZbal} & $Z$-basis, balanced ($m$)\\
\end{tabular*}}
\caption{The three faces of the resource volume of Fig.~\ref{fig:cube} ($N=30$, half cut, all axes in bits, colours and markers as in Fig.~\ref{fig:cube}).  (a)~The non-stabilizerness--entanglement plane (Secs.~\ref{sec:plane} and~\ref{sec:mps}).  The balanced and random $Z$-basis curves coincide on this face.  (b)~The non-stabilizerness--non-Gaussianity face and (c)~the entanglement--non-Gaussianity face (Secs.~\ref{sec:faces} and~\ref{sec:mps}).  On (c) the random $Z$-basis and product curves coincide.  The balanced $Z$-basis curve is dotted and the product curve dashed. The open diamonds are the GHZ state.}
\label{fig:faces}
\end{figure*}

The $S_2$ and $M_2$ laws of stabilizer components in Table~\ref{tab:laws} both carry $\|p\|_4^4$, and eliminating it gives the anti-correlation contour:
\begin{equation}
\delta S=\frac{\Var(2^\delta)}{8\ln2}\Bigl[2^{-M_2}-\frac{4}{D+3}\Bigr]
\;\xrightarrow{N\gg1}\;\frac{2^{-M_2}}{8\ln2}
\label{eq:contour}
\end{equation}
This is valid for every weight profile up to corrections of relative order $2^{-N}$, the subtracted term being of relative size $2^{M_2-M_2^{\rm Haar}}$. The contour is specific to near-maximally entangled stabilizer components, and a second stabilizer class (the max-EE superpositions) anti-correlates by a different mechanism. Whereas generic stabilizer superpositions are "pinned" by virtue of them forming a $3$-design\footnote{Because random stabilizers form a $3$-design, the ensemble-mean purity sits at the Haar value for every $m$. The only entanglement "motion" left over is the downward Jensen relaxation, which gives the exact, weight-profile-independent contour Eq.~\eqref{eq:contour}. The same diluting norm raises the non-stabilizerness and closes the Jensen gap.},
max-EE stabilizer superpositions are pinned instead by construction, since their components are conditioned to be maximally entangled. Their entanglement relaxation $\delta S=1-\log_2(2-\tfrac1m)$ is still exact, but for a different reason: namely, the unitarity of the connecting maps~\cite{TypicalEntanglement}.  $M_2=3\log_2m$ holds under max-EE conditioning with the filtered curve indistinguishable from the generic one while the entanglement relaxes from its maximum (verified by exact enumeration at $N\le12$), and eliminating $m$ between the two exact laws then gives the joint contour $\delta S=1-\log_2\!\bigl(2-2^{-M_2/3}\bigr)\approx2^{-M_2/3}/(2\ln2)$ of Fig.~\ref{fig:faces}(a).  In both cases, the anti-correlation is a feature of the maximally entangled starting point, since sub-maximal classes on the same plane are directly correlated [Eq.~\eqref{eq:slope3}].  The sign of the correlation along a resource flow is class-dependent, a counterpoint to more generic anti-correlation statements conditioned within the Haar ensemble~\cite{Iannotti2025}.

\subsection{The fermionic faces}
\label{sec:faces}

The same elimination gives the two faces that contain $G_2$ [Fig.~\ref{fig:faces}(b), (c)]. For Gaussian components the $S_2$ and $G_2$ growth laws of Table~\ref{tab:laws} share $\log_2m$, so
\begin{equation}
G_2=S_2-S_2(1)\qquad(\text{Gaussian components}),
\label{eq:gauss_SG}
\end{equation}
the slope-one line of Fig.~\ref{fig:faces}(c), valid while both laws climb, $m\lesssim e^{c_\perp|A|}$.  The growth law of non-stabilizerness gives $\delta M\simeq\log_2\bigl[1+\tfrac{b}{8}\,2^{-2G_2}\bigr]$, so on the non-stabilizerness--non-Gaussianity face the flow creeps just below the Haar value of $M_2$ while $G_2$ climbs, its deficit closing as $2^{-2G_2}$. For stabilizer components the $M_2$ and $G_2$ laws of Table~\ref{tab:laws} give, at equal weights,
\begin{equation}
G_2=G_2^{\rm stab}-\log_2\!\Bigl[2-\bigl(2^{-M_2}-2^{-M_2^{\rm Haar}}\bigr)^{1/3}\Bigr],
\label{eq:stab_GM}
\end{equation}
The two free edges of this face, the Gaussian flow close to the Haar value of $M_2$ and the stabilizer flow along the $G_2$ ceiling, meet near the Haar corner, where the flows end.  For product components all three laws of Table~\ref{tab:laws} share $\log_2m$, and thus
\begin{align}
G_2&=S_2+\log_2\tfrac{N}{N-1},\nonumber\\
M_2&=N\log_2\tfrac54+3G_2-3\log_2\tfrac{N}{N-1},
\label{eq:prod_faces}
\end{align}
within the smallest of the three windows: the product flow climbs all three coordinates at rates $1:3:1$ and leaves every face (Fig.~\ref{fig:cube}).  Random MPS add a curve to each face, with the bond dimension as the dial (Sec.~\ref{sec:mps}).

\subsection{The flat-covariance corner}
\label{sec:ghz}

The sharpest corner of the volume is the GHZ state built from the vacuum and the fully occupied state, $(\ket{0\cdots0}+\ket{1\cdots1})/\sqrt2$, a rank-$2$ superposition of two Gaussian, stabilizer components that are antipodal in filling.  Their one-body covariances cancel exactly when balanced, so the state is covariance-free and sits with one bit of entanglement, zero SRE, and maximal one-body non-Gaussianity (see Fig.~\ref{fig:faces}, open diamonds). At fixed filling $n$, the antiflatness is bounded by $F_1\le4n(N-n)/N$, with equality if and only if the one-body density matrix is flat~\cite{Gupta2026}. Superpositions of computational-basis states enter the fermionic axis only through the site magnetisations $\langle Z_x\rangle$ (App.~\ref{app:products}).  The GHZ pair also marks where the growth of the non-stabilizerness stops: whenever the relative phase of its two configurations is a multiple of $\pi/2$, they share everything that enters the non-stabilizer witness, resulting in a slope of $0$.

\subsection{The bond dial}
\label{sec:mps}

The number of components $m$ of Sec.~\ref{sec:dial} moves a state towards the Haar value by adding components.  The bond dimension $\chi$ of matrix-product states offers a second dial. The purity~\cite{haferkamp2021} and the non-stabilizerness~\cite{chen2024rmps,lami2025cmps} of random MPS have been computed by a site-by-site averaging of the tensors, carried out with Weingarten calculus and a transfer matrix over permutations of the copies, while the fermionic antiflatness was computed by sampling realizations, which gave the exponent $\beta_1=2$ numerically~\cite{Sierant2026Jan}.  Appendix~\ref{app:mps_tm} recounts the first two in one framework and with one set of conventions, the commutant template that also underlies the superposition laws, and brings the third into it.  In doing so, it shows where the Haar floor comes from, how the open and periodic chains differ, and how $\beta_1=2$ arises from a two-copy transfer matrix.  Here we quote the three laws and place the random-MPS curve in the volume beside the superposition flows. Throughout this section we take open boundary conditions.

For the bond dial the average over components is replaced by an average over the tensors of a random matrix-product state, drawn independently at each site as a Haar-random isometry~\cite{garnerone2010a,garnerone2010b,haferkamp2021}, while the witness itself remains unchanged.  Averaging over the tensors turns the witness into a product of small transfer matrices, one per site (App.~\ref{app:mps_T}).  For the non-stabilizerness, the transfer matrix has four unit eigenvalues, one for the identity and three for the ways of splitting the four copies into two pairs, and they reproduce the Haar floor $W_{\rm stab}\to4$ with the same count as the fixed string and the cross pairs of Eq.~\eqref{eq:haarcount}.  The splitting of these leading eigenvalues plays the part of the diluted excess, closing as $\chi$ grows.

The strings of the purity witness live solely on $A$, so its deficit comes from a single domain wall at the cut: the overlap of the fixed points of the two $2\times2$ transfer matrices at the cut gives the area law $S_2=\log_2\bigl(\chi d/(d{+}1)\bigr)$~\cite{TypicalEntanglement,haferkamp2021} (App.~\ref{app:mps_ent}), and the deficit is intensive.  The non-stabilizer and fermionic witnesses sum strings that sit at every site, so their deficits accumulate along the chain and are extensive, yielding
\begin{equation}
\delta M(\chi)=N\log_2\lambda_{\max}=\frac{9}{4\ln2}\,\frac{N}{\chi^2}+O(N\chi^{-4})
\label{eq:mps_deficit}
\end{equation}
for the Pauli moment~\cite{lami2025cmps}, and $\E\langle\varepsilon^2\rangle\simeq\tfrac52\chi^{-2}$ for the covariance purity (App.~\ref{app:beta}).

As the bond grows, random MPS close their fermionic deficit as $\delta F_1/N\propto\chi^{-\beta_1}$, with $\beta_1$ the exponent of Ref.~\cite{Sierant2026Jan} for the first-order antiflatness, so that $G_2\approx\beta_1\log_2\chi$.  Ref.~\cite{Sierant2026Jan} found $\beta_1=2$ numerically and traced it to a Majorana correlator that decays with a $\chi$-independent correlation length and has a prefactor $\propto\chi^{-2}$.  The two-copy transfer matrix of App.~\ref{app:beta} gives both in closed form: the correlator decays by $\lambda_Z=(2\chi^2-1)/(4\chi^2-1)\to\tfrac12$ per site, the prefactor is the weight $1/(2\chi^2+1)$ of the two end sites of the string, and summing it over the range of the bilinear gives $\E\langle\varepsilon^2\rangle=\tfrac52\chi^{-2}(1{+}O(\chi^{-2}))$, with the same power of $\chi$ as for non-stabilizerness, for long chains.

The projections of this curve onto the coordinate planes (Fig.~\ref{fig:faces}) follow by eliminating $\chi$ between pairs of laws of Table~\ref{tab:laws}.  Between the $S_2$ and $M_2$ laws the elimination gives the non-stabilizerness deficit as a function of the entanglement,
\begin{equation}
\delta M(S_2)\approx\frac{9}{4\ln2}\Bigl(\frac{d}{d+1}\Bigr)^2 N\,4^{-S_2},
\label{eq:mps_SM}
\end{equation}
in which $\delta M$ is the leading form $N\log_2\lambda_{\max}$ of Eq.~\eqref{eq:mps_deficit}. The curve of Fig.~\ref{fig:faces}(a) is computed on the open chain, and at large $\chi$ it follows Eq.~\eqref{eq:mps_SM} with $N-N_0$ in place of $N$, where $N_0\simeq\log_2\chi+\tfrac83$ is the offset of the open chain, Eq.~\eqref{eq:mps_open}. Between the $M_2$ and $G_2$ laws the same elimination gives $\delta M=\tfrac{9}{10\ln2}\,N\,2^{-G_2}\approx1.30\,N\,2^{-G_2}$ [Fig.~\ref{fig:faces}(b)], and between the $S_2$ and $G_2$ laws it gives $G_2=2S_2-0.152$ bits at $d=2$ [Fig.~\ref{fig:faces}(c)], whose slope is exactly two because the purity has one domain wall, a factor $\chi^{-1}$, where a bilinear has two endpoints, a factor $\chi^{-2}$.

Superpositions of random MPS follow the growth law of their components. A single random MPS has the excess $\Delta W\simeq4(\lambda_{\max}^{N-N_0}-1)$, so the climb $3\log_2m$ runs up to $m^\ast\simeq\lambda_{\max}^{(N-N_0)/3}$ and is visible only at small bond, where the single MPS is still far from the Haar value. The region of full non-stabilizerness at logarithmic entanglement, which random MPS reach and which none of the superposition flows of Fig.~\ref{fig:cube} converge to, is "cheap" for tensor networks despite its near-maximal non-stabilizerness, just as a maximally entangled stabilizer state at the Page value is "cheap" or free for Clifford simulation.

\section{Discussion and outlook}
\label{sec:outlook}

{We have shown that the standard measures of entanglement, non-stabilizerness, and fermionic non-Gaussianity share one construction: a witness that a random superposition splits into a Haar floor and an excess which the superposition dilutes. The growth laws that follow from this split place the canonical free classes in a single resource volume, and the same construction with the bond dimension as the dial places random MPS in the same volume.} Within the volume each class approaches the Haar corner along its own route, at a rate set by the power of its witness and for a window set by its excess.  Because each route buys its own resource at a fixed number of bits per doubling of the dial, while the Haar value of that resource is extensive, the last stretch of every route is steep. Random MPS reach full non-stabilizerness at logarithmic entanglement (a region that none of the superposition flows enters).

To place the fermionic axis on the same footing as the other two, we have introduced the covariance R\'enyi entropy $G_2$, the logarithm of the covariance witness offset by its Haar floor.  We find that it resolves the approach to the Haar value where the linear measure $F_1$ saturates, and that along the Gaussian flows $2^{G_2}$ counts the terms of the superposition.  Because it is built from the one-body data alone, however, it does not measure the Gaussian rank of an individual state: covariance-free states, such as the GHZ state and the maximally antiflat states of Ref.~\cite{Gupta2026}, sit at its ceiling with a rank as low as two.  Whether a superposition of $m$ random Gaussian states has a rank close to $m$ is a question we leave open.  At fixed $N$, $G_2$ orders states in the same way as $F_1$, a strong Gaussian monotone~\cite{LeoneBittel2026}, although the results presented here do not rest on monotonicity.

\section*{Acknowledgements}
We thank Ben Lehany-Fee, David Murtagh, Alessandro Romito, Joost Slingerland, and Daniel Martín Velázquez for useful discussions. G. K. acknowledges support from Maynooth University Network and Collaboration Support Fund. This publication has emanated from research
conducted with the financial support of Taighde Éireann– Research Ireland, under Grant No. 23/RC/12197 at Rinn Quantum. As of May 1st 2026, JTH has been funded by a Pathway Grant from Taighde \'Eireann--Research Ireland, and is employed by Maynooth University. Specifically, this publication has emanated from research conducted with the financial support of Taighde \'Eireann--Research Ireland, Grant Number 24/PATH-S/12630. AU was supported by Research Ireland under the grant 24/EPSRC/4006. DQ is supported by the Central Bank of Ireland’s internal Academic and Professional Training Scheme. For the purpose of Open Access, the authors have applied a CC BY public copyright licence to any Author Accepted Manuscript (AAM) version arising from this submission. The AAM will be available for free on the arXiv (a free distribution service and an open-access archive) upon completion of peer review. The original manuscript will also be available for free on the arXiv prior to completion of peer review.

{\it Author contributions}--
G.K.\ (lead): conceptualization, methodology and formal analysis, investigation, software and visualization, validation, writing (original draft), and supervision.\\
D.Q.: conceptualization, methodology and formal analysis, investigation (numerical results for superpositions of stabilizer states), validation, and writing (review and editing).\\
J.T.H.: conceptualization, methodology and formal analysis, investigation (numerical results for superpositions of free-fermion states), validation, and writing (review and editing).\\
A.U.: conceptualization, methodology and formal analysis, validation, and writing (review and editing).\\
All authors approved the final manuscript.

{\it AI Use Disclosure}-- Several versions of Claude Opus and Claude Fable (Anthropic) were used to assist with the literature search, the drafting and editing of the text, the checking and development of analytical calculations, the writing of numerical code, and the production of figures and diagrams. All suggestions, derivations, and code produced with AI assistance were checked by the authors, who take full responsibility for the content of this paper.

\bibliographystyle{quantum}
\bibliography{main}

\appendix
\begin{center}
{\bf \Large Appendices}
\end{center}
\section{Random matrix-product states}
\label{app:mps_tm}

This appendix contains the random-MPS calculation behind Sec.~\ref{sec:mps}. It writes the three witnesses in the commutant form that the average over the tensors needs, derives the transfer matrices of the bond dial, Eq.~\eqref{eq:mps_M}, and obtains from them the three $\chi$-dependences of Table~\ref{tab:laws}: the purity domain wall (after Ref.~\cite{haferkamp2021}), the fermionic exponent $\beta_1=2$ (observed numerically in Ref.~\cite{Sierant2026Jan}), and the leading eigenvalue $\lambda_{\max}=1+9/4\chi^2$ (Ref.~\cite{lami2025cmps}) of the $24$-component transfer matrix of Ref.~\cite{chen2024rmps}.  The Haar averages are those of the Weingarten calculus~\cite{Weingarten1978,Collins2003,collins2006,CollinsMatsumotoNovak2022}, in the form given for isometries in Ref.~\cite{mele2024}.

\subsection{The commutant template}
\label{app:template}
The three definitions of Sec.~\ref{sec:defs} share a common template.  Each measure is the logarithm of the expectation value of a fixed insertion $\mathcal O$ in $k$ copies of the state,
\begin{equation}
W(\psi)=\Tr\Bigl[(\ket\psi\!\bra\psi)^{\otimes k}\,\mathcal O\Bigr],
\label{eq:Wk}
\end{equation}
with the probe drawn from the \emph{commutant} of the free-unitary group $\mathcal G$ on $k$ copies,
\begin{equation}
\mathcal O\in\mathrm{Comm}_k(\mathcal G)
\equiv\bigl\{\mathcal O:[\mathcal O,U^{\otimes k}]=0
\;\;\forall\,U\in \mathcal G\bigr\},
\label{eq:commutant}
\end{equation}
so that $W(U\psi)=W(\psi)$.  The witness is constant on free orbits and registers only what the free operations cannot change.  The three insertions are
\begin{align}
\mathcal O_{\rm ent}&=D_A\bigotimes_{x\in A}\mathrm{SWAP}_x ,
&W_{\rm ent}&=D_A\Tr\rho_A^2 ,
\notag\\
\mathcal O_{\rm stab}&=\bigotimes_{x=1}^N
\Bigl(\sum_{P\in\{\openone,X,Y,Z\}}\!\!P^{\otimes4}\Bigr)_x ,
&W_{\rm stab}&=\sum_P\braket{P}^4 ,
\notag\\
\mathcal O_{\rm ferm}&=\sum_{i<j}
(\mathrm{i}\gamma_i\gamma_j)^{\otimes2} ,
&W_{\rm ferm}&=N\langle\varepsilon^2\rangle .
\label{eq:insertions}
\end{align}
Each is normalized so that $W$ takes its maximal value ($D_A$, $D$, $N$) \emph{if and only if} the state is free and falls to a $\mathrm{poly}(N)$ floor on Haar-typical states, and in each theory the measure is the logarithm of the ratio.  For the two Pauli witnesses the maximal value counts the strings carrying full weight, the $2^N$ group elements of a stabilizer state and the $D_A$ strings on $A$ of a product state.  The single-site identity $\mathrm{SWAP}=\tfrac12\sum_{P}P\otimes P$ turns the entanglement insertion into $\sum_{P\in\mathbb P_A}P\otimes P$, which is the string form of Sec.~\ref{sec:defs}, and the other two insertions are string sums as written.

Two copies suffice to witness a resource against local and against Gaussian unitaries.  The multiqubit Clifford group is a unitary 3-design~\cite{Webb2016,Zhu2017}, with moments that match those of Haar up to three copies, so non-stabilizerness is first visible at $k=4$.  Each insertion therefore enters at the smallest number of copies that can witness its resource.  The entanglement insertion is a $\mathrm{SWAP}$ on each site of $A$ and the identity on $B$, so the two regions meet at a single interface at the cut, a fact that will matter in App.~\ref{app:mps_ent}.  It is invariant under $\mathcal G_{\rm ent}=U(D_A)\times U(D_B)$.  The non-stabilizer insertion is the four-fold Pauli twirl at every site.  Clifford conjugation permutes the Paulis up to signs, and the fourth power removes the signs~\cite{mele2024}.  The fermionic insertion is the sum of doubled Majorana bilinears, invariant under the Gaussian group $O(2N)$.  Unlike the other two it is not built site by site.  Under Jordan--Wigner a bilinear $\mathrm{i}\gamma_i\gamma_j$ is a Pauli \emph{string} running over every site between $i$ and $j$, so the insertion is extended although it involves only two Majorana modes.  This extent changes how the witness depends on the bond dimension (App.~\ref{app:beta}). The fermionic witness at $k=2$ is that of Ref.~\cite{Sierant2026Jan}.

For the bond dial the average over components is replaced by an average over the tensors of a random matrix-product state, drawn independently at each site as a Haar-random isometry~\cite{garnerone2010a,garnerone2010b,haferkamp2021} (App.~\ref{app:mps_T}), while the witness itself is unchanged.  The $k$th power of an expectation value is a product of $k$ copies of the tensor network, and the Haar average of a site pairs its $k$ copies with their $k$ conjugates through permutations, so that after the average the $k$ ket bonds and $k$ bra bonds at each cut are joined in one of the $k!$ \emph{permutation pairings}, whose vectors are the permutation states $|\sigma\rangle\!\rangle$ of App.~\ref{app:mps_T}.  By Schur--Weyl duality the averaged site maps the span of these states into itself, so the averaged witness becomes a product of small \emph{transfer matrices} $\mathcal T$, one per site, acting on the $k!$ permutation pairings.  Each is built from three factors, the overlaps of the permutation states, the Weingarten weights of the Haar average, and the value $g_\sigma$ of the on-site insertion contracted in the pattern $\sigma$ [Eq.~\eqref{eq:mps_M}].  The three witnesses enter only through the insertion, so the matrices differ from witness to witness.  For the non-stabilizer witness every site carries the same Pauli sum, and the averaged witness is a product of copies of a single $24\times24$ matrix (App.~\ref{app:mps}).  For the purity the insertion is the identity on $A$ and the swap on $B$ (equivalently the swap on $A$, since $\Tr\rho_A^2=\Tr\rho_B^2$), and two $2\times2$ matrices meet at the cut (App.~\ref{app:mps_ent}).  For the fermionic witness each Majorana bilinear is a Pauli string whose sites carry a third $2\times2$ matrix between bare ones (App.~\ref{app:beta}).  We work on the open chain throughout.  Its ends leave every rate unchanged, and for the non-stabilizerness they shift the distance from the Haar value by a fixed number of sites (App.~\ref{app:mps}).

\subsection{The transfer matrix}
\label{app:mps_T}

\begin{figure}[t]
\centering
\begin{tikzpicture}[T/.style={draw,rounded corners=1pt,minimum width=6.4mm,minimum height=4.6mm,font=\scriptsize,fill=white,inner sep=1pt},
 O/.style={draw,rounded corners=1pt,minimum width=4.6mm,minimum
height=3.8mm,font=\scriptsize,fill=black!8,inner sep=1pt},
 font=\small,scale=0.86,transform shape]
\node[font=\footnotesize] at (-0.55,4.85) {(a)};
\foreach \i in {1,2,3} {\node[T] (a\i) at (1.15*\i,4.5) {$A^{s_\i}$}; \draw[red!70!black,line width=0.8pt] (a\i.south)--++(0,-0.38) node[below=-1pt,font=\scriptsize,black]{$s_\i$};}
\node at (4.55,4.5) {$\cdots$};
\node[T] (aN) at (5.45,4.5) {$A^{s_N}$}; \draw[red!70!black,line width=0.8pt] (aN.south)--++(0,-0.38) node[below=-1pt,font=\scriptsize,black]{$s_N$};
\draw (a1)--(a2)--(a3)--(4.25,4.5); \draw (4.85,4.5)--(aN);
\node[font=\footnotesize] at (-0.55,2.3) {(b)};
\foreach \i in {1,2,3} {\node[T] (b\i) at (1.15*\i,3.0) {$A^{s_\i}$}; \node[O] (o\i) at (1.15*\i,2.2) {$O_\i$}; \node[T] (k\i) at (1.15*\i,1.4) {$\bar A^{t_\i}$}; \draw[red!70!black,line width=0.8pt] (b\i)--(o\i)--(k\i);}
\node[T] (bN) at (5.45,3.0) {$A^{s_N}$}; \node[O] (oN) at (5.45,2.2) {$O_N$}; \node[T] (kN) at (5.45,1.4) {$\bar A^{t_N}$}; \draw[red!70!black,line width=0.8pt] (bN)--(oN)--(kN);
\node at (4.55,3.0) {$\cdots$}; \node at (4.55,1.4) {$\cdots$};
\draw (b1)--(b2)--(b3)--(4.25,3.0); \draw (4.85,3.0)--(bN);
\draw (k1)--(k2)--(k3)--(4.25,1.4); \draw (4.85,1.4)--(kN);
\draw[dashed,rounded corners=2pt] (1.15*2-0.48,1.05) rectangle (1.15*2+0.48,3.35);
\node[font=\scriptsize] at (1.15*2,0.82) {$E_{O_2}$};
\node[font=\footnotesize] at (-0.55,-0.2) {(c)};
\foreach \i in {1,2,3} {\node[T,minimum width=7mm,minimum height=6mm] (e\i) at (1.15*\i,-0.2) {$E_{O_\i}$};}
\node[T,minimum width=7mm,minimum height=6mm] (eN) at (5.45,-0.2) {$E_{O_N}$};
\node at (4.55,-0.2) {$\cdots$};
\foreach \p/\q in {e1/e2,e2/e3} {\draw ([yshift=1.2pt]\p.east)--([yshift=1.2pt]\q.west); \draw ([yshift=-1.2pt]\p.east)--([yshift=-1.2pt]\q.west);}
\draw ([yshift=1.2pt]e3.east)--(4.25,-0.2+0.042); \draw ([yshift=-1.2pt]e3.east)--(4.25,-0.2-0.042);
\draw (4.85,-0.2+0.042)--([yshift=1.2pt]eN.west); \draw (4.85,-0.2-0.042)--([yshift=-1.2pt]eN.west);
\end{tikzpicture}
\caption{(a)~The matrix-product state Eq.~\eqref{eq:mps_amp}: one tensor $A^{s_x}$ per site, joined to its neighbours through the bond and to the outside through its physical index $s_x$ (red).  (b)~The expectation value of a product of single-site operators: the ket tensors $A^{s_x}$ along the top, the bra tensors $\bar A^{t_x}$ along the bottom, and the operator $O_x$ joining their physical indices at every site.  (c)~Combining the ket tensor, the operator and the bra tensor gives the site transfer operator $E_{O_x}$ of Eq.~\eqref{eq:mps_E}, and the network is a matrix product of these on the pair of bonds (double line).}
\label{fig:mps_def}
\end{figure}
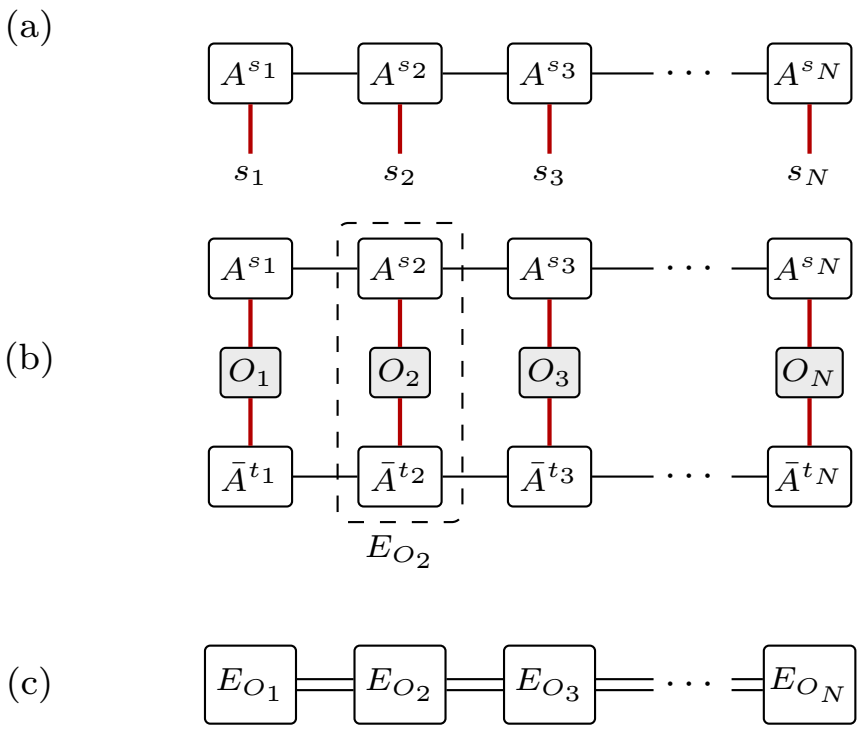

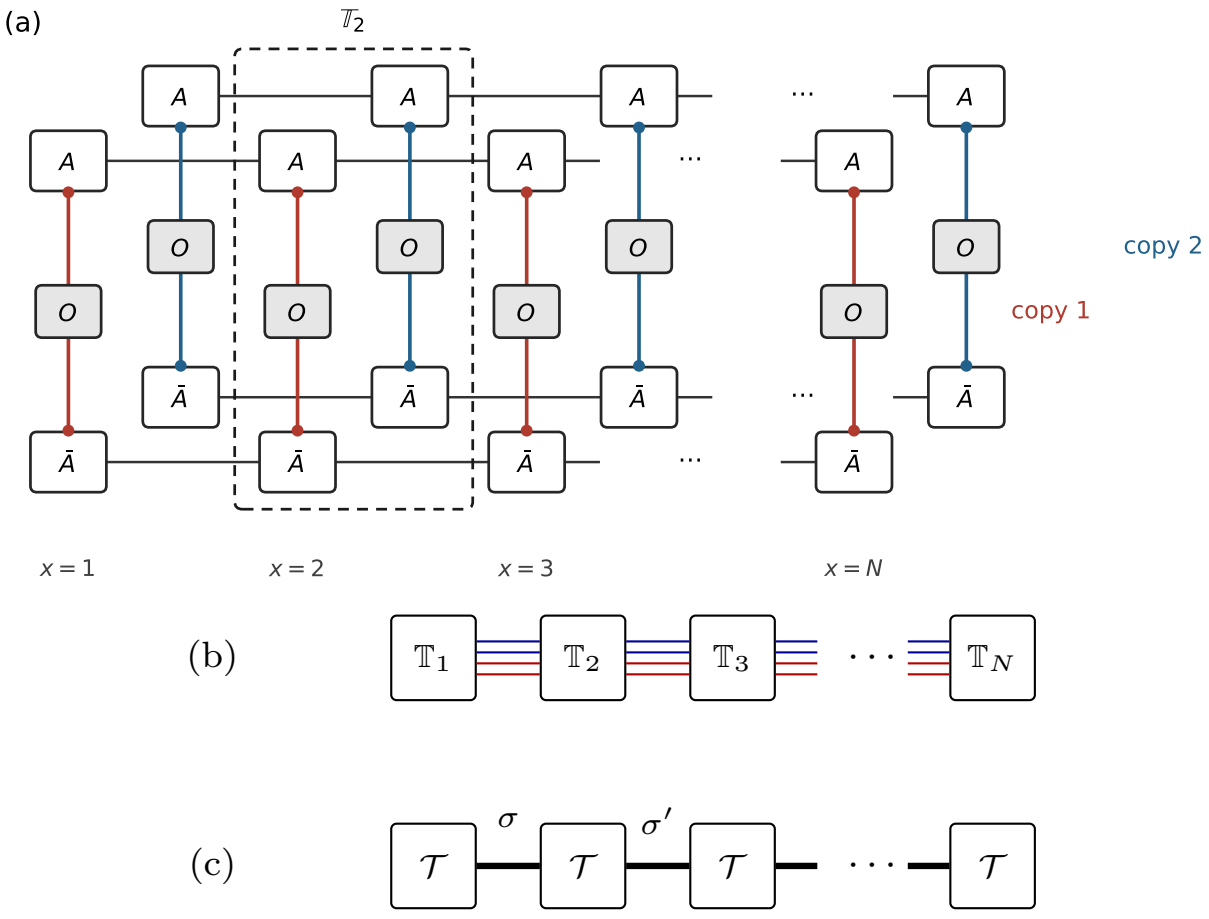
\begin{figure}[t]
\centering
\includegraphics[width=\columnwidth]{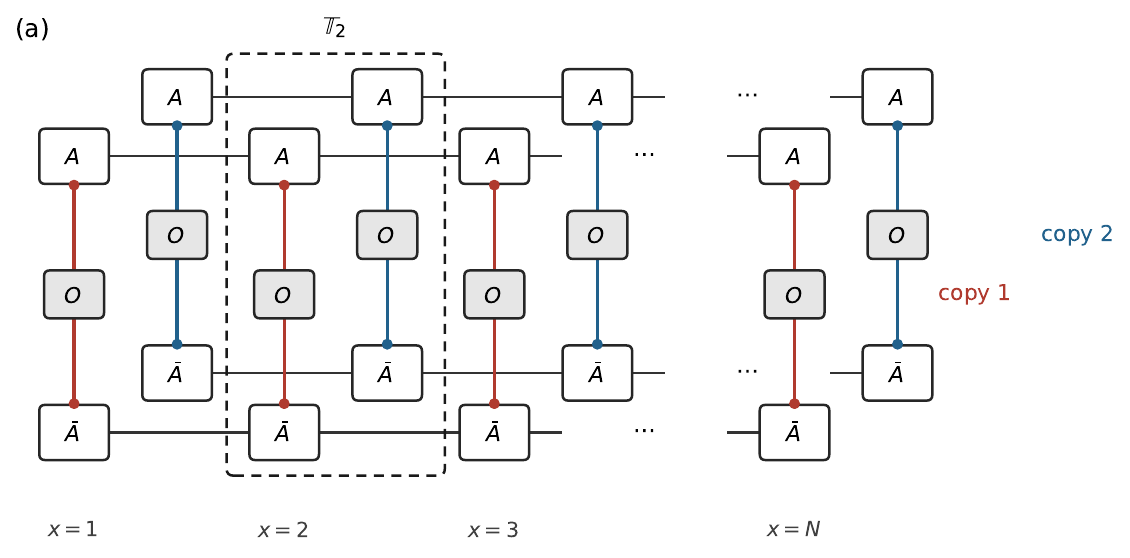}\\[2pt]
\begin{tikzpicture}[T/.style={draw,rounded corners=1pt,minimum width=6.4mm,minimum height=4.4mm,font=\scriptsize,fill=white,inner sep=1pt},
 font=\small,scale=0.86,transform shape]
\node[font=\footnotesize] at (-0.55,0.2) {(b)};
\foreach \i in {1,2,3} {\node[T,minimum width=6.5mm,minimum height=6.5mm] (t\i) at (1.15*\i,0.2) {$\mathbb T_\i$};}
\node[T,minimum width=6.5mm,minimum height=6.5mm] (tN) at (5.45,0.2) {$\mathbb T_N$};
\node at (4.55,0.2) {$\cdots$};
\foreach \p/\q in {t1/t2,t2/t3} {\foreach \d/\c in {-3.6/red!70!black,-1.2/red!70!black,1.2/blue!60!black,3.6/blue!60!black} {\draw[\c] ([yshift=\d pt]\p.east)--([yshift=\d pt]\q.west);}}
\foreach \d/\c in {-3.6/red!70!black,-1.2/red!70!black,1.2/blue!60!black,3.6/blue!60!black} {\draw[\c] ([yshift=\d pt]t3.east)--++(0.32,0); \draw[\c] ([yshift=\d pt]tN.west)--++(-0.32,0);}
\node[font=\footnotesize] at (-0.55,-1.4) {(c)};
\foreach \i in {1,2,3} {\node[T,minimum width=6.5mm,minimum height=6.5mm] (u\i) at (1.15*\i,-1.4) {$\mathcal T$};}
\node[T,minimum width=6.5mm,minimum height=6.5mm] (uN) at (5.45,-1.4) {$\mathcal T$};
\node at (4.55,-1.4) {$\cdots$};
\foreach \p/\q in {u1/u2,u2/u3} {\draw[very thick] (\p.east)--(\q.west);}
\draw[very thick] (u3.east)--++(0.32,0); \draw[very thick] (uN.west)--++(-0.32,0);
\node[font=\scriptsize] at (1.15*1.5,-1.05) {$\sigma$}; \node[font=\scriptsize] at (1.15*2.5,-1.05) {$\sigma'$};
\end{tikzpicture}
\caption{(a)~The square of an expectation value is two copies of the network of Fig.~\ref{fig:mps_def}(b), stacked in depth (copy $1$ red in front, copy $2$ blue behind) with the same operator $O_x$ at site $x$ in both copies.  The dashed box is the per-site operator $\mathbb T_x$ of Eq.~\eqref{eq:mps_transfer}, which for a witness summed over an operator basis also carries the sum over $O_x$. (b)~The witness of one fixed MPS as a product of the $\mathbb T_x$ on the four bond copies, the ket and bra bonds of copy $1$ (red) and of copy $2$ (blue).  (c)~After the average over the site tensors, each $\mathbb T_x$ is replaced by the same small matrix $\mathcal T$, and the four bond copies between two sites are replaced by a single label, a permutation $\sigma$ of the copies, Eq.~\eqref{eq:avgT}.}
\label{fig:mps_replica}
\end{figure}

An MPS on $N$ sites of local dimension $d$ assigns to each site $d$ matrices $A^s$, and its amplitude on a product basis state is the matrix product of Fig.~\ref{fig:mps_def}(a),
\begin{equation}
\langle s_1\cdots s_N|\psi\rangle=A^{s_1}A^{s_2}\cdots A^{s_N} ,
\label{eq:mps_amp}
\end{equation}
where on an open chain $A^{s_x}$ is $\chi_{x-1}\times\chi_x$-dimensional and the end bonds are one-dimensional, $\chi_0=\chi_N=1$, so that the product is a number.  On a periodic chain it is the trace of the product.  In the random ensemble of Refs.~\cite{garnerone2010a,garnerone2010b,haferkamp2021} the $d$ matrices of a site are the blocks of one isometry $V:\mathbb C^{\chi_x}\to\mathbb C^{d}\otimes\mathbb C^{\chi_{x-1}}$, that is $A^s_{\alpha\beta}=V_{(s\alpha)\beta}$ with $\sum_sA^{s\dagger}A^s=\openone$, and $V$ is drawn with the unitarily invariant (Haar) measure, independently at each site.  It is the first $\chi_x$ columns of a Haar-random unitary.  An isometry needs $\chi_x\le d\chi_{x-1}$, so the bond dimension grows from the left edge, $\chi_x=\min(d^x,\chi)$, and is $\chi$ after $\log_d\chi$ sites.  At the right end the last tensor maps the one-dimensional bond into $\mathbb C^d\otimes\mathbb C^\chi$, a random unit vector.  This is the left-canonical form of Ref.~\cite{haferkamp2021}, in which the numerics are generated.  Before averaging, the state is one fixed MPS with a distinct tensor at each site.

The expectation value of a product of single-site operators is the network of Fig.~\ref{fig:mps_def}(b), the ket amplitude along the top, the bra amplitude along the bottom, and $O_x$ joining the physical index $t_x$ of the bra to the physical index $s_x$ of the ket at every site.  Nothing couples different sites except the virtual bonds of the MPS itself, so the network factorizes site by site [Fig.~\ref{fig:mps_def}(c)].  At each site the operator joins the ket and bra tensors through their physical indices, and summing over these leaves an object that acts on the virtual bonds alone,
\begin{equation}
E_O=\sum_{s,t}O_{ts}\,A^s\otimes\bar A^t ,
\qquad
\Big\langle\textstyle\prod_x O_x\Big\rangle
=\textstyle\prod_x E_{O_x} ,
\label{eq:mps_E}
\end{equation}
where $E_O$ is the site transfer operator, a matrix on the ket and bra bonds.  At the one-dimensional ends it is a row or a column, and the product is a number.

Between two neighbouring sites the network carries a pair of virtual bonds, the ket bond and the bra bond, each with its own index $\alpha$, so that $E_O$ acts on $\mathbb C^{\chi}\otimes\mathbb C^{\chi}$.  We write a vector in this space as $|\cdot\rangle\!\rangle$ and its dual as $\langle\!\langle\cdot|$, the double bracket distinguishing them from states of the chain, and $|\alpha\beta\rangle\!\rangle$ for the basis vector with index $\alpha$ on the ket bond and $\beta$ on the bra bond.  A \emph{pairing} is such a vector that sets one bond index equal to another and sums over it.  On a single copy the \emph{identity pairing} $|\openone\rangle\!\rangle=\sum_\alpha|\alpha\alpha\rangle\!\rangle$ sets the ket bond index equal to the bra bond index.  On $k$ copies a permutation $\sigma$ defines the \emph{permutation pairing} that joins the bra bond of copy $r$ to the ket bond of copy $\sigma(r)$, $|\sigma\rangle\!\rangle=\sum_{\{\alpha\}}\bigotimes_r|\alpha_r\alpha_{\sigma(r)}\rangle\!\rangle$, with the $r$th factor on the two bonds of copy $r$.  Contracting two pairings closes one loop of bond index for each cycle of $\sigma^{-1}\tau$, so $\langle\!\langle\sigma|\tau\rangle\!\rangle=\chi^{c(\sigma^{-1}\tau)}$, with $c(\pi)$ the number of cycles of $\pi$, so that $c(e)=k$.  The Haar average of a site, below, is a sum of products of a pairing on its left bonds and a pairing on its right bonds.

The norm is the same product with $O_x=\openone$ at every site. In this notation, $\sum_sA^{s\dagger}A^s=\openone$ says that the identity pairing passes through every site unchanged, $\langle\!\langle\openone|E_{\openone}=\langle\!\langle\openone|$. On the one-dimensional left bond this pairing is the number one, so it is carried through the whole chain and $\langle\psi|\psi\rangle=1$ for every realization.

The witness needs the $k$th power of an expectation value.  Since the expectation is a number, its $k$th power is the product of $k$ copies of the network, all with the same $O_x$ at site $x$ [Fig.~\ref{fig:mps_replica}(a)], so each $E_{O_x}$ becomes $E_{O_x}^{\otimes k}$, a matrix on $2k$ copies of the bond, $k$ ket bonds and $k$ bra bonds.  When the witness is a sum over a product basis of insertions, as the non-stabilizer witness $\sum_P\langle P\rangle^4$ is over Pauli strings $P=\bigotimes_xP_x$, the sum can be carried inside the product site by site, because the label $P_x$ appears in the $x$th factor only.  The witness is then a product of per-site operators [Fig.~\ref{fig:mps_replica}(b)],
\begin{equation}
W=\prod_x\mathbb T_x ,
\qquad
\mathbb T_x=\sum_{O\in\mathcal B}E_{O}^{\otimes k},
\label{eq:mps_transfer}
\end{equation}
with $\mathcal B=\{\openone,X,Y,Z\}$ for the non-stabilizer witness and the single insertion $\openone$ on $A$ and $\mathrm{SWAP}$ on $B$ for the purity. Equation~\eqref{eq:mps_transfer} is exact for any fixed MPS, and it is the object contracted numerically for a single state, at a cost that grows as $\chi^{2k}$.  The fermionic witness is a sum over Majorana bilinears, with no product over sites, but each bilinear is a string of single-site operators contracted with the same $E_O^{\otimes2}$ tensors.  It is treated in App.~\ref{app:beta}.

\begin{figure*}[t]
\centering
\includegraphics[width=0.96\textwidth]{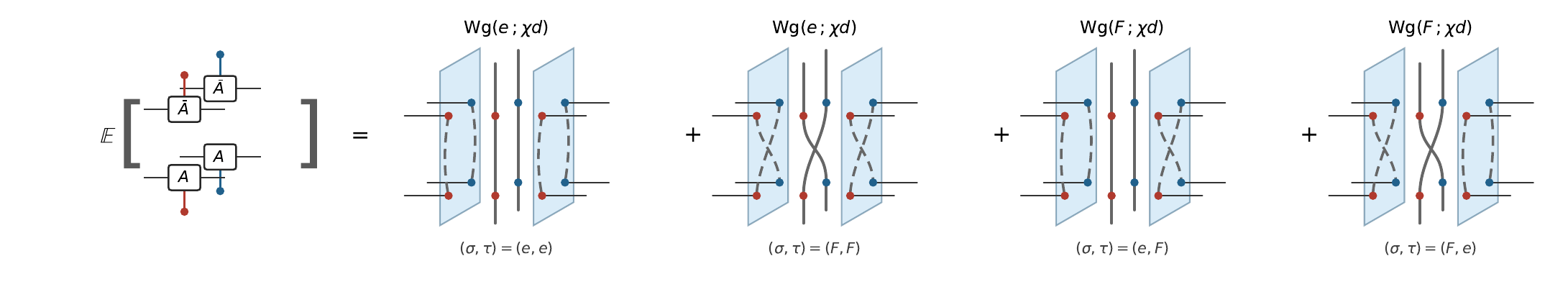}
\caption{The average of one site at $k=2$, Eq.~\eqref{eq:avgT}.  The two ket tensors and two bra tensors of a site are replaced by a sum of four terms, one for each pair of permutations $(\sigma,\tau)$ of the two copies (copy $1$ red, copy $2$ blue).  In each term the left face pairs the output indices of the kets with those of the bras according to $\sigma$, the physical index and the left bond together, and the right face pairs the right bonds according to $\tau$, with the weight $\mathrm{Wg}(\sigma\tau^{-1};\chi d)$.  No index passes through the averaged site.  Only the pairing pattern on each face survives, and the faces are the permutation states $|\sigma\rangle\!\rangle$ and $\langle\!\langle\tau|$.  At $k=4$ the sum has $24^2$ terms of the same form (Fig.~\ref{fig:k4term}).}
\label{fig:weingarten_term}
\end{figure*}

The tensors of different sites are independent, so the average of Eq.~\eqref{eq:mps_transfer} is the product of the averages of the sites, $\E\prod_x\mathbb T_x=\prod_x\E[\mathbb T_x]$.  This step uses independence and does not need translation invariance.  The average of one site is the Weingarten average of $k$ copies of the site tensor with $k$ copies of its conjugate~\cite{collins2006,mele2024}, a sum over pairs of permutations of the copies drawn at $k=2$ in Fig.~\ref{fig:weingarten_term}: $\sigma$ pairs the output indices of the isometry, the physical index and the left bond together, $\tau$ pairs the right bonds, and the weight $\mathrm{Wg}(\sigma\tau^{-1};\chi d)$ is a rational function of the dimension $\chi d$ of the space the isometry maps into.  On the physical index the pairing $\sigma$ contracts the inserted operator into a number $g_\sigma$, the \emph{physical trace factor}.  On the left-side bond it is the permutation pairing $|\sigma\rangle\!\rangle$.  On the right-side bond, the pairing $\tau$ gives the same vector with $\tau$ in place of $\sigma$.  The averaged site is therefore
\begin{equation}
\E[\mathbb T]=\sum_{\sigma,\tau\in\mathfrak S_k}\mathrm{Wg}(\sigma\tau^{-1};\chi d)\,
g_\sigma\,|\sigma\rangle\!\rangle\langle\!\langle\tau| ,
\label{eq:avgT}
\end{equation}
a sum of outer products of permutation states.  Before averaging, $\mathbb T_x$ acted on a space of dimension $\chi^{2k}$, which is $\chi^8$ for the non-stabilizer witness.  After averaging, its range is the span $\mathcal H_{\rm perm}$ of the $|\mathfrak S_k|$ permutation states, of dimension $2$ for the two-copy witnesses and $24$ for the non-stabilizer witness, whatever the value of $\chi$, and once one averaged site has acted the chain stays in $\mathcal H_{\rm perm}$ [Fig.~\ref{fig:mps_replica}(c)].  This is Schur--Weyl duality~\cite{mele2024} with the weights filled in.

Equation~\eqref{eq:avgT} also defines the transfer matrix.  Acting on a permutation state $|\tau\rangle\!\rangle$, the right face $\langle\!\langle\sigma|$ of each term contracts with it to the overlap $\langle\!\langle\sigma|\tau\rangle\!\rangle$, so the averaged site returns a combination of permutation states, $\E[\mathbb T]|\tau\rangle\!\rangle=\sum_\rho\mathcal T_{\rho\tau}|\rho\rangle\!\rangle$.  The transfer matrix $\mathcal T$ is this $k!\times k!$ array of coefficients.  Applying two averaged sites in turn multiplies their arrays, $\E[\mathbb T_1]\E[\mathbb T_2]|\tau\rangle\!\rangle=\sum_\rho(\mathcal T_1\mathcal T_2)_{\rho\tau}|\rho\rangle\!\rangle$, so a chain of sites is a matrix product of the $\mathcal T_x$.  Reading the coefficients off Eq.~\eqref{eq:avgT}, with the Gram matrix $[G_\chi]_{\sigma\tau}=\langle\!\langle\sigma|\tau\rangle\!\rangle$ and the Weingarten matrix $[\mathrm{Wg}]_{\sigma\tau}=\mathrm{Wg}(\sigma\tau^{-1};\chi d)$, gives
\begin{equation}
\mathcal T={\rm diag}(g_\sigma)\,\mathrm{Wg}(\chi d)\,G_\chi ,
\label{eq:mps_M}
\end{equation}
valid whenever $\chi d\ge k$.

The witness itself is a trace on a periodic chain.  There the amplitude is the trace of the matrix product, $\langle s_1\cdots s_N|\psi\rangle=\Tr A^{s_1}\cdots A^{s_N}$, so every expectation value, and with it the witness, is a trace over the bond copies at the cut that closes the ring, $W=\Tr\prod_x\mathbb T_x$ over the $2k$ bond copies.  Writing Eq.~\eqref{eq:avgT} as $\E[\mathbb T]=\sum_{\rho\sigma}|\rho\rangle\!\rangle M_{\rho\sigma}\langle\!\langle\sigma|$, with $M={\rm diag}(g_\sigma)\,\mathrm{Wg}(\chi d)$, each junction between neighbouring sites contracts a right face with the next left face to a Gram entry.  For the same insertion at every site the averaged witness is then
\begin{equation}
\begin{aligned}
\langle W\rangle&=\Tr\prod_{x=1}^N\E[\mathbb T_x]\\
&=\sum_{\rho\sigma}\bigl[(MG_\chi)^{N-1}M\bigr]_{\rho\sigma}\Tr\bigl(|\rho\rangle\!\rangle\langle\!\langle\sigma|\bigr)\\
&=\sum_{\rho\sigma}\bigl[(MG_\chi)^{N-1}M\bigr]_{\rho\sigma}[G_\chi]_{\sigma\rho}=\Tr\,\mathcal T^{N} ,
\end{aligned}
\label{eq:mps_trace}
\end{equation}
where the trace of the one remaining outer product is the overlap $\langle\!\langle\sigma|\rho\rangle\!\rangle$ at the junction that closes the ring, which supplies the $N$th Gram factor.  On an open chain the end bonds are one-dimensional, and on a one-dimensional bond every permutation state is the number one, $|\rho\rangle\!\rangle=1$ for every $\rho$.  The product of averaged sites is then not traced but closed with this number at both ends.  In the coefficient space of the transfer matrices, where the vectors $\langle\ell|$ and $|r\rangle$ below also live, both ends are the all-ones vector $\langle u|=(1,\dots,1)$, so that
\begin{equation}
\langle W\rangle=\langle u|\,M_1G_{\chi_1}M_2\cdots G_{\chi_{N-1}}M_N\,|u\rangle ,
\label{eq:mps_ends_open}
\end{equation}
where $M_x={\rm diag}(g_\sigma)\,\mathrm{Wg}(d\chi_{x-1})$, with $\chi_0=\chi_N=1$ and $\chi_x=\min(d^x,\chi)$ in between.  Both ends therefore treat all permutations alike, and away from them each site contributes the bulk transfer matrix $\mathcal T=M\,G_\chi$.  For a long chain $\mathcal T^N$ reduces to $\lambda_{\max}^N|r\rangle\langle\ell|/\langle\ell|r\rangle$, with $\langle\ell|$ and $|r\rangle$ the left and right eigenvectors of the largest eigenvalue, so the rate $\log\lambda_{\max}$ is the same on the open and the periodic chain.  The two chains differ in the prefactor, which App.~\ref{app:mps} evaluates for the non-stabilizerness.

The transfer matrix of Eq.~\eqref{eq:mps_M} has three factors.  The Gram matrix $G_\chi$ joins the right face of one site to the left face of the next (Fig.~\ref{fig:mps_gram}).  The Weingarten matrix $[\mathrm{Wg}]_{\sigma\tau}=\mathrm{Wg}(\sigma\tau^{-1};\chi d)$ pairs the two faces of a site (Fig.~\ref{fig:weingarten_term}).  The trace factor ${\rm diag}(g_\sigma)$ weights each row by the insertion (Fig.~\ref{fig:mps_filter}).  The next subsection evaluates each of them. Before doing this we briefly highlight that equation~\eqref{eq:mps_trace} computes the annealed witness $\langle W\rangle$ and the annealed measure $N-\log_2\langle W\rangle$.  A single random MPS carries instead the typical value $N-\E\log_2W$.  The logarithm is concave, so the annealed deficit is an upper bound on the typical one, and the two agree when the fluctuations of $W$ across the ensemble are small compared with its mean.  That is the case here: the norm is exactly one for every realization, so no normalization enters, and for the non-stabilizer witness the typical rate is checked against $\lambda_{\max}$ directly at the end of App.~\ref{app:mps}.  We therefore compute annealed averages throughout.

\subsection{Gram, Weingarten, and trace factors}
\label{app:mps_factors}

\begin{figure}[t]
\centering
\includegraphics[width=\columnwidth]{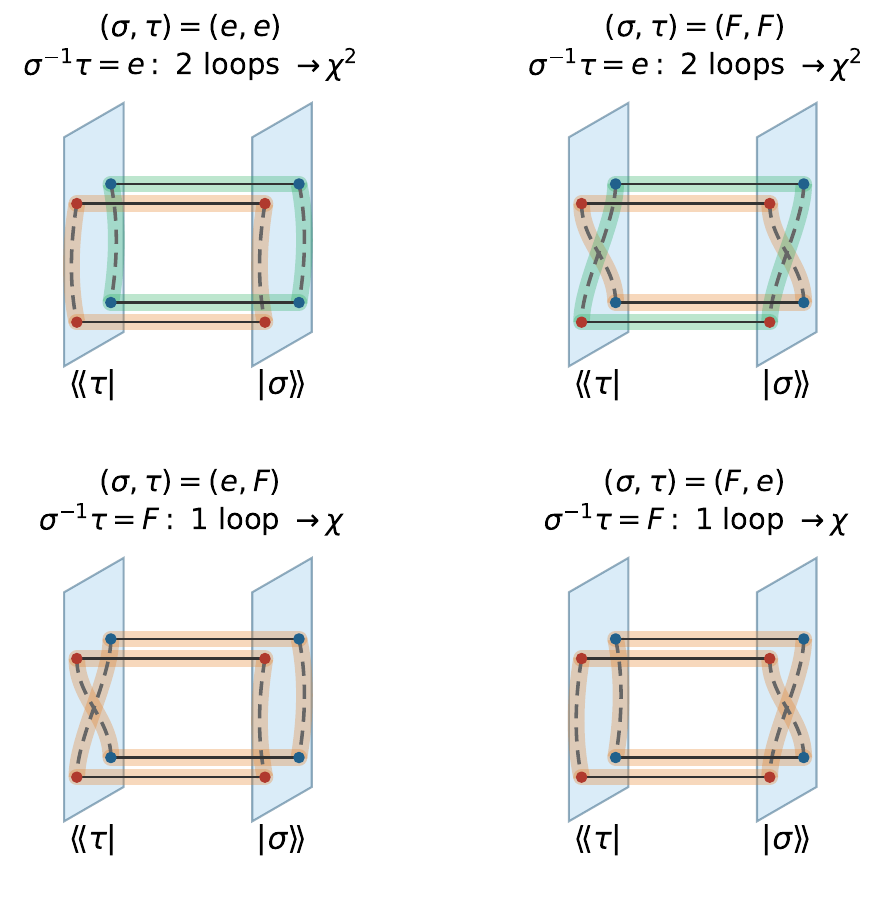}
\caption{The bond Gram matrix at $k=2$, Eq.~\eqref{eq:mps_gram}.  Where two sites of Fig.~\ref{fig:weingarten_term} meet, the right face $\langle\!\langle\tau|$ of one is contracted with the left face $|\sigma\rangle\!\rangle$ of the next.  The four bond lines then close into loops, one for each cycle of the relative permutation $\sigma^{-1}\tau$, and each loop is one free bond index summed over $\chi$ values. Matched faces close two loops, $\chi^2$, and a swap on one face only closes one, $\chi$.}
\label{fig:mps_gram}
\end{figure}

\begin{figure}[t]
\centering
\includegraphics[width=0.78\columnwidth]{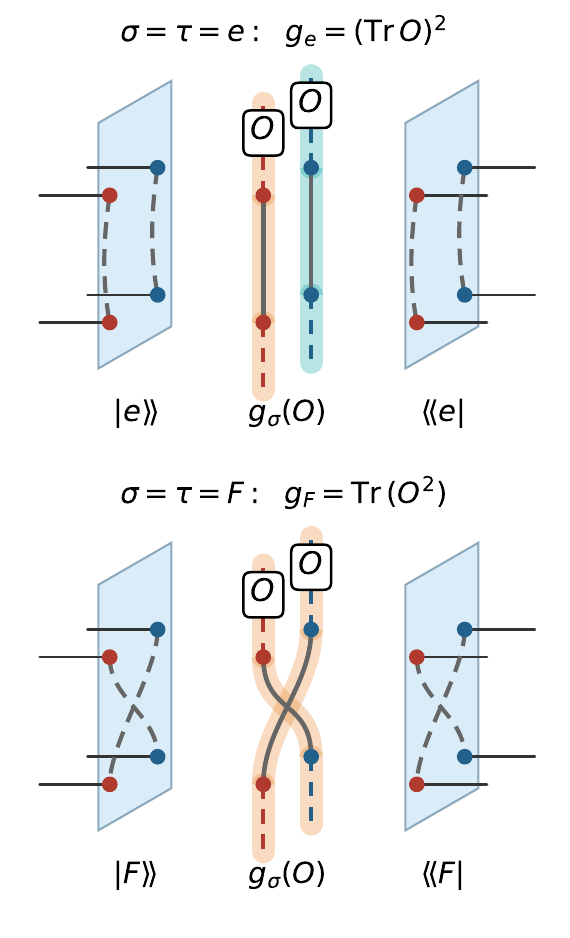}
\caption{The physical trace factor at $k=2$, Eq.~\eqref{eq:mps_weights}: the two matched terms $(\sigma,\tau)=(e,e)$ and $(F,F)$ of Fig.~\ref{fig:weingarten_term}, each exploded into its left bond face, its physical card and its right bond face (copy $1$ red, copy $2$ blue).  On the card the solid curves are the output pairing $\sigma$, bra copy $r$ to ket copy $\sigma(r)$.  The dashed stubs above and below of one colour are the same line, the trace over that copy's physical index, and every such line passes through one inserted operator $O$. The halos trace the closed loops.  For $\sigma=e$ each copy closes on itself through one box, $(\Tr O)^2$, and for $\sigma=F$ the crossing joins the two copies into one loop through both boxes, $\Tr(O^2)$.  The bond faces carry the same pairings and are contracted with the neighbouring sites as in Fig.~\ref{fig:mps_gram}.}
\label{fig:mps_filter}
\end{figure}

Each factor of Eq.~\eqref{eq:mps_M} is a count of closed index loops. Where two averaged sites meet, the right face $\langle\!\langle\tau|$ of one is contracted with the left face $|\sigma\rangle\!\rangle$ of the next (Fig.~\ref{fig:mps_gram}).  The bond lines close into one loop for each cycle of $\sigma^{-1}\tau$, and each loop is a free bond index that contributes a factor $\chi$,
\begin{equation}
[G_\chi]_{\sigma\tau}=\langle\!\langle\sigma|\tau\rangle\!\rangle
=\chi^{\,c(\sigma^{-1}\tau)} ,
\label{eq:mps_gram}
\end{equation}
where $c(\pi)$ is the number of cycles of $\pi$.  For four copies the identity has four cycles, a transposition such as $(12)$ has three, a double transposition $(12)(34)$ and a $3$-cycle $(123)$ have two each, and a $4$-cycle $(1234)$ has one.  The Weingarten matrix depends on $\chi$ only through $\chi d$, so $G_\chi$ is the only factor that depends on $\chi$ separately.  At $k=2$, with $\mathfrak S_2=\{e,F\}$ the identity and the swap,
\begin{equation}
G_x=\begin{pmatrix}x^2&x\\ x&x^2\end{pmatrix}=x^2\big(\openone+A_1/x\big),
\qquad A_1=\begin{pmatrix}0&1\\1&0\end{pmatrix},
\label{eq:mps_G2}
\end{equation}
evaluated at $x=\chi$.  Each permutation state has norm $\chi^2$, and the two overlap by $\chi$.

The Weingarten matrix is defined to be the inverse of same construction at dimension $\chi d$: $\mathrm{Wg}(\chi d)=G_{\chi d}^{-1}$ with $[G_{\chi d}]_{\sigma\tau}=(\chi d)^{c(\sigma^{-1}\tau)}$ ~\cite{Collins2003,collins2006}.  The inverse corrects for the non-orthogonality of the permutation states. At $k=2$, because $A_1^2=\openone$, the inverse closes in one step, $(\openone+A_1/x)(\openone-A_1/x)=(1-1/x^2)\openone$, so that
\begin{equation}
\mathrm{Wg}(\chi d)=\frac{\openone-A_1/\chi d}{(\chi d)^2-1}
=\begin{pmatrix}\mathrm{Wg}(e)&\mathrm{Wg}(F)\\ \mathrm{Wg}(F)&\mathrm{Wg}(e)\end{pmatrix},
\label{eq:mps_Wg2}
\end{equation}
with $\mathrm{Wg}(e)=1/[(\chi d)^2-1]$ and $\mathrm{Wg}(F)=-1/[\chi d((\chi d)^2-1)]$.  At $k=4$ the inverse does not close in this way and is computed in App.~\ref{app:mps}.

On the physical index the loops follow the cycles of $\sigma$ itself (Fig.~\ref{fig:mps_filter}).  Each loop passes through one copy of the inserted operator per step, so a cycle $c$ of length $|c|$ gives $\Tr[O^{|c|}]$ in place of $\Tr[\openone_d]=d$.  The insertion therefore enters only through
\begin{equation}
g_\sigma=\sum_{O\in\mathcal B}\ \prod_{c\in{\rm cyc}(\sigma)}\Tr\big[O^{|c|}\big] .
\label{eq:mps_weights}
\end{equation}
At $k=2$, $g_e=(\Tr O)^2$ and $g_F=\Tr(O^2)$.  A site with no insertion ($O=\openone$ in every copy) is bare, and it has $g_e=d^2$, $g_F=d$.  A traceless $O$ gives $g_e=0$, which is used for the Majorana bilinears of App.~\ref{app:beta}.

\subsection{Two replicas: strings of sites from an end}
\label{app:mps_k2}

At $k=2$ both the purity and the fermionic witness are evaluated on the open chain as a product of $2\times2$ transfer matrices, one per site.  Most sites carry no insertion and have the bare matrix $\mathcal T^{\openone}$.  The purity has a block of swap sites $\mathcal T^{\mathrm S}$, and each Majorana bilinear has a few sites that carry a Pauli operator.  Both calculations therefore reduce to one question: what does a string of identical sites give when it runs in from one end of the chain?  This subsection sets up the two matrices and the two ends and answers that question, and the next two subsections use the answer.

The product of the Weingarten and Gram matrices is $\mathrm{Wg}\,G_\chi=[(\chi^2-\tfrac1d)\openone+\chi(1-\tfrac1d)A_1]/[(\chi d)^2-1]$, and multiplying by ${\rm diag}(g_e,g_F)={\rm diag}(d^2,d)$ for the bare site gives
\begin{equation}
\begin{aligned}
\mathcal T^{\openone}&=\frac{1}{d^2\chi^2-1}\begin{pmatrix}d^2\chi^2{-}d & d\chi(d{-}1)\\[2pt]
\chi(d{-}1) & d\chi^2{-}1\end{pmatrix},\\
\lambda_+&=1,\qquad \lambda_-=\eta\equiv\frac{d(\chi^2-1)}{d^2\chi^2-1},
\end{aligned}
\label{eq:beta_T}
\end{equation}
which at $d=2$ is
$\bigl(\begin{smallmatrix}4\chi^2-2&2\chi\\ \chi&2\chi^2-1\end{smallmatrix}\bigr)/(4\chi^2-1)$.
The eigenvalue $1$ is exact: its left eigenvector $\langle\ell|\propto(\chi^2,\chi)=(1,0)\,G_\chi$ is the identity pairing written in the permutation basis, which passes through a bare site unchanged because the site is an isometry (App.~\ref{app:mps_T}).  The second eigenvalue $\eta<1$ is the rate at which everything else decays along a string of bare sites, and it sets the corrections from the far end of the chain in Eq.~\eqref{eq:mps_ent}, as in Ref.~\cite{haferkamp2021}.  Because $\mathcal T^{\openone}$ is $2\times2$ with eigenvalues $1$ and $\eta$, a string of $n$ bare sites is exactly
\begin{equation}
(\mathcal T^{\openone})^{n}=P+\eta^n(\openone-P),\qquad P=\frac{|r\rangle\langle\ell|}{\langle\ell|r\rangle},
\label{eq:mps_proj}
\end{equation}
with
\begin{equation}
\langle\ell|=(\chi,\,1),\quad |r\rangle=(d\chi,\,1),\quad
\langle\ell|r\rangle=d\chi^2+1
\label{eq:mps_fixed}
\end{equation}
the left and right eigenvectors of eigenvalue one in the $(e,F)$ basis.

The purity insertion $\mathrm{SWAP}$ exchanges the physical indices of the two copies and so only interchanges the roles of $e$ and $F$ in the trace factor, $g_e\leftrightarrow g_F$.  Its transfer matrix is therefore
\begin{equation}
\mathcal T^{\mathrm{S}}=X\,\mathcal T^{\openone}X ,\qquad
X=\begin{pmatrix}0&1\\1&0\end{pmatrix},
\label{eq:mps_Tswap}
\end{equation}
with the same eigenvalues and the eigenvectors $\langle\ell|X=(1,\chi)$ and $X|r\rangle=(1,d\chi)$, so a string of swap sites is a string of bare sites with $X$ on either side.

The two ends are the all-ones vectors $\langle u|$ and $|u\rangle$ of Eq.~\eqref{eq:mps_ends_open}.  It is convenient to absorb them into the first and last sites, which then become a row and a column,
\begin{equation}
\begin{aligned}
\mathcal T_1&=\langle u|\,{\rm diag}(g)\,\mathrm{Wg}(d)\,G_{\chi_1},\\
\mathcal T_N&={\rm diag}(g)\,\mathrm{Wg}(d\chi)\,|u\rangle .
\end{aligned}
\label{eq:mps_ends_gen}
\end{equation}
At $k=2$, $\langle u|=(1,1)$, with $(1,1)\,{\rm diag}(d^2,d)\,\mathrm{Wg}(d)=(1,0)$ and $\mathrm{Wg}(D)(1,1)^{\!\top}=(1,1)^{\!\top}/[D(D+1)]$, so for a bare and a swap site
\begin{equation}
\begin{aligned}
\mathcal T_1^{\openone}&=(\chi_1^2,\,\chi_1), &
\mathcal T_1^{\mathrm{S}}&=\mathcal T_1^{\openone}X,\\
\mathcal T_N^{\openone}&=\frac{(d,\,1)^{\!\top}}{\chi(d\chi+1)}, &
\mathcal T_N^{\mathrm{S}}&=X\,\mathcal T_N^{\openone}.
\end{aligned}
\label{eq:mps_ends}
\end{equation}

The two results we need are what a string of bare sites gives when it starts at either end,
\begin{equation}
\begin{aligned}
\mathcal T_1^{\openone}(\mathcal T^{\openone})^{n}&=\chi\langle\ell| ,\\
(\mathcal T^{\openone})^{n}\mathcal T_N^{\openone}&=\frac{|r\rangle}{\chi\langle\ell|r\rangle}+O(\eta^n) ,
\end{aligned}
\label{eq:mps_strings}
\end{equation}
the first exact once the bond has reached $\chi$.  A string of swap sites gives the same with $X$ on the outside [Eq.~\eqref{eq:mps_strings_swap} below].

The left result holds because each bare site keeps the row in the same form while the bond grows.  The first site is $\mathcal T_1^{\openone}=(\chi_1^2,\chi_1)=(1,0)\,G_{\chi_1}$.  On a row $(1,0)\,G_{\chi_{x-1}}$ the trace factor of the next site gives
\begin{equation}
(\chi_{x-1}^2,\ \chi_{x-1})\begin{pmatrix}d^2&0\\0&d\end{pmatrix}=(1,0)\,G_{d\chi_{x-1}} ,
\label{eq:mps_grow}
\end{equation}
the Weingarten matrix $\mathrm{Wg}(d\chi_{x-1})=G_{d\chi_{x-1}}^{-1}$ removes $G_{d\chi_{x-1}}$, and $G_{\chi_x}$ returns $(1,0)\,G_{\chi_x}=(\chi_x^2,\chi_x)$.  At $\chi_x=\chi$ this is $\chi\langle\ell|$.  For the right result, multiply Eq.~\eqref{eq:mps_proj} on the right by the last site,
\begin{equation}
(\mathcal T^{\openone})^{n}\mathcal T_N^{\openone}
=\frac{|r\rangle\,\langle\ell|\mathcal T_N^{\openone}}{\langle\ell|r\rangle}+O(\eta^n) .
\end{equation}
The leading term contains the number $\langle\ell|\mathcal T_N^{\openone}$, which the end site of Eq.~\eqref{eq:mps_ends} fixes,
\begin{equation}
\chi\langle\ell|\,\mathcal T_N^{\openone}
=\frac{\chi}{\chi(d\chi+1)}\,(\chi,\ 1)\begin{pmatrix}d\\ 1\end{pmatrix}=1 ,
\label{eq:mps_norm}
\end{equation}
so $\langle\ell|\mathcal T_N^{\openone}=1/\chi$ and the string gives $|r\rangle/(\chi\langle\ell|r\rangle)$.

Strings of swap sites follow from these because $X^2=\openone$.  With $\mathcal T^{\mathrm S}=X\mathcal T^{\openone}X$ and the swap end sites of Eq.~\eqref{eq:mps_ends}, the inner factors of $X$ cancel in pairs, $(X\mathcal T^{\openone}X)^n=X(\mathcal T^{\openone})^nX$, so that
\begin{equation}
\begin{aligned}
\mathcal T_1^{\mathrm S}(\mathcal T^{\mathrm S})^{n}&=\mathcal T_1^{\openone}(\mathcal T^{\openone})^{n}X=\chi\langle\ell|X ,\\
(\mathcal T^{\mathrm S})^{n}\mathcal T_N^{\mathrm S}&=X(\mathcal T^{\openone})^{n}\mathcal T_N^{\openone}\\
&=\frac{X|r\rangle}{\chi\langle\ell|r\rangle}+O(\eta^n) .
\end{aligned}
\label{eq:mps_strings_swap}
\end{equation}
With no insertion the two strings meet and Eq.~\eqref{eq:mps_norm} is the normalization of the average state.  A block $\mathcal M$ of inserted sites with bare strings on both sides gives
\begin{equation}
\chi\langle\ell|\,\mathcal M\,\frac{|r\rangle}{\chi\langle\ell|r\rangle}
=\frac{\langle\ell|\mathcal M|r\rangle}{\langle\ell|r\rangle}
\label{eq:mps_bulk}
\end{equation}
up to $O(\eta^n)$.  The purity (App.~\ref{app:mps_ent}) is a bare string from the left meeting a swap string from the right, and each term of the fermionic witness (App.~\ref{app:beta}) is a block $\mathcal M$ between two bare strings.

\subsection{Two replicas: the purity domain wall}
\label{app:mps_ent}

\begin{figure}[t]
\centering
\begin{tikzpicture}[site/.style={draw,rounded corners=1pt,minimum width=8mm,
   minimum height=6mm,font=\scriptsize},font=\small,scale=0.78,transform shape]
  \fill[black!5] (-0.2,-0.55) rectangle (4.75,1.55);
  \fill[blue!7]  (5.25,-0.55) rectangle (10.2,1.55);
  \node[site] (a0) at (0.6,0) {$\mathcal T_1^{\openone}$};
  \node       (ad) at (1.95,0) {$\cdots$};
  \node[site] (a1) at (3.3,0) {$\mathcal T^{\openone}$};
  \node[site] (a2) at (4.3,0) {$\mathcal T^{\openone}$};
  \node[site] (b0) at (5.7,0) {$\mathcal T^{\mathrm{S}}$};
  \node[site] (b1) at (6.9,0) {$\mathcal T^{\mathrm{S}}$};
  \node       (bd) at (8.2,0) {$\cdots$};
  \node[site] (b2) at (9.5,0) {$\mathcal T_N^{\mathrm{S}}$};
  \draw (a0.east)--(ad.west); \draw (ad.east)--(a1.west);
  \draw (a1.east)--(a2.west); \draw (a2.east)--(b0.west); \draw (b0.east)--(b1.west);
  \draw (b1.east)--(bd.west); \draw (bd.east)--(b2.west);
  \node[black!60,font=\footnotesize]      at (2.3,1.2) {$A$: identity sector $e$};
  \node[blue!60!black,font=\footnotesize] at (7.7,1.2) {$B$: swap sector $F$};
  \draw[very thick,red!70!black,dashed] (5.0,-0.85) -- (5.0,1.8);
  \node[red!70!black,font=\footnotesize] at (5.0,2.1) {cut};
  \draw[decorate,decoration={brace,mirror,amplitude=4pt}] (0.1,-0.7)--(4.7,-0.7)
    node[midway,below=5pt,font=\scriptsize] {$N_A$ sites};
  \draw[decorate,decoration={brace,mirror,amplitude=4pt}] (5.3,-0.7)--(9.9,-0.7)
    node[midway,below=5pt,font=\scriptsize] {$N_B$ sites};
\end{tikzpicture}
\caption{The purity as a domain wall.  Every site in $A$ carries $\mathcal T^{\openone}$ and every site in $B$ carries $\mathcal T^{\mathrm{S}}$, with the end sites $\mathcal T_1$ and $\mathcal T_N$ of Eq.~\eqref{eq:mps_ends}.  The bare sites bring the chain to $\chi\langle\ell|$, the swap sites relax towards $X|r\rangle$, and the purity is the overlap $\langle\ell|X|r\rangle/\langle\ell|r\rangle$ at the cut up to a correction $\propto\eta^{N_B-1}$, Eq.~\eqref{eq:mps_ent}.}
\label{fig:mps_wall}
\end{figure}
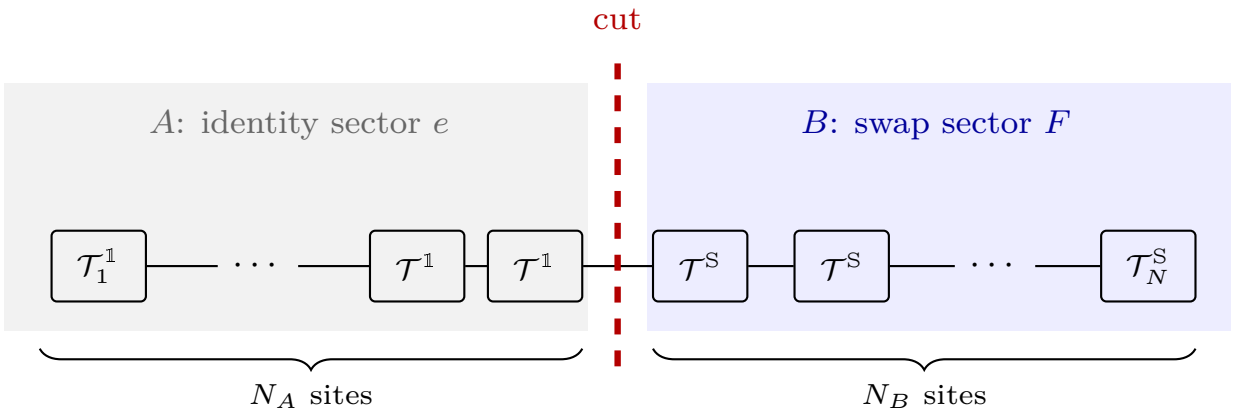

For a pure state $\Tr\rho_A^2=\Tr\rho_B^2$, so the swap can be placed on either side of the cut.  We place it on $B$: every site in $A$ carries $\mathcal T^{\openone}$ and every site in $B$ carries $\mathcal T^{\mathrm{S}}$ (Fig.~\ref{fig:mps_wall}).  The chain is then a string of bare sites from the left end meeting a string of swap sites from the right end, and with $A$ long enough for its bond to reach $\chi$, Eqs.~\eqref{eq:mps_strings} and \eqref{eq:mps_strings_swap} give
\begin{equation}
\begin{aligned}
\E\,\Tr\rho_A^2
&=\bigl[\mathcal T_1^{\openone}(\mathcal T^{\openone})^{N_A-1}\bigr]\,
 \bigl[(\mathcal T^{\mathrm{S}})^{N_B-1}\mathcal T_N^{\mathrm{S}}\bigr]\\
&=\chi\langle\ell|\,\frac{X|r\rangle}{\chi\langle\ell|r\rangle}+O(\eta^{N_B-1})\\
&=\frac{\langle\ell|X|r\rangle}{\langle\ell|r\rangle}+O(\eta^{N_B-1}) .
\end{aligned}
\nonumber
\end{equation}
The purity is the overlap of the two fixed points at the cut, and the correction decays as $B$ grows.  With Eq.~\eqref{eq:mps_fixed}, $\langle\ell|X|r\rangle=\chi(d+1)$, so for a long $B$
\begin{equation}
\E\,\Tr\rho_A^2\to\frac{\chi(d+1)}{d\chi^2+1}
=\frac{d+1}{\chi d}\Big[1+O\big(\tfrac1{\chi^2 d}\big)\Big],
\label{eq:mps_ent}
\end{equation}
so that $S_2\to\log_2[\chi d/(d+1)]$, Eq.~(39) of Ref.~\cite{haferkamp2021}.  As the wall stays at the cut, the deficit is intensive.  The purity is the one insertion of the three that does not sit at every site. Note that  \eqref{eq:mps_ent} can also be obtained from the random-matrix (Marchenko--Pastur) distribution of the Schmidt spectrum ~\cite{TypicalEntanglement}. 

\subsection{Two replicas: the fermionic deficit}
\label{app:beta}

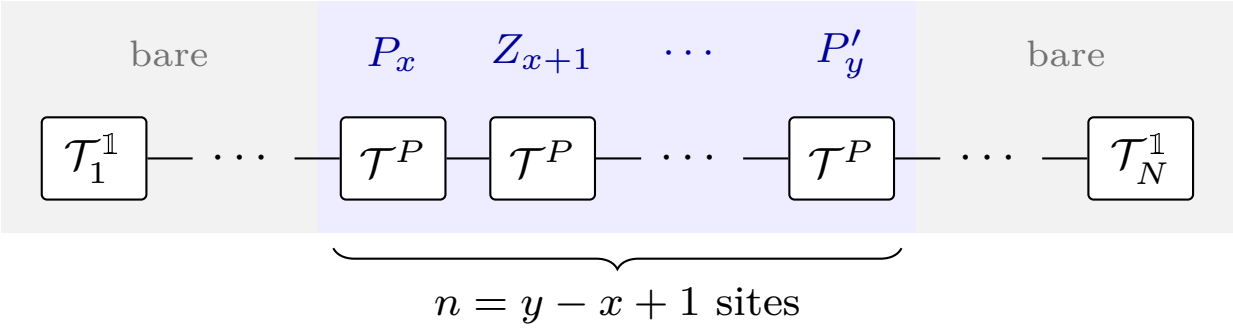
\begin{figure}[t]
\centering
\resizebox{\columnwidth}{!}{\begin{tikzpicture}[site/.style={draw,rounded corners=1pt,minimum width=7mm,
   minimum height=5.5mm,inner sep=1pt,font=\footnotesize,fill=white},
   op/.style={font=\footnotesize,blue!60!black},font=\small,x=10mm]
  \fill[black!5]  (-0.62,-0.5) rectangle (1.5,1.05);
  \fill[blue!7]   (1.5,-0.5)  rectangle (5.5,1.05);
  \fill[black!5]  (5.5,-0.5)  rectangle (7.62,1.05);
  \node[site] (s0) at (0,0) {$\mathcal T_1^{\openone}$};
  \node       (d0) at (1,0) {$\cdots$};
  \node[site] (s1) at (2,0) {$\mathcal T^P$};
  \node[site] (s2) at (3,0) {$\mathcal T^P$};
  \node       (sd) at (4,0) {$\cdots$};
  \node[site] (s3) at (5,0) {$\mathcal T^P$};
  \node       (d1) at (6,0) {$\cdots$};
  \node[site] (s4) at (7,0) {$\mathcal T_N^{\openone}$};
  \draw (s0)--(d0)--(s1)--(s2)--(sd)--(s3)--(d1)--(s4);
  \node[op] at (2,0.7) {$P_x$};
  \node[op] at (3,0.7) {$Z_{x+1}$};
  \node[op] at (4,0.7) {$\cdots$};
  \node[op] at (5,0.7) {$P'_y$};
  \node[black!55,font=\scriptsize] at (0.5,0.7) {bare};
  \node[black!55,font=\scriptsize] at (6.5,0.7) {bare};
  \draw[decorate,decoration={brace,mirror,amplitude=4pt}] (1.6,-0.6)--(5.4,-0.6)
    node[midway,below=4pt,font=\footnotesize] {$n=y-x+1$ sites};
\end{tikzpicture}}
\caption{The two-copy average of a Majorana bilinear, the string $P_xZ_{x+1}\cdots Z_{y-1}P'_y$ with $P,P'\in\{X,Y\}$.  Every site of the string (shaded) carries the same matrix $\mathcal T^P$, whichever Pauli sits there.  The sites outside it are bare, with the end sites of Eq.~\eqref{eq:mps_ends}.  Deep in the bulk the bare sites bring the chain to $\langle\ell|$ and $|r\rangle$ on either side of the string, which then contributes $\lambda_Z^{\,n-1}/(2\chi^2+1)$, Eq.~\eqref{eq:beta_string}.}
\label{fig:mps_jw}
\end{figure}

The fermionic witness of Eq.~\eqref{eq:insertions} is $W_{\rm ferm}=N\langle\varepsilon^2\rangle$, and its average is a sum of two-copy averages of single bilinears,
\begin{equation}
\E\langle\varepsilon^2\rangle=\frac1N\sum_{i<j}\E\big[\langle \mathrm{i}\gamma_i\gamma_j\rangle^2\big] .
\label{eq:beta_W}
\end{equation}
Since $F_1=N(1-\langle\varepsilon^2\rangle)$, this is the fermionic deficit $\delta F_1/N$ of the bond dial (Sec.~\ref{sec:mps}), and Eq.~\eqref{eq:G} gives $G_2\approx-\log_2\E\langle\varepsilon^2\rangle$ while $\E\langle\varepsilon^2\rangle\gg2N/D$.

Under the Jordan--Wigner map $\gamma_{2x-1}=Z^{<x}X_x$, $\gamma_{2x}=Z^{<x}Y_x$ the on-site bilinear is $\mathrm{i}\gamma_{2x-1}\gamma_{2x}=-Z_x$, and a bilinear joining sites $x<y$ is the string $P_x Z_{x+1}\cdots Z_{y-1}P'_y$ with $P,P'\in\{X,Y\}$, four strings for each pair of sites (Fig.~\ref{fig:mps_jw}).  In the average each site of a string carries $\mathcal T^O={\rm diag}(g_e(O),g_F(O)) \times \mathrm{Wg} \times G_\chi$ with its Pauli $O$ in both copies, and every other site is bare.  The trace factor follows from the two pairings of the physical index (Fig.~\ref{fig:mps_filter}).  The pairing $e$ closes each copy on itself, $g_e(O)=(\Tr O)^2$, and the swap $F$ joins the two copies into one loop, $g_F(O)=\Tr(O^2)$.  Every Pauli in a string is traceless and squares to the identity, so $g_e=0$ and $g_F=\Tr\openone=2$, and $X$, $Y$ and $Z$ all have the trace factor ${\rm diag}(0,2)$.  At $d=2$ the Weingarten matrix is the inverse of the Gram matrix at dimension $2\chi$, so in the $(e,F)$ basis
\begin{equation}
\begin{aligned}
\mathcal T^P&={\rm diag}(0,2)\,\mathrm{Wg}(2\chi)\,G_\chi\\
&=\frac{{\rm diag}(0,2)}{4\chi^2-1}\begin{pmatrix}1&-\tfrac1{2\chi}\\[2pt]-\tfrac1{2\chi}&1\end{pmatrix}\!\begin{pmatrix}\chi^2&\chi\\ \chi&\chi^2\end{pmatrix}\\
&=\frac{{\rm diag}(0,2)}{4\chi^2-1}\begin{pmatrix}\chi^2-\tfrac12&\tfrac{\chi}2\\[2pt]\tfrac{\chi}2&\chi^2-\tfrac12\end{pmatrix}\\
&=\frac{1}{4\chi^2-1}\begin{pmatrix}0&0\\ \chi&2\chi^2-1\end{pmatrix} .
\end{aligned}
\label{eq:beta_TP_calc}
\end{equation}
The trace factor $g$ removes the first row of $\mathrm{Wg}\,G_\chi$, $\mathcal T^P$ has rank one,
\begin{equation}
\begin{aligned}
\mathcal T^P&=|f\rangle\langle v| ,\\
\langle v|&=\frac{(\chi,\,2\chi^2-1)}{4\chi^2-1},\qquad |f\rangle=\begin{pmatrix}0\\ 1\end{pmatrix},\\
\lambda_Z&=\langle v|f\rangle=\frac{2\chi^2-1}{4\chi^2-1}\ \xrightarrow{\ \chi\to\infty\ }\ \tfrac12 .
\end{aligned}
\label{eq:beta_lamZ}
\end{equation}
A string of $n$ such sites therefore reduces to $(\mathcal T^P)^{n}=|f\rangle\langle v|f\rangle^{n-1}\langle v| =\lambda_Z^{\,n-1}|f\rangle\langle v|$.  As shown in Eq.~\eqref{eq:mps_bulk}, a string deep in the bulk sits between $\langle\ell|=(\chi,1)$ and $|r\rangle=(2\chi,1)$ and is divided by $\langle\ell|r\rangle=2\chi^2+1$.  Since $\langle\ell|f\rangle=\langle v|r\rangle=1$, a string of $n$ sites contributes
\begin{equation}
\frac{\langle\ell|(\mathcal T^P)^{n}|r\rangle}{\langle\ell|r\rangle}
=\frac{\lambda_Z^{\,n-1}}{2\chi^2+1} .
\label{eq:beta_string}
\end{equation}
For $n=1$ this is the on-site amplitude,
\begin{equation}
\E[\langle Z_x\rangle^2]=\frac{1}{2\chi^2+1}=\tfrac12\chi^{-2}+O(\chi^{-4}),
\label{eq:beta_onsite}
\end{equation}
which respects the single-site bound $2\chi^{-2}\Tr[O^2]$ of Ref.~\cite{haferkamp2021}.

A pair of sites $n-1$ apart carries four strings of $n$ sites, so per site Eq.~\eqref{eq:beta_W} is the on-site term plus a geometric series,
\begin{equation}
\begin{aligned}
\E\langle\varepsilon^2\rangle
&=\frac{1}{2\chi^2+1}\Big[1+4\sum_{n\ge2}\lambda_Z^{\,n-1}\Big]\\
&=\frac{1}{2\chi^2+1}\Big[1+\frac{4\lambda_Z}{1-\lambda_Z}\Big]\\
&=\frac{5\chi^2-2}{\chi^2(2\chi^2+1)}
=\tfrac52\chi^{-2}\Big[1-\frac{9}{10\chi^2}+O(\chi^{-4})\Big],
\end{aligned}
\label{eq:beta_result}
\end{equation}
up to boundary terms of relative order $1/N$.  Since $\E\langle\varepsilon^2\rangle$ is the deficit $\delta F_1/N$ [Eq.~\eqref{eq:beta_W}], this is $\delta F_1/N\propto\chi^{-2}$, the exponent $\beta_1=2$ found numerically in Ref.~\cite{Sierant2026Jan}.  The power of $\chi$ comes from the end-site weight $1/(2\chi^2+1)\simeq\tfrac12\chi^{-2}$ that every string carries, while the sum over string lengths converges to a $\chi$-independent constant because $\lambda_Z<\tfrac12$.  At large $\chi$ the on-site term contributes $\tfrac12$ of the total $\tfrac52$ and the longer strings the remaining $2$.  The decay $\lambda_Z$ and the end-site weight are the $\chi$-independent correlation length and the $\chi^{-2}$ correlator prefactor observed in Ref.~\cite{Sierant2026Jan}.

\subsection{Four replicas: the non-stabilizerness gap}
\label{app:mps}

\begin{figure}[t]
\centering
\includegraphics[width=\columnwidth]{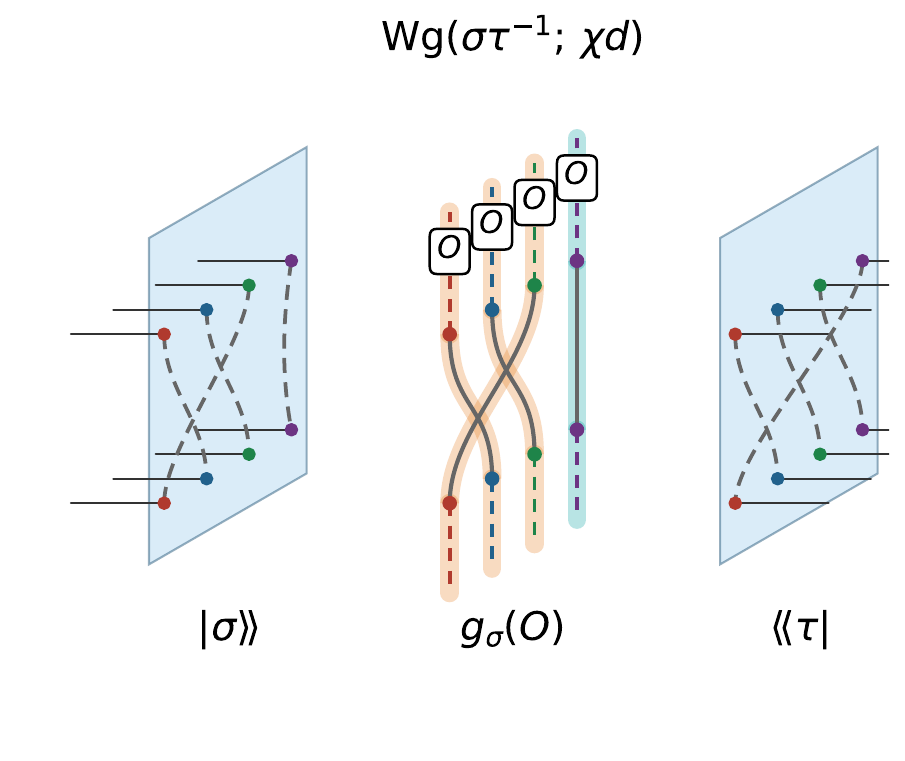}
\caption{One term of the four-copy sum Eq.~\eqref{eq:avgT}, exploded into its three factors, in the notation of Figs.~\ref{fig:weingarten_term}--\ref{fig:mps_filter} (copies $1$ red, $2$ blue, $3$ green, $4$ purple). The left bond face and the physical card carry the same $\sigma$, here $\sigma=(123)$, because the isometry's output legs are paired together.  The right face carries an independent $\tau$, here a $4$-cycle, and the mismatch costs $\mathrm{Wg}(\sigma\tau^{-1};\chi d)$.  On the physical card the halos trace the closed loops of Eq.~\eqref{eq:mps_weights}, one through three boxes and one through a single box, $g_\sigma(O)=\Tr[O^3]\Tr[O]$.  For the non-stabilizer witness $O$ is the shared Pauli, summed over $\{\openone,X,Y,Z\}$.  Contracting the right face with the left face of the next site gives the Gram entry $\chi^{c(\tau^{-1}\sigma')}$ as in Fig.~\ref{fig:mps_gram}.}
\label{fig:k4term}
\end{figure}

For the non-stabilizer witness every site carries the same insertion, the single-site factor $\sum_{P\in\{\openone,X,Y,Z\}}P^{\otimes4}$ of $\mathcal O_{\rm stab}$ in Eq.~\eqref{eq:insertions}, in which each Pauli acts on all four copies and the four Paulis are summed.  A site between two bonds of dimension $\chi$ contributes $\mathcal T={\rm diag}(g_\sigma)\,\mathrm{Wg}(2\chi)\,G_\chi$, the $24\times24$ matrix of Eq.~\eqref{eq:mps_M} at $k=4$, $d=2$.  The $\chi$ dependence of the deficit is set by the largest eigenvalue of $\mathcal T$, which we read off its spectrum.  The open and periodic chains share the rate $\log\lambda_{\max}$ but differ in the distance from the Haar value at fixed $N$, as the end of this subsection shows. One of the $24^2$ terms of the site average is drawn in Fig.~\ref{fig:k4term}.  This subsection evaluates the three factors one at a time, multiplies them, and then estimates the spectrum from the result, following the two-copy template of App.~\ref{app:mps_factors}.

\paragraph{The five cycle types.}
Every permutation of four objects is a product of disjoint cycles, and the three factors of $\mathcal T$ depend on a permutation only through the lengths of its cycles.  In cycle notation, $(12)$ swaps copies $1$ and $2$ and fixes copies $3$ and $4$, $(12)(34)$ swaps two disjoint pairs, $(123)$ sends $1\to2\to3\to1$ and fixes $4$, and $(1234)$ cycles all four.  Two permutations have the same cycle type when their cycles have the same lengths.  We label a type by these lengths, with repeats written as powers, so that $2\,1^2$ is one cycle of length two and two of length one.  The $24$ permutations fall into five types:
\begin{center}\footnotesize\setlength{\tabcolsep}{3pt}
\begin{tabular}{@{}llcc@{}}
type & example & number & cycles $c$\\
\hline
$1^4$ (identity) & $e$ & $1$ & $4$\\
$2\,1^2$ (transposition) & $(12)$ & $6$ & $3$\\
$2^2$ (double transposition) & $(12)(34)$ & $3$ & $2$\\
$3\,1$ ($3$-cycle) & $(123)$ & $8$ & $2$\\
$4$ ($4$-cycle) & $(1234)$ & $6$ & $1$
\end{tabular}
\end{center}
The last column is the cycle count of Eq.~\eqref{eq:mps_gram}.  The trace factor depends only on the type of $\sigma$, and the Gram and Weingarten matrices depend on the pair $(\sigma,\tau)$ only through the type of the relative permutation $\sigma^{-1}\tau$.

\paragraph{The trace factor.}
Equation~\eqref{eq:mps_weights} assigns to $\sigma$ a sum over the four Paulis of a product over the cycles of $\sigma$, one factor $\Tr[P^{|c|}]$ per cycle.  An odd power has trace $2$ for $P=\openone$ and $0$ for $X,Y,Z$, and an even power has trace $2$ for all four.  A cycle of odd length therefore keeps only $P=\openone$, and $X$, $Y$, $Z$ contribute only when every cycle is even.  The identity (lengths $1,1,1,1$) gives $g=2^4=16$, a transposition ($2,1,1$) gives $2^3=8$, and a $3$-cycle ($3,1$) gives $2^2=4$.  A double transposition ($2,2$) keeps all four Paulis, each giving $(\Tr P^2)^2=4$, so $g=16$. A $4$-cycle keeps all four, each giving $\Tr P^4=2$, so $g=8$.  Hence
\begin{equation}
g_\sigma=\begin{cases}
16 & \sigma\ \text{of type } 1^4 \text{ or } 2^2,\\
8 & \sigma\ \text{of type } 2\,1^2 \text{ or } 4,\\
4 & \sigma\ \text{of type } 3\,1.
\end{cases}
\label{eq:mps_g4}
\end{equation}
The three double transpositions have the same weight as the identity. This gives the fourfold degeneracy that is split in the spectrum below.

\paragraph{The bond Gram matrix.}
For each cycle type $C$, numbered $1,\dots,5$ in the order of the table, let $Z_C$ be the $24\times24$ matrix with a one at $(\sigma,\tau)$ when $\sigma^{-1}\tau$ is of type $C$ and zero otherwise.  Then $Z_1=\openone$, each row of $Z_C$ contains as many ones as there are permutations of type $C$, and any matrix whose entry depends only on the type of $\sigma^{-1}\tau$ is a combination of the five $Z_C$.  The Gram matrix is one.  Equation~\eqref{eq:mps_gram} gives $[G_x]_{\sigma\tau}=x^{c(\sigma^{-1}\tau)}$, and with the cycle counts $4,3,2,2,1$ of the table,
\begin{equation}
\begin{aligned}
G_x&=x^4\Big(\openone+\frac{Z_2}{x}+\frac{Z_3+Z_4}{x^2}+\frac{Z_5}{x^3}\Big)\\
&\equiv x^4\Big(\openone+\frac{A_1}{x}+\frac{A_2}{x^2}+\frac{A_3}{x^3}\Big),
\end{aligned}
\label{eq:mps_gramexp}
\end{equation}
where $A_d$ collects the types reached by $d=4-c$ transpositions, so that each transposition separating $\sigma$ from $\tau$ costs a factor $1/x$.  This is exact, and it is the four-copy counterpart of Eq.~\eqref{eq:mps_G2}.  At $x=\chi$ it is the Gram matrix, and at $x=2\chi$ it is the matrix whose inverse is the Weingarten matrix.

\paragraph{The Weingarten matrix.}
$\mathrm{Wg}(2\chi)$ is the inverse of $G_{2\chi}$.  At large $\chi$ the bracket of Eq.~\eqref{eq:mps_gramexp} is the identity plus a small correction, so the inverse is a geometric series in that correction.  At two copies the series stopped after one step because $A_1^2=\openone$, Eq.~\eqref{eq:mps_Wg2}.  At four copies $A_1^2$ is not the identity and the series does not stop, but the deficit is of order $1/\chi^2$ and only the first three terms are needed.  Writing $\Delta=A_1/2\chi+A_2/4\chi^2+A_3/8\chi^3$ for the correction in $G_{2\chi}=(2\chi)^4(\openone+\Delta)$ and expanding $(\openone+\Delta)^{-1}=\openone-\Delta+\Delta^2-\cdots$,
\begin{equation}
\mathrm{Wg}(2\chi)=\frac{1}{16\chi^4}\Big[\openone-\frac{A_1}{2\chi}
+\frac{A_1^2-A_2}{4\chi^2}+O(\chi^{-3})\Big],
\label{eq:mps_Wgseries}
\end{equation}
the $A_1^2$ coming from $\Delta^2$ and the $-A_2$ from $-\Delta$.  The series needs the square of $A_1$.  Its entry at $(\sigma,\tau)$ counts the permutations one transposition away from both $\sigma$ and $\tau$, that is, the ways of reaching $\sigma^{-1}\tau$ by two transpositions in a row.  Two transpositions return to the start in $6$ ways, one for each transposition undone, reach a given double transposition in $2$ ways, $(12)(34)=(12)\cdot(34)=(34)\cdot(12)$, reach a given $3$-cycle in $3$ ways, and by parity reach nothing else, so
\begin{equation}
A_1^2=6\,\openone+2Z_3+3Z_4 .
\label{eq:mps_A1sq}
\end{equation}
The same counting gives every product of the $Z_C$ as a combination of them, the multiplication table of the class sums of $\mathfrak S_4$~\cite{JamesKerber1981}, and solving with it gives the exact inverse as five rational functions of $2\chi$~\cite{collins2006,CollinsMatsumotoNovak2022}, which we use below for the finite-$\chi$ numerics.

\paragraph{The product.}
Multiplying the three factors, we can pull out a prefactor $\chi^4/16\chi^4=1/16$ and then combine the two $ 1/\chi$ series.  The first-order terms are $A_1/\chi$ from the Gram matrix and $-A_1/2\chi$ from the Weingarten matrix, which add to $A_1/2\chi$.  At second order there are three terms, $A_2/\chi^2$ from the Gram matrix, $(A_1^2-A_2)/4\chi^2$ from the Weingarten matrix, and the cross term $-A_1^2/2\chi^2$, which add to $(\tfrac34A_2-\tfrac14A_1^2)/\chi^2$. Hence
\begin{equation}
\begin{aligned}
\mathcal T&=\tfrac1{16}{\rm diag}(g_\sigma)\Big[\openone+\tfrac{A_1}{2\chi}\\
&\qquad+\tfrac1{\chi^2}\big(\tfrac34A_2-\tfrac14A_1^2\big)+O(\chi^{-3})\Big]\\
&\equiv\mathcal T^{(0)}+\tfrac{1}{\chi}\mathcal T^{(1)}+\tfrac{1}{\chi^2}\mathcal T^{(2)}+\cdots .
\end{aligned}
\label{eq:mps_Texpand}
\end{equation}
With Eq.~\eqref{eq:mps_A1sq} the second-order bracket is $\tfrac34(Z_3+Z_4)-\tfrac14(6\openone+2Z_3+3Z_4)=-\tfrac32\openone+\tfrac14Z_3$, and
\begin{equation}
\mathcal T^{(2)}=\tfrac1{16}{\rm diag}(g_\sigma)\big(-\tfrac32\openone+\tfrac14Z_3\big).
\label{eq:mps_T2}
\end{equation}
The class matrices are symmetric and commute, so $\mathrm{Wg}\,G_\chi$ is symmetric.  As $\mathcal T$ is similar to a symmetric matrix, we can therefore be sure its spectrum is real.

\paragraph{The spectrum.}
For long chains $\Tr\,\mathcal T^N$ is dominated by the largest eigenvalues of $\mathcal T$.  At leading order $\mathcal T^{(0)}$ is diagonal with eigenvalues $g_\sigma/16$.  These are unity on the four elements $\mathcal P=\{e,(12)(34),(13)(24),(14)(23)\}$, $\tfrac12$ on the six transpositions and the six $4$-cycles, and $\tfrac14$ on the eight $3$-cycles, so that
\begin{equation}
\Tr\,\big(\mathcal T^{(0)}\big)^N=4+12\cdot2^{-N}+8\cdot4^{-N} .
\label{eq:mps_floor}
\end{equation}
The four unit eigenvalues give the Haar floor $W_{\rm stab}\to4$, from the identity and the three double transpositions, the same count as in Sec.~\ref{sec:mag_law}, and the other twenty are suppressed as $2^{-N}$.  The deficit is the splitting of these four eigenvalues at finite $\chi$, which we obtain by degenerate perturbation theory in $1/\chi$.

The four elements of $\mathcal P$ are the identity and the three ways of exchanging the copies in two pairs.  Any two distinct elements differ by one more such double exchange.  The difference $\sigma^{-1}\tau$ between two distinct elements of $\mathcal P$ is therefore always a double transposition, never a single transposition, a $3$-cycle or a $4$-cycle.

Relabelling every permutation $\sigma\to\sigma\pi$ with a fixed $\pi\in\mathcal P$ permutes the four elements of $\mathcal P$ among themselves, and it leaves $\mathcal T$ unchanged, since it changes neither the trace factor $g_\sigma$ nor the cycle type of $\sigma^{-1}\tau$. The combinations of the four elements of $\mathcal P$ that $\mathcal T$ preserves are therefore of two kinds.  The \emph{symmetric combination} $\sum_{\pi\in\mathcal P}|\pi\rangle\!\rangle$ has equal weight on the four elements of $\mathcal P$ and is unchanged by the relabelling.  The other three have weights that sum to zero, such as $(1,1,-1,-1)$ on $\bigl(e,(12)(34),(13)(24),(14)(23)\bigr)$, and each changes sign under some of these relabellings.

Restricted to $\mathcal P$, the class matrices are therefore $Z_3|_{\mathcal P}=J-\openone$, with $J$ the $4\times4$ all-ones matrix, which links every pair of elements equally, and $Z_2|_{\mathcal P}=Z_4|_{\mathcal P}=Z_5|_{\mathcal P}=0$. The first-order term $\mathcal T^{(1)}$ is built on $A_1=Z_2$.  It takes an element of $\mathcal P$ only into the set $\mathcal R$ of transpositions and $4$-cycles, where $g_\sigma=8$, so $\mathcal P\mathcal T^{(1)}\mathcal P=0$ and the degeneracy is lifted at second order.  There are two contributions, the direct term $\mathcal T^{(2)}$ and the path in which $\mathcal T^{(1)}$ takes $\mathcal P$ into $\mathcal R$ and a second $\mathcal T^{(1)}$ brings it back,
\begin{equation}
H_{\rm eff}=\mathcal P\,\mathcal T^{(2)}\,\mathcal P
+\mathcal P\,\mathcal T^{(1)}(\openone-\mathcal T^{(0)})^{-1}\mathcal Q\,\mathcal T^{(1)}\,\mathcal P ,
\label{eq:mps_Heff}
\end{equation}
with $\mathcal Q=\openone-\mathcal P$, where $\openone-\mathcal T^{(0)}$ plays the part of the energy denominator.  The direct term, at $g_\sigma=16$, is Eq.~\eqref{eq:mps_T2} restricted to $\mathcal P$, $-\tfrac32\openone+\tfrac14(J-\openone)$.  In the second term the unperturbed eigenvalue on $\mathcal R$ is $\tfrac12$, so $(\openone-\mathcal T^{(0)})^{-1}=2$ there.  The blocks of $\mathcal T^{(1)}$ are $\tfrac12A_1$ from $\mathcal R$ to $\mathcal P$ and $\tfrac14A_1$ from $\mathcal P$ to $\mathcal R$, so the path contributes $\tfrac14A_1^2|_{\mathcal P} =\tfrac14(6\openone+2Z_3)|_{\mathcal P}=\openone+\tfrac12J$.  In the sum the diagonal parts, $-\tfrac32$ and $+\tfrac32$, cancel, and the off-diagonal parts, $\tfrac14$ and $\tfrac12$, add,
\begin{equation}
H_{\rm eff}=\tfrac34(J-\openone).
\label{eq:mps_Hval}
\end{equation}
Every pair of elements of $\mathcal P$ is coupled with the same strength $\tfrac34$, of which $\tfrac14$ is the direct term and $\tfrac12$ the excursion through $\mathcal R$.  The symmetric combination, coupled to its three partners, rises by $3\cdot\tfrac34=\tfrac94$, and the three zero-sum combinations fall by $\tfrac34$,
\begin{equation}
\begin{aligned}
\lambda_{\max}(\chi)&=1+\frac{9}{4\chi^2}+O(\chi^{-4}),\\
\delta M(\chi)&=N\log_2\lambda_{\max}=\frac{9}{4\ln2}\,\frac N{\chi^2}+O(\chi^{-4}),
\end{aligned}
\label{eq:lammax}
\end{equation}
which is Eq.~\eqref{eq:mps_deficit}.

The $24$-component transfer matrix for the non-stabilizerness of random MPS was introduced in Ref.~\cite{chen2024rmps}, on the periodic chain, where it gave a lower bound on the non-stabilizerness.  The eigenvalue $1+9/4\chi^2$ was first obtained in Ref.~\cite{lami2025cmps} by a symbolic large-$\chi$ expansion of the full $24\times24$ matrix, which also gives the next two orders,
\begin{equation}
\lambda_{\max}(\chi)=1+\frac{9}{4\chi^2}-\frac{171}{16\chi^4}
+\frac{5265}{64\chi^6}+O(\chi^{-8}),
\label{eq:lammax_lami}
\end{equation}
and a $1/\chi^2$ convergence of the non-stabilizerness has also been seen in a different setting, for DMRG approximations of ground states at critical points~\cite{frau2024}.  The reduction to the four elements of $\mathcal P$ shows where the leading coefficient comes from, and the higher orders are those of Ref.~\cite{lami2025cmps}, checked against the exact matrix below.  Any ensemble whose site average is invariant under unitaries on the bond has the same permutation states and the same floor, and the coefficient $9/4$ is fixed by the Weingarten weights of the Haar isometry.

\paragraph{The exact matrix.}
Replacing the series of Eq.~\eqref{eq:mps_Wgseries} by the exact Weingarten function~\cite{collins2006,CollinsMatsumotoNovak2022}, the product ${\rm diag}(g)\,\mathrm{Wg}(2\chi)\,G_\chi$ can be evaluated in closed form at every $\chi$,
\begin{equation}
\begin{gathered}
\mathcal T=\frac{{\rm diag}(g_\sigma)\sum_C h_C\,Z_C}{16\,(4\chi^2-1)(4\chi^2-9)},
\\[4pt]
\begin{array}{c|c|c|c}
\text{type C} & c & g & h\\\hline
1^4 & 4 & 16 & 16\chi^4-64\chi^2+66\\
2\,1^2 & 3 & 8 & 8\chi^3-20\chi\\
2^2 & 2 & 16 & 4\chi^2-6\\
3\,1 & 2 & 4 & 3\\
4 & 1 & 8 & -2\chi
\end{array}
\end{gathered}
\label{eq:mps_closed}
\end{equation}
so that the entry at $(\sigma,\tau)$ is $g_\sigma h_C$ over the denominator, with $g$ read off the type of the row permutation $\sigma$ and $h$ off the type $C$ of $\sigma^{-1}\tau$.  As in the expansion, the diagonal entry at $\sigma=e$ tends to $1$ and the entry between $e$ and a transposition is of order $1/2\chi$.  The table reproduces the numerically assembled ${\rm diag}(g)\,\mathrm{Wg}(2\chi)\,G_\chi$ to machine precision, and its leading eigenvalue gives the annealed rates compared with the typical ones at the end of this subsection.  At large $\chi$ this eigenvalue reproduces Eq.~\eqref{eq:lammax_lami}, the difference falling as $\chi^{-8}$.  At the small bond dimensions simulated here the series converges slowly or not at all, and the exact matrix is needed.

At every $\chi\ge2$ the leading eigenvalue can be found exactly by diagonalising a $3\times3$ matrix.  At large $\chi$ its eigenvector is the symmetric combination $\sum_{\pi\in\mathcal P}|\pi\rangle\!\rangle$ of Eq.~\eqref{eq:mps_Hval}.  At finite $\chi$ this no longer holds, since $\mathcal T$ also carries weight away from $\mathcal P$.  Starting from the symmetric combination, however, every application of $\mathcal T$ gives a vector with only three values, one on the four elements of $\mathcal P$, a second on the twelve transpositions and four-cycles, and a third on the eight three-cycles.  This follows from two symmetries.  $\mathcal T$ is unchanged when every permutation is conjugated, $\sigma\to\rho\sigma\rho^{-1}$ with $\rho\in\mathfrak S_4$, and when it is relabelled, $\sigma\to\sigma\pi$ with $\pi\in\mathcal P$.  The symmetric combination is unchanged by both, so every vector obtained from it by applying $\mathcal T$ is too.  The first symmetry makes the entries equal within each cycle type.  The second also makes them equal between the identity and the double transpositions, and between the transpositions and the four-cycles, since $(12)\cdot(13)(24)$ is a four-cycle.  Repeated application converges to the leading eigenvector, which therefore has this form too.  We write such a vector as its three values $(x_1,x_2,x_3)$, so that the symmetric combination is $(1,0,0)$.  On these three values $\mathcal T$ acts as the matrix
\begin{align}
& \mathcal T_3 = \frac{1}{(4\chi^2-1)(4\chi^2-9)} \times \nonumber\\ &
\begin{pmatrix}
4(w+12) & 12\chi u & 24\\
2\chi u & 2(w+18) & 4\chi u\\
3 & 3\chi u & w+15
\end{pmatrix}
\label{eq:mps_T3}
\end{align}
with $u\equiv4\chi^2-11$ and $w\equiv4\chi^4-13\chi^2$, whose first column is the image of the symmetric combination.  The leading eigenvalue of $\mathcal T$ is therefore the largest eigenvalue of $\mathcal T_3$.  Writing $\lambda_{\max}=1+\epsilon$, the characteristic polynomial of $\mathcal T_3$ makes $\epsilon$ the largest root of
\begin{equation}
\begin{aligned}
&(4\chi^2-9)(4\chi^2-1)^2\epsilon^3\\
&\quad+(4\chi^2-1)(20\chi^4-29\chi^2-72)\epsilon^2\\
&\quad+3(8\chi^6-42\chi^4+64\chi^2-51)\epsilon\\
&\quad-27(2\chi^4-5\chi^2-2)=0,
\end{aligned}
\label{eq:lammax_cubic}
\end{equation}
whose expansion in $1/\chi^2$ is Eq.~\eqref{eq:lammax_lami}.  The root lies below $1+9/4\chi^2$ at every $\chi$, and the two agree only once $\chi$ is large.  The three zero-sum combinations lie outside the space of $\mathcal T_3$, and their common eigenvalue is $1-3/(4\chi^2-1)$ exactly.

\paragraph{The open and periodic chains.}
Deep in the bulk of a chain, the open and the periodic cases are built using the same transfer matrix $\mathcal T$, so on either chain $\langle W_{\rm stab}\rangle$ is a combination of powers of its eigenvalues.  However,  the two chains differ in which eigenvalues appear.

\begin{figure}[t]
\centering
\includegraphics{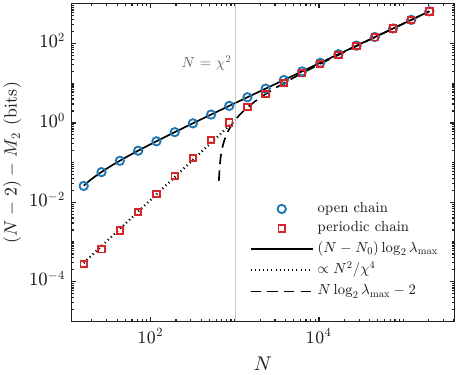}
\caption{Distance of the non-stabilizerness of random MPS from its Haar value, $M_2^{\rm Haar}-M_2=(N-2)-M_2=\log_2(\langle W_{\rm stab}\rangle/4)$, against chain length at $\chi=32$, from the averaged site matrices with no sampling and no expansion in $1/\chi$.  Circles: open chain, with the form $(N-N_0)\log_2\lambda_{\max}$ of Eq.~\eqref{eq:mps_open} at $N_0=\log_2\chi+\tfrac83$.  Squares: periodic chain, with a line proportional to $N^2/\chi^4$ for $N<\chi^2$ and the form $N\log_2\lambda_{\max}-2$ beyond it.}
\label{fig:mps_openper}
\end{figure}

On the periodic chain the trace runs over every eigenvalue once, $\langle W_{\rm stab}\rangle=\Tr\,\mathcal T^N=\sum_k\lambda_k^N$.  The four eigenvalues close to unity are $\lambda_{\max}=1+\epsilon_1$ of the symmetric combination, Eq.~\eqref{eq:lammax}, and $1+\epsilon_3$ of the three zero-sum combinations, with $\epsilon_3=-3/(4\chi^2-1)$ exactly, so that
\begin{equation}
\langle W_{\rm stab}\rangle=\lambda_{\max}^N+3(1+\epsilon_3)^N+\dots ,
\label{eq:mps_periodic_trace}
\end{equation}
where the omitted terms decay as $2^{-N}$.  With $\epsilon_1\simeq9/4\chi^2$ and $\epsilon_3\simeq-3/4\chi^2$ the shifts of order $\chi^{-2}$ cancel in the sum, $\epsilon_1+3\epsilon_3=O(\chi^{-4})$, so for $N\ll\chi^2$ the distance from the Haar value closes as $N^2/\chi^4$~\cite{lami2025cmps}.  For $N\gtrsim\chi^2$ the zero-sum terms have decayed, $\langle W_{\rm stab}\rangle\simeq\lambda_{\max}^N$, and the $\chi^{-2}$ form starts to dominate (Fig.~\ref{fig:mps_openper}).

On the open chain the product is not traced but closed by the end vectors of Eq.~\eqref{eq:mps_ends_open}.  Collecting the end sites, where the bond dimension is below $\chi$, into a row vector $\langle a|$ and a column vector $|b\rangle$, and writing $|r_k\rangle$ and $\langle\ell_k|$ for the right and left eigenvectors of $\mathcal T$, with $\langle\ell_j|r_k\rangle=\delta_{jk}$, the $n$ bulk sites in between give
\begin{equation}
\langle W_{\rm stab}\rangle=\sum_k\lambda_k^{\,n}\,\langle a|r_k\rangle\langle\ell_k|b\rangle .
\label{eq:mps_open_weights}
\end{equation}
Each eigenvalue has a weight set by its overlaps with the ends, and crucially the ends have no overlap with the zero-sum eigenvectors.  This follows from a symmetry.  Relabelling every permutation $\sigma\to\sigma\pi$ with a fixed $\pi\in\mathcal P$ commutes with every site matrix and leaves the end vectors unchanged, while each zero-sum eigenvector changes sign under at least one such relabelling, so its overlaps with the ends equal minus themselves and vanish.

\begin{figure}[t]
\centering
\includegraphics{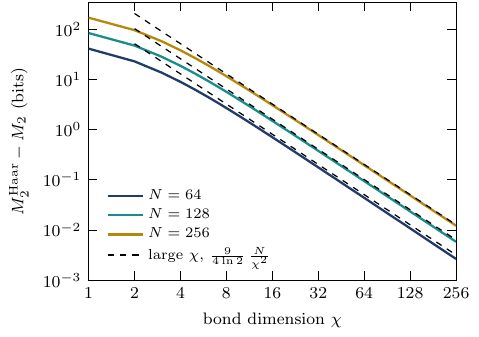}
\caption{Non-stabilizerness deficit $\delta M=M_2^{\rm Haar}-M_2$ of random MPS against bond dimension, from the exact product of averaged sites on the open chain (solid) for $N=64$, $128$ and $256$, and the large-$\chi$ form of Eq.~\eqref{eq:mps_deficit} (dashed).}
\label{fig:mps_gap}
\end{figure}

Of the four eigenvalues close to unity, the open chain therefore depends on $\lambda_{\max}$ alone.  The product of averaged sites, evaluated numerically, is well described by
\begin{equation}
\langle W_{\rm stab}\rangle\simeq4\,\lambda_{\max}^{\,N-N_0},\qquad
N_0=\log_2\chi+c(\chi) ,
\label{eq:mps_open}
\end{equation}
with $c$ between $3$ at small $\chi$ and $8/3$ at large $\chi$.  The prefactor $4$ is the weight $\langle a|r_{\max}\rangle\langle\ell_{\max}|b\rangle$ of $\lambda_{\max}$ in Eq.~\eqref{eq:mps_open_weights}, which at large $\chi$ counts one for each element of $\mathcal P$, the same count as the Haar floor $W_{\rm stab}\to4$.  Its corrections at finite $\chi$, together with the end sites that carry no factor of $\lambda_{\max}$, are absorbed into $N_0$.  The distance from the Haar value is then $(N-N_0)\log_2\lambda_{\max}$, the form of Eq.~\eqref{eq:mps_deficit} with $N-N_0$ in place of $N$ (Fig.~\ref{fig:mps_gap}).

\begin{figure*}[t]
\centering
\includegraphics{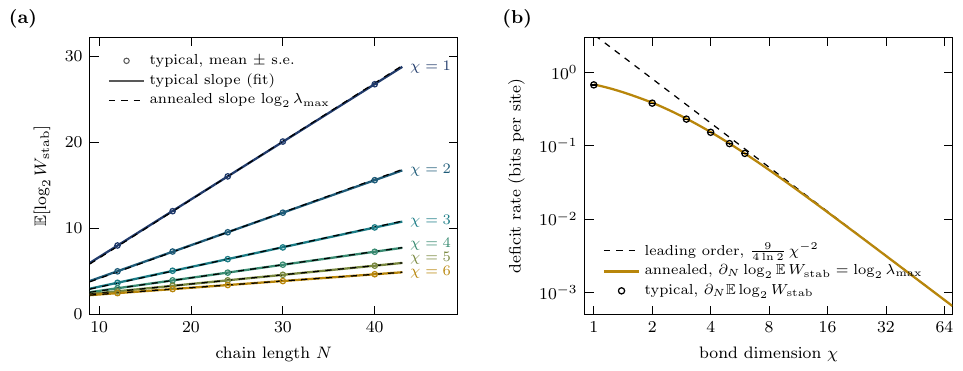}%
\caption{Annealed and typical non-stabilizerness deficit of random MPS, from the product state towards Haar. (a)~$\E[\log_2W_{\rm stab}]$ against chain length for $\chi=1,\dots,6$, from exact four-replica contractions of $500$ realizations at each $(\chi,N)$ (points, with standard errors smaller than the markers). Solid lines are linear fits over the five chain lengths shown, $12\le N\le40$, whose slopes are the typical deficit rates. Dashed lines have the annealed slope $\log_2\lambda_{\max}$ of the exact $24\times24$ transfer matrix, Eq.~\eqref{eq:mps_closed}.  (b)~The deficit rate per site against $\chi$, with bootstrap errors on the typical rates. The annealed curve is the exact rate continued in $\chi$.  Between $\chi=1$, the product-state value $\log_2\tfrac85$, and $\chi=2$, where the continuation has a pole, it is interpolated.  Dashed: the leading order $9/(4\ln2)\,\chi^{-2}$ of Eq.~\eqref{eq:lammax}, which the exact curve follows to within $10\%$ from $\chi=8$.  At smaller $\chi$ the expansion in $1/\chi^2$ converges slowly or not at all, and the exact eigenvalue of Eq.~\eqref{eq:lammax_cubic} is needed.}
\label{fig:mps_annealed_typical}
\end{figure*}

Lastly, in Figure~\ref{fig:mps_annealed_typical} we compare two rates of growth with $N$, which differ in the order of the logarithm and the average $\E$ over realizations of the random tensors.  The transfer matrix gives the average of the witness itself.  The tensors on different sites are independent, so the average of the product of sites is the product of the averaged sites, and $\langle W_{\rm stab}\rangle$ grows by $\lambda_{\max}$ per site.  The logarithm of this average grows at the annealed rate, $\partial_N\log_2\langle W_{\rm stab}\rangle=\log_2\lambda_{\max}$, shown by the dashed lines in panel~(a) and the curve in panel~(b).  The non-stabilizerness of a single realization is $M_2=N-\log_2W_{\rm stab}$, so the mean non-stabilizerness of the ensemble, $\E M_2=N-\E\log_2W_{\rm stab}$, contains the average of the logarithm, which the transfer matrix does not give. Its rate of growth, $\partial_N\E\log_2W_{\rm stab}$, is the typical rate.  To obtain it we draw a set of realizations at each $\chi$ and $N$, evaluate $W_{\rm stab}$ of each one by contracting its four-replica network, with no sampling over Pauli strings, and average $\log_2W_{\rm stab}$ over the set.  These averages are the points in panel~(a), and the slopes of the solid lines fitted to them are the typical rates shown in panel~(b).  Jensen's inequality gives $\E\log_2W_{\rm stab}\le\log_2\langle W_{\rm stab}\rangle$, so the mean non-stabilizerness is at least the annealed value $N-\log_2\langle W_{\rm stab}\rangle$, and the typical rate lies at or below the annealed one.  It does so by less than two percent, and from $\chi=5$ the two cannot be distinguished within the statistical error.  The transfer-matrix results of Sec.~\ref{sec:mps} therefore describe the non-stabilizerness of typical states, even at the smallest bond dimensions.

\section{\texorpdfstring{The growth law at $k=2$ and $k=4$}{The growth law at k=2 and k=4}}
\label{app:general_k}

The term-by-term derivation of Eq.~\eqref{eq:growth_law} at $k=4$ for the Pauli witness is Ref.~\cite{Heath2026}, App.~A: the channel split, the contraction rules for symmetric and directed connections that decide which label patterns survive the phase and ensemble averages, the cross fourth rule $\sum_O|\braket{\psi_a|O|\psi_b}|^4=\sum_O\braket{O}_a^2\braket{O}_b^2$ that fixes the same-pair term, and the $1/m$ audit that cancels the long cycles.  Those rules use two properties only: the insertion is a sum of $k$-fold Hermitian strings with $O^2=\openone$, and the components form an orbit of a group acting irreducibly on their sector.  Both hold for the three insertions of Table~\ref{tab:grid}.  Here we carry the law through at $k=2$, for the purity and the bilinears, and at $k=4$, for the Pauli witness, and note what changes with the string set.

The notation ($p_a$, $\|p\|_l$, $\mu_n$, $n_{\rm fix}$, $D_{\rm sec}$, $v=1/D_{\rm sec}$) is that of Sec.~\ref{sec:dial}, and $Q\equiv\sum_O\mu_2^2$ is the summed squared second moment.  We treat $\ket{\Psi_m}$ as normalized, accurate to $O(2^{-N})$ in the witness.

\subsection{The $k=2$ law}
\label{app:k2law}
At $k=2$ the witness is the second moment of $\braket{O}$ summed over the strings.  On a filtered string the phase average of $\braket{O}^2$ keeps three label patterns of Eq.~\eqref{eq:channels3},
\begin{equation}
\E_\varphi\braket{O}^2=\sum_ap_a^2X_a^2+\sum_{a\neq b}p_ap_bX_aX_b+\sum_{a\neq b}p_ap_b|X_{ab}|^2 ,
\label{eq:k2_patterns}
\end{equation}
$\sigma_{\rm diag}$ squared, the product of two diagonal correlators of different components, and $\sigma_{\rm off}$ through its squared overlaps.  Over the free ensemble the first term averages to $\|p\|_2^2\mu_2$, the second vanishes because $\mu_1=0$, and the third is $v$ for every pair by Eq.~\eqref{eq:schur_pair}, with $\sum_{a\neq b}p_ap_b=1-\|p\|_2^2$, so
\begin{equation}
\E\braket{O}^2=\|p\|_2^2\,\mu_2+\bigl(1-\|p\|_2^2\bigr)\,v ,
\label{eq:second_moment}
\end{equation}
with each component's diagonal second moment $\mu_2$ at weight $\|p\|_2^2$ and the flat value $v$ of Eq.~\eqref{eq:schur_pair} for every pair of distinct components, whatever the wavefunction class.  Summed over the strings this is the $k=2$ law, and with $\mu_2\to v$ it is the $k=2$ floor of Eq.~\eqref{eq:haarcount}.

For the entanglement witness the same law can be read off directly from the reduced states.  With $\rho_A=\sum_{ab}\lambda_a\bar\lambda_b\Tr_B\ket{\psi_a}\!\bra{\psi_b}$, the purity of the superposition is a contraction of the purity tensor,
\begin{align}
\Tr\rho_A^2&=\sum_{abcd}\lambda_a\bar\lambda_b\lambda_c\bar\lambda_d\,\mathcal T_{abcd},
\nonumber\\
\mathcal T_{abcd}&=\Tr\bigl[\Tr_B(\ket{\psi_a}\!\bra{\psi_b})\,
\Tr_B(\ket{\psi_c}\!\bra{\psi_d})\bigr],
\label{eq:purity_tensor}
\end{align}
whose entries are Hilbert--Schmidt inner products of reduced states. The diagonal entry $\mathcal T_{aaaa}=\Tr(\rho_a^A)^2$ is the purity of component $a$, its \emph{self-overlap}.  Two entries carry the \emph{cross-overlap} of different components $a\neq b$: the direct entry $\mathcal T_{aabb}=\Tr(\rho_a^A\rho_b^A)$, the inner product of their reduced states on $A$, and the swap entry $\mathcal T_{abba}=\Tr(\rho_a^{\bar A}\rho_b^{\bar A})$, the same inner product on $\bar A$.

The witness is $W_{\rm ent}=D_A\Tr\rho_A^2$.  The phase average of Eq.~\eqref{eq:purity_tensor} keeps the entries whose ket labels $\{a,c\}$ and bra labels $\{b,d\}$ agree: the self-overlaps at weight $p_a^2$ and, for each pair $a\neq b$, the two cross-overlaps at weight $p_ap_b$, and every other entry contains an unpaired component and averages to zero, so
\begin{equation}
\E\Tr\rho_A^2=\sum_ap_a^2\,\E\,\mathcal T_{aaaa}
+\sum_{a\neq b}p_ap_b\bigl(\E\,\mathcal T_{aabb}+\E\,\mathcal T_{abba}\bigr).
\label{eq:purity_split}
\end{equation}
Over the ensemble the self-overlap gives the witness of one component, $D_A\,\E\,\mathcal T_{aaaa}=\langle W(1)\rangle$.  The cross-overlaps factorise for independent components, and $\E\rho^A=\openone/D_A$ gives $\E\,\mathcal T_{aabb}=2^{-|A|}$ and $\E\,\mathcal T_{abba}=2^{-|\bar A|}$ for every class, so that $D_A(\E\,\mathcal T_{aabb}+\E\,\mathcal T_{abba})=1+D_A/D_{\bar A}\simeq W_{\rm Haar}$, the Haar purity~\cite{Page1993Aug} up to $O(1/D)$.  With $\sum_{a\neq b}p_ap_b=1-\|p\|_2^2$, Eq.~\eqref{eq:purity_split} is Eq.~\eqref{eq:k2_mean}.

\subsection{The floor}
\label{app:floor}
Equation~\eqref{eq:haarcount} is evaluated per string set.  For a \emph{complete} basis of the sector the fixed strings form an abelian group of order $n_{\rm fix}$, and the sector retains $D^2/n_{\rm fix}$ strings, each at $v=n_{\rm fix}/D$.  At $k=4$ the number of strings and $v^2$ then balance, $|\widetilde{\mathbb S}|\,v^2\simeq(D^2/n_{\rm fix})(n_{\rm fix}/D)^2=n_{\rm fix}$, so that $c=W_{\rm Haar}=[1+(k-1)!!]\,n_{\rm fix}$: $4$ for the unrestricted Pauli witness and $8$ in a definite-parity sector~\cite{Heath2026}.  At $k=2$ there is no such balance, and the floor depends on the string set.

For the purity's $D_A^2$ strings on $A$, $|\widetilde{\mathbb S}|\,v=(D_A^2-1)/D\simeq D_A/D_{\bar A}$ and $c=1+D_A/D_{\bar A}\le2$, equal to $2$ only at the half cut.  This floor is unchanged in a definite-parity sector.  The parity string is not supported on $A$, so $n_{\rm fix}=1$ still.  Of the strings on $A$, the parity-even half have $v=2/D$, while the parity-odd half map the sector onto its complement, where $\braket{\psi_a|O\,\Pi_{\rm sec}O|\psi_a}=0$, so that $|\widetilde{\mathbb S}|\,v$ is unchanged.

The $N(2N{-}1)$ Majorana bilinears contain no fixed string, so the floor is the filtered sum alone, and with polynomially many strings it is exponentially small, $W_{\rm Haar}=N(2N-1)/D$ on the full space [Eq.~\eqref{eq:ferm_floor}].  All the bilinears preserve the parity, so in a definite-parity sector $v$ and the floor double, to $2N(2N-1)/D$.  The exact Haar average $N(2N-1)/(D+1)$ on the full space is the subtracted background of Ref.~\cite{Sierant2026Jan}, and we have verified it on sampled Haar states at $N=3,4,5$ (means $1.67$, $1.62$ and $1.35$ against the exact $1.667$, $1.647$ and $1.364$).  Any statement $W_{\rm Haar}=1+(k-1)!!$ therefore carries a completeness hypothesis.  The sum rules of Ref.~\cite{Heath2026}, namely Parseval's identity $\sum_O\mu_2=\sum_Ov=D$, the sector count and the cross fourth rule, also presuppose a complete basis.  None of them holds for the bilinears, whose sums are evaluated directly in App.~\ref{app:ferm}.

\subsection{\texorpdfstring{The excess and the $b$ term}{The excess and the b term}}
\label{app:cumulants}
The diagonal channel $\Dch=\sum_ap_aX_a$ is a weighted sum of independent variables.  Cumulants add over the summands and are homogeneous of degree $n$, so $\kappa_n(\Dch)=\|p\|_n^n\,\kappa_n(X)$.  At second order a zero-mean variable has $\mu_2=\kappa_2$ and
\begin{equation}
\E[\Dch^2]=\|p\|_2^2\,\mu_2 ,
\label{eq:app_D2}
\end{equation}
which is a single cumulant.  At fourth order a product of two second cumulants appears as well,
\begin{equation}
\E[\Dch^4]=\|p\|_4^4\,\underbrace{(\mu_4-3\mu_2^2)}_{\kappa_4}+3\,\|p\|_2^4\,\mu_2^2 .
\label{eq:app_D4}
\end{equation}
The excess $\Delta W=a-c$ of Eq.~\eqref{eq:growth_law} is the mean witness of a single component over the floor.  At $k=2$, where Eq.~\eqref{eq:second_moment} summed over the strings is the whole law, it is
\begin{equation}
\Delta W=\sum_{O\in\widetilde{\mathbb S}}(\mu_2-v)\qquad(k=2),
\label{eq:app_dW2}
\end{equation}
diluted as $\|p\|_2^2$.  At $k=4$ the witness is the non-stabilizer witness, with the Pauli group as its string set, and the excess divides between the two norms.  The fourth cumulant of a string at the flat value is of order $D^{-3}$, which is negligible after the sum over strings, and
\begin{align}
\nonumber
\sum_{P\in\widetilde{\mathbb P}_N}\kappa_4&=a-n_{\rm fix}-3\widetilde Q \\ &
=a+2n_{\rm fix}-3Q\qquad(k=4),
\label{eq:app_dW4}
\end{align}
with $\widetilde Q=Q-n_{\rm fix}$ the sum of $\mu_2^2$ over the filtered Paulis and $Q=\sum_{P\in\mathbb P_N}\mu_2^2$ the sum over all of them, is diluted as $\|p\|_4^4$ by Eq.~\eqref{eq:app_D4}.  The $b$ term of Eq.~\eqref{eq:growth_law} is the coefficient of $\|p\|_2^4$, and at leading order three groups of terms contribute to it~\cite{Heath2026}.  The diagonal pair term of Eq.~\eqref{eq:app_D4}, summed over the filtered Paulis, gives $3\widetilde Q$.  The same-pair term of $\sigma_{\rm off}^4$, $\sum_{a\neq b}p_a^2p_b^2\,\E|X_{ab}|^4$, at the weight $\|p\|_2^4-\|p\|_4^4$, gives $3\alpha-3\sum v^2$, with $\alpha=\sum_P\E|X_{ab}|^4$.  The cross fourth rule $\sum_P|\braket{\psi_a|P|\psi_b}|^4=\sum_P\braket{P}_a^2\braket{P}_b^2$ of that reference gives $\alpha=Q$, so this term is also $3\widetilde Q$.  The mixed terms of $\sigma_{\rm diag}^2\sigma_{\rm off}^2$, in which a squared diagonal correlator multiplies a squared overlap, $\E[X_a^2|X_{ab}|^2]=\mu_2v$, give $-6\sum\mu_2v\simeq-6n_{\rm fix}$.

One further term is not reduced by the contraction rules, $\beta=\sum_{P\in\widetilde{\mathbb P}_N}\E[X_aX_b|X_{ab}|^2]$.  The Pauli symmetries of the free ensemble make the two-component correlations $\E[X_a(P)X_a(R)]$ vanish unless $PR$ is a fixed string, which gives the closed form~\cite{Heath2026}
\begin{equation}
\beta=\frac{n_{\rm fix}\,(Q-n_{\rm fix})}{D},
\label{eq:beta_closed}
\end{equation}
and it adds $12\beta$ to the coefficient of $\|p\|_2^4$~\cite{Heath2026}.  For every class here other than the computational-basis states $Q\ll D$, so $\beta$ is exponentially small.  For computational-basis components $Q=D$ and $\beta=1-2^{-N}$, a correction of relative order $2^{-N}$ to $b\simeq6\cdot2^N$ (App.~\ref{app:zbasis}).  We drop it throughout.  With $\widetilde Q=Q-n_{\rm fix}$ the three groups give $6\widetilde Q-6n_{\rm fix}$, that is
\begin{equation}
b=6\bigl(Q-2n_{\rm fix}\bigr)+O\bigl(n_{\rm fix}^22^{-N}\bigr),
\label{eq:b_Q}
\end{equation}
with the same remainder as Eq.~\eqref{eq:growth_law}, so the law needs no input beyond $Q$.  For a complete basis $\sum\mu_2v=\sum v^2=n_{\rm fix}$ over the filtered Paulis to the same order, so that, equivalently,
\begin{equation}
b=6\sum_{P\in\widetilde{\mathbb P}_N}(\mu_2-v)^2 ,
\label{eq:b_closed}
\end{equation}
the summed squared departure of the second moments from the flat value.  The coefficient of $\|p\|_4^4$ is then
\begin{equation}
a-(b+c)=\sum_{P\in\widetilde{\mathbb P}_N}\kappa_4-\frac b2=a-6Q+8n_{\rm fix},
\label{eq:app_m3coef}
\end{equation}
the fourth cumulant less $b/2$.  The terms of $b$ that enter at the weight $\|p\|_2^4-\|p\|_4^4$, the same-pair term of $\sigma_{\rm off}^4$ and $\beta$, are counted in $b$ but vanish at $m=1$, where $\sigma_{\rm off}$ is absent.  Any class whose second moments depart from the flat value has a finite $b$.  For Gaussian components $Q=4^N/\binom{2N}{N}\simeq\sqrt{\pi N}$ and $b$ grows as $6\sqrt{\pi N}$~\cite{Heath2026}, and for Haar single-site products $Q=(4/3)^N$ and $b$ grows exponentially (App.~\ref{app:products}).  For a class that matches Haar to second order, such as the stabilizer states, $\mu_2$ is flat at $1/(D_{\rm sec}{+}1)$, slightly below $v$, so $Q=2n_{\rm fix}$ up to $O(2^{-N})$ and $b$ vanishes within the remainder of Eq.~\eqref{eq:growth_law}: the stabilizer law has no $m^{-2}$ term.

\subsection{The two ratios}
\label{app:ratios}

At equal weights Eq.~\eqref{eq:growth_law} reads
\begin{equation}
\langle W(m)\rangle=c+\frac{b}{m^2}+\frac{a-(b+c)}{m^3},
\label{eq:app_growth}
\end{equation}
with $b$ present only at $k=4$.  The diagonal pair term and the same-pair term of $\sigma_{\rm off}^4$ each carry $3\widetilde Q$ of it, the first as $3\widetilde Q/m^2$ and the second as $3\widetilde Q(1/m^2-1/m^3)$, so that the two channels share $b$ about equally, up to the mixed terms of order $n_{\rm fix}$.  At $m=1$ there is no off-diagonal channel, its share vanishes, and the form returns
\begin{equation}
\langle W(1)\rangle=c+\Delta W=a ,
\label{eq:app_m1}
\end{equation}
as the definitions of $a$ and $\Delta W$ require, and for a complete basis the inputs are consistent with it: with $c=4n_{\rm fix}$, Eq.~\eqref{eq:app_m3coef} and Eq.~\eqref{eq:b_Q}, $c+[a-(b+c)]+b=4n_{\rm fix}+a-6Q+8n_{\rm fix}+6Q-12n_{\rm fix}=a$.  The second-moment fraction and the crossover both follow from this equation, and at $k=4$ they are different objects.

The second-moment fraction decides whether there is an excess at all. It is the different-component term over the same-component term of the diagonal channel, written at $k=4$,
\begin{equation}
q=\frac{\sum_O\E[X_a^2X_b^2]}{\sum_O\E[X_a^4]}=\frac{Q}{a}
\qquad(a\neq b) .
\label{eq:app_q}
\end{equation}
On the filtered strings a Haar component has $\mu_4=3\mu_2^2$ and $\kappa_4=0$, so it has no excess and no growth window.  Against the Pauli witness, with the fixed strings included, $q=2^{1-N}$ for stabilizer components, $\simeq4/N$ for Gaussian components~\cite{Heath2026}, and $\tfrac12$ for Haar.

The crossover measures how long the growth lasts.  It is the excess against the floor, Eq.~\eqref{eq:crossover}, with $\log_2m^\ast$ the window in doublings.  At $k=4$ the numerator is the full $m^{-3}$ coefficient $a-(b+c)$ of Eq.~\eqref{eq:app_growth}.

At $k=2$ the two coincide.  The diagonal channel has no product term [Eq.~\eqref{eq:app_D2}], so the only different-component term is the Schur-flattened pair and $Q=c$ identically.  Hence $q=c/a$, which for a component well above the floor is the orthogonality ratio $r=c/\Delta W$, and $m^\ast=1/r$ exactly.  For entanglement this reproduces Ref.~\cite{TypicalEntanglement}: with $r=e^{-c_\perp|A|}$ one has $m^\ast=e^{c_\perp|A|}$, so two-sided orthogonality and the length of the growth window are the same statement.

At $k=4$ the two separate, and the gap is the $b/m^2$ term.  $Q$ is now an independent number, and the two ratios agree only when $Q=O(c)$.  For stabilizers $Q\to2$ against $c=4$, so the two differ by the constant factor $(c/Q)^{1/3}=2^{1/3}$ ($q^{-1/3}=813$ against $m^\ast=645$ at $N=30$).  For Gaussian components $Q\simeq\sqrt{\pi N}$ grows and the two scale differently, $q^{-1/3}\simeq(N/4)^{1/3}$ against $m^\ast\simeq0.38\sqrt N$~\cite{Heath2026}.  The two terms exchange dominance at $m_2=[a-(b+c)]/b$.  The excess leads for $m<m_2$ and the $b$ term beyond it, so larger $m$ never exposes the $m^{-3}$ law, and a slope-$3$ window running to $m^\ast$ needs $m_2\gtrsim m^\ast$.  For random MPS $\Delta W\simeq4(\lambda_{\max}^{N-N_0}-1)$ is exponential in $N$, so the excess dwarfs the floor and, unless $b$ is comparably large, the slope-$3$ window is wide.  For Gaussians $a-(b+c)$ is a near-cancellation at accessible sizes and $m_2<m^\ast$ below $N=66$~\cite{Heath2026}, so the $b$ term dominates across the accessible range, and the non-stabilizerness of a Gaussian superposition closes onto its Haar value as $m^{-2}$ with no stage at slope $3$.

\section{The fermionic axis}
\label{app:ferm}

\subsection{The covariance purity}
\label{app:cov_purity}

The Majorana covariance matrix $M_{ij}=\braket{\mathrm{i}\gamma_i\gamma_j}$ ($i\neq j$) of Eq.~\eqref{eq:cov_def} is real and antisymmetric, and an orthogonal rotation of the Majoranas brings it to canonical form,
\begin{equation}
OMO^{\!\top}=\bigoplus_{\nu=1}^{N}
\begin{pmatrix}0&\varepsilon_\nu\\-\varepsilon_\nu&0\end{pmatrix},
\qquad \varepsilon_\nu\in[0,1],
\label{eq:eps_def}
\end{equation}
which defines the single-particle spectrum of Sec.~\ref{sec:defs}.  The trace $\Tr[M^{\!\top}\!M]=\sum_{i,j}M_{ij}^2$ is the same in this basis and in the original one.  Each $2\times2$ block contributes $2\varepsilon_\nu^2$, while in the Majorana basis the diagonal of $M$ vanishes and each of the $N(2N{-}1)=\binom{2N}{2}$ distinct bilinears appears twice, so
\begin{equation}
2\sum_{\nu=1}^N\varepsilon_\nu^2=\Tr[M^{\!\top}\!M]=2\sum_{i<j}\braket{\mathrm{i}\gamma_i\gamma_j}^2 .
\label{eq:trMM}
\end{equation}
Dividing by $2N$ gives the covariance purity of Eq.~\eqref{eq:wferm_def},
\begin{equation}
\langle\varepsilon^2\rangle\equiv\frac1N\sum_{\nu=1}^N\varepsilon_\nu^2
=\frac1N\sum_{i<j}\braket{\mathrm{i}\gamma_i\gamma_j}^2 ,
\label{eq:app_eps2}
\end{equation}
equal to one on a Gaussian state, where every $\varepsilon_\nu=1$. Multiplying by $N$ gives the fermionic witness of Eq.~\eqref{eq:sigferm_def},
\begin{equation}
W_{\rm ferm}=N\langle\varepsilon^2\rangle
=\sum_{i<j}\braket{\mathrm{i}\gamma_i\gamma_j}^2 ,
\label{eq:app_Wferm}
\end{equation}
a sum of the squared expectations of the bilinears, equal to $N$ on a Gaussian state.

The gap entropy $S_{\rm gap}=\sum_\nu h_2\bigl(\tfrac{1+\varepsilon_\nu}{2}\bigr)$, with $h_2$ the binary entropy, is a second function of the same spectrum~\cite{Bera2017,Nulty2020}.  $F_1$, $S_{\rm gap}$ and $G_2$ are three functions of the same data, the single-particle spectrum $\{\varepsilon_\nu\}$, so every run yields all three at once.  $S_{\rm gap}$ is a sum over the modes of a bounded entropy of each mode, and is at most $N$.  $G_2$ takes the logarithm after the average over the modes, and resolves how the witness falls with $m$ or $\chi$ down to the floor.  The pair $(S_{\rm gap},G_2)$ is the fermionic counterpart of the pair $(M_1,M_2)$, where $M_1$ is the stabilizer entropy of order one, the Shannon entropy of the Pauli spectrum~\cite{leone2022}.

\subsection{\texorpdfstring{The covariance purity at $k=2$}{The covariance purity at k=2}}
\label{app:step_ferm}
The witness of Eq.~\eqref{eq:app_Wferm} is a sum of the squares $\braket{B}^2$ over the bilinears $B=\mathrm{i}\gamma_i\gamma_j$, which are Hermitian with $B^2=\openone$, so the $k=2$ law of App.~\ref{app:k2law} applies with the $N(2N{-}1)$ bilinears as the string set.  Only the flat value $v$ is specific to them.  Gaussian states of a given fermion parity are an orbit of the parity-preserving Gaussian group, which acts irreducibly on that parity sector, of dimension $D/2$, so Schur's lemma gives $\E\rho_b=2\Pi/D$, with $\Pi$ the projector onto the sector.  A bilinear preserves the parity, so $B\ket{\psi_a}$ lies in the sector, and
\begin{equation}
\E_b|X_{ab}|^2=\frac2D\braket{\psi_a|B\,\Pi\,B|\psi_a}=\frac2D\equiv v ,
\end{equation}
the same on every bilinear and for every $\psi_a$.  For components that are not confined to a parity sector, such as stabilizer states and single-site products, the same argument on the full space gives $v=1/D$.  The floor is $c=W_{\rm Haar}=N(2N{-}1)v$, which is $2N(2N{-}1)/D$ in a parity sector and $N(2N{-}1)/D$ on the full space.  On the full space this is the Haar value of the witness.  Averaged over Haar states the expectations are flat over the Pauli group, so every bilinear has $\E_{\rm Haar}\braket{\mathrm{i}\gamma_i\gamma_j}^2=1/(D{+}1)$ [equivalently $\E_{\rm Haar}\Tr[M^{\!\top}\!M]=2N(2N{-}1)/(D{+}1)$, Ref.~\cite{Haug2026}], and the bilinears sum to $\E_{\rm Haar}W_{\rm ferm}=N(2N{-}1)/(D{+}1)\simeq N(2N{-}1)/D$, Eq.~\eqref{eq:ferm_floor}.  For Gaussian components in one parity sector $a=N$ and $b=0$, and the law is therefore Eq.~\eqref{eq:ferm_mdial},
\begin{equation}
\langle W_{\rm ferm}(m)\rangle=\|p\|_2^2\,N+2\bigl(1-\|p\|_2^2\bigr)\frac{N(2N{-}1)}{D} .
\label{eq:app_ferm_law}
\end{equation}

\subsection{Slater determinants at fixed filling}
\label{app:slater}

For components of fixed particle number $n$ the witness of Eq.~\eqref{eq:app_Wferm} is set by the one-body correlation matrix.  The covariance matrix $M$ is a rotation of the generalised one-particle density matrix. With fermion operators $f_j=(\gamma_{2j-1}+\mathrm{i}\gamma_{2j})/2$, collect the $2N$ operators into $\Phi=(f_1,\dots,f_N,f_1^\dagger,\dots,f_N^\dagger)^{\top}=V\gamma$, where $U=\sqrt2\,V$ is unitary.  Since $\braket{\gamma_a\gamma_b}=\delta_{ab}-\mathrm{i}M_{ab}$,
\begin{equation}
R\equiv\braket{\Phi^{*}\Phi^{\top}}
=\begin{pmatrix}C&K^\dagger\\K&\openone-C^{\top}\end{pmatrix}
=\tfrac12\,U^{*}\bigl(\openone-\mathrm{i}M\bigr)U^{\top},
\label{eq:R_of_M}
\end{equation}
with $C_{ij}=\braket{f_i^\dagger f_j}$ the one-body correlation matrix and $K_{ij}=\braket{f_if_j}$ the anomalous correlations.  The eigenvalues of $\mathrm{i}M$ are $\pm\varepsilon_\nu$, so those of $\openone-2R$ are $\pm\varepsilon_\nu$ as well.  At fixed particle number $K=0$, $R$ has the eigenvalues $c_\nu$ of $C$ and $1-c_\nu$ of $\openone-C^{\top}$, with $\sum_\nu c_\nu=n$, and so $\varepsilon_\nu=|1-2c_\nu|$.  Hence
\begin{equation}
\langle\varepsilon^2\rangle=\frac1N\sum_\nu(1-2c_\nu)^2
=1-\frac4N\bigl(n-\Tr C^2\bigr).
\label{eq:eps2_C}
\end{equation}
The quantity to average is therefore the one-body purity $\Tr C^2=\sum_{ij}|C_{ij}|^2$.  For $\ket{\Psi_m}=\sum_a\lambda_a\ket{\psi_a}$ the correlation matrix is $C_{ij}=\sum_{ab}\bar\lambda_a\lambda_b\braket{\psi_a|f_i^\dagger f_j|\psi_b}$, and the phase average keeps
\begin{align}
\E_\varphi\Tr C^2={}&\underbrace{\sum_ap_a^2\Tr C_a^2}_{\rm (i)}
+\underbrace{\sum_{a\neq b}p_ap_b\Tr\bigl(C_aC_b\bigr)}_{\rm (ii)}\notag\\
&+\underbrace{\sum_{a\neq b}p_ap_b\sum_{ij}\bigl|\braket{\psi_a|f_i^\dagger f_j|\psi_b}\bigr|^2}_{\rm (iii)} ,
\label{eq:slater_split}
\end{align}
the same three label patterns as in Eq.~\eqref{eq:k2_patterns}: (i)~the diagonal term, (ii)~the product of two diagonal channels, and (iii)~the squared off-diagonal overlaps.  A Slater determinant has $C_a$ a rank-$n$ projector, so term~(i) has $\Tr C_a^2=n$.  The Slater determinants of $n$ particles are an orbit of $U(N)$, which acts irreducibly on the $n$-particle sector of dimension $D_n=\binom Nn$, so Schur's lemma gives $\E\ket{\psi_b}\!\bra{\psi_b}=\Pi_n/D_n$ and hence $\E C_b=(n/N)\openone$. For independent components term~(ii) is then $\E\Tr(C_aC_b)=\Tr\bigl(\E C_a\,\E C_b\bigr)=n^2/N$.  It survives because the mean correlations $\E C_b$ do not vanish at fixed filling.  In term~(iii) component $b$ enters only through its projector, and since $f_j^\dagger f_i$ conserves the particle number, $\Pi_n$ acts on $f_j^\dagger f_i\ket{\psi_a}$ as the identity, so
\begin{align} \nonumber
\E_b\sum_{ij}\bigl|\braket{\psi_a|f_i^\dagger f_j|\psi_b}\bigr|^2
& =\frac1{D_n}\sum_{ij}\braket{\psi_a|f_i^\dagger f_jf_j^\dagger f_i|\psi_a} \\ &
=\frac{n(N-n+1)}{D_n} ,
\end{align}
using $f_jf_j^\dagger=1-f_j^\dagger f_j$ and $\sum_{i\neq j}\braket{f_i^\dagger f_if_j^\dagger f_j}=n^2-n$. Term~(iii) is exponentially small at fixed filling.  Hence
\begin{equation}
\E\Tr C^2=\|p\|_2^2\,n+\bigl(1-\|p\|_2^2\bigr)\frac{n^2}{N},
\end{equation}
and Eq.~\eqref{eq:eps2_C} gives
\begin{equation}
\E\langle\varepsilon^2\rangle=\|p\|_2^2+\bigl(1-\|p\|_2^2\bigr)
\Bigl(1-\frac{2n}{N}\Bigr)^{\!2}
\label{eq:app_filling_eps}
\end{equation}
for every weight vector $p$, up to corrections of order $1/D_n$ from term~(iii) and the normalization.  This is the dilution form of Eq.~\eqref{eq:app_ferm_law}, with the value one of a Gaussian state and a floor set by the filling.  The floor differs from the $2(2N{-}1)/D$ of App.~\ref{app:step_ferm} because term~(ii), which vanishes there, survives here: the ensemble mean of each on-site bilinear, $2n/N-1$, is not zero.  At half filling the floor vanishes to this order. In terms of $F_1=N(1-\langle\varepsilon^2\rangle)$, the same result is Eq.~\eqref{eq:faf_filling} (App.~\ref{app:linlog}), which reduces to $F_1=N(1-\|p\|_2^2)$ at half filling.

\subsection{Linear and logarithmic measures}
\label{app:linlog}

A \emph{linear} measure is a multiple of $1-W/W^{\rm free}$, and $F_1=N-W_{\rm ferm}$ is the linear measure of the fermionic witness.  This appendix gives its laws and the reason the axes of the resource volume are logarithmic.  For Gaussian components Eq.~\eqref{eq:ferm_mdial} gives $\E F_1(m)=N(1-\|p\|_2^2)\bigl[1-2(2N{-}1)/D\bigr]$, and for Slater determinants with $n$ particles Eq.~\eqref{eq:slater_mdial} gives
\begin{equation}
\E F_1(m)=4\bigl(1-\|p\|_2^2\bigr)\,\frac{n(N-n)}{N},
\label{eq:faf_filling}
\end{equation}
which at half filling agrees with the Gaussian result up to exponentially small corrections.  The averages of Sec.~\ref{sec:dial} are taken at fixed weights, so random weights enter only through $\E\|p\|_2^2$.  For normally distributed complex coefficients the weights follow the symmetric Dirichlet profile of Ref.~\cite{TypicalEntanglement}, with $\E\|p\|_2^2=2/(m{+}1)$ and $\E\|p\|_4^4=24/[(m{+}1)(m{+}2)(m{+}3)]$, at which Eq.~\eqref{eq:faf_filling} is the result of Ref.~\cite{swietek2026onebody}; Slater-determinant numerics to $N=40$ confirm it with no free parameter [Fig.~\ref{fig:third}(a)].

Figure~\ref{fig:third}(a) shows $F_1$ closing on its maximum after polynomially many components while $G_2$ in Fig.~\ref{fig:third}(b) is still climbing, and the same contrast holds for every witness of Table~\ref{tab:grid}.  Because the witness falls from its free value in proportion to $\|p\|_k^k$, a power of $m$ independent of $N$, while the Haar floor lies exponentially far below the free value, a linear measure comes within a fraction of order $m^{1-k}$ of its maximum after polynomially many components, whereas the logarithm of the witness climbs at $(k-1)\log_2m$ through an extensive range and reaches the Haar value only at the exponentially large crossover $m^\ast$.  For stabilizer components between $m=2$ and $m^\ast$, for example, $M_2$ climbs through $N-5$ bits while $1-W_{\rm stab}/2^N$ moves only from $0.875$ to within $2^{-N}$ of one.

At fixed $N$ the logarithmic and the linear measure of one witness are monotone functions of one another and carry the same information.  They differ in how finely they resolve the approach to typicality, and in monotonicity: $M_\alpha$ is a monotone of non-stabilizerness only for $\alpha\ge2$~\cite{leone2024,haug2023}.  The covariance-based measures of Ref.~\cite{Sierant2026Jan} saturate in the same way, so the fermionic axis needs, like the other two, the logarithm of a global witness, which $G_2$ provides.

\subsection{The Gaussian rank}
\label{app:grank}
$G_2$ measures how far the single-particle spectrum falls below the value $\varepsilon_\nu=1$ of a Gaussian state and is not itself a simulation cost.  The Gaussian rank $R_{\rm G}$ (or extent $\xi_{\rm G}$)~\cite{DiasQuantum2024} is defined through a minimisation over all decompositions, and its computable surrogate, the natural-orbital participation entropy $M^{[0]}_{\rm NO}\ge\log_2R_{\rm G}$ of Ref.~\cite{Tarabunga2026cov}, bounds it from above and can be exponentially loose.  Along the Gaussian flows the superposition is itself a decomposition into $m$ Gaussian terms, so Eq.~\eqref{eq:rank_track} gives $R_{\rm G}\le m\simeq2^{\langle G_2\rangle}$, and whether the construction is close to optimal, $R_{\rm G}\simeq m$, is open.  Equation~\eqref{eq:rank_track} holds for the ensemble and does not bound the rank of an individual state from below: the GHZ state of Sec.~\ref{sec:ghz} is covariance-free, with $G_2$ at its ceiling, and has $R_{\rm G}=2$, and the half-filled maximally antiflat states of Ref.~\cite{Gupta2026} sit at the same ceiling with Gaussian ranks from $2$ upwards.  More generally, the $F_1$ of an equal-weight superposition of two configurations at Hamming distance $d\neq2$ equals $d$, so the one-body spectrum cannot bound the Gaussian rank from below.  This construction gives a partial answer, for superpositions of random Gaussian states, to the question raised in Ref.~\cite{Sierant2026Jan} of how the computable and the optimisation-based measures are related.  The monotonicity of $G_2$ is discussed in Sec.~\ref{sec:outlook}.

\subsection{Fermionic non-Gaussianity of a stabilizer state}
\label{app:stab_faf}
The values of $F_1$ and $G_2$ on a stabilizer state reduce to a counting statement. Under Jordan--Wigner each bilinear $\mathrm{i}\gamma_i\gamma_j$ is a Hermitian Pauli $P_{ij}$ (a $Z$-string capped by an $X$ or $Y$).  A stabilizer state $\ket\psi$ with group $\mathcal S$ (order $2^N$) has $\bra\psi P\ket\psi=\pm1$ if $\pm P\in\mathcal S$ and $0$ otherwise, so
\begin{equation}
M_{ij}=\begin{cases}\pm1, & P_{ij}\in\pm\mathcal S,\\[2pt]
0, & \text{otherwise.}\end{cases}
\label{eq:stab_M}
\end{equation}
There are $\binom{2N}{2}=N(2N{-}1)$ bilinears among the $4^N$ Paulis, and for a uniformly random stabilizer state a fixed nonidentity Pauli lies in $\mathcal S$ with probability $(2^N{-}1)/(4^N{-}1)\approx2^{-N}$.  The expected number of bilinears in the group is therefore $N(2N{-}1)\,2^{-N}$, which also bounds the probability that there is at least one.  With probability at least $1-N(2N{-}1)\,2^{-N}$ there is none, and so overwhelmingly $M=0$ and every covariance eigenvalue $\varepsilon_\nu=0$, and
\begin{equation}
\begin{aligned}
&F_1=N,\qquad W_{\rm ferm}=0,\\
&G_2=\log_2\tfrac{D+2N{-}1}{2N{-}1}\approx N-\log_2 2N,
\end{aligned}
\end{equation}
the ceiling Eq.~\eqref{eq:G_ceiling}.  The ceiling is $N$ minus the logarithm of the Haar floor, and the floor is polynomial in $N$ because there are only $N(2N{-}1)$ bilinears.  The exceptions at the other extreme are the \emph{Gaussian stabilizer states}, whose group is generated by $N$ bilinears, such as $\ket{0}^{\otimes N}$, stabilized by $Z_x=-\mathrm{i}\gamma_{2x-1}\gamma_{2x}$.  Each generator puts a $\pm1$ in $M$ on its two Majoranas, so every row and column of $M$ has a single nonzero entry $\pm1$ and $M^{\top}M=\openone$, the condition for a pure Gaussian state.  Then every $\varepsilon_\nu=1$, $F_1=0$ and $W_{\rm ferm}=N$.  A random stabilizer state is Gaussian with probability below the bound above.

\section{Product-state superpositions}
\label{app:products}

Single-site product states carry no entanglement but generally carry non-stabilizerness.  Whether a class of product components meets the condition of a small ratio $r=W_{\rm Haar}/(\Delta W-b)$ for the non-stabilizer witness [Eq.~\eqref{eq:crossover}] depends on the single-site states.  Haar product components meet it for the non-stabilizer witness $W_{\rm stab}=\sum_P\braket{P}^4$, while $T$-state products and computational-basis states do not.  We work through the three cases below.

The floor and the coefficient $b$ take the same form in all three. Each class is an orbit of a group that acts irreducibly on the full space, so Schur's lemma gives the average component $\E\ket{\psi}\!\bra{\psi}=\openone/2^N$.  The squared overlap of two independent components through a Pauli string then averages to the flat value [Eq.~\eqref{eq:schur_pair}, Fig.~\ref{fig:schur}]
\begin{equation*}
\E_b\bigl|\bra{\psi_a}P\ket{\psi_b}\bigr|^2
=\bra{\psi_a}P\,\frac{\openone}{2^N}\,P\ket{\psi_a}=2^{-N}\equiv v
\end{equation*}
on every string, and the floor is $W_{\rm Haar}=1+3(4^N-1)\,4^{-N}\simeq4$.  With the identity as the one fixed string, Eq.~\eqref{eq:b_Q} gives $b=6(Q-2)$ with $Q=\sum_P\mu_2^2$.  The group is the local unitaries for Haar products, the single-site Clifford group for $T$-state products and the Pauli group for computational-basis states.  The three classes therefore share $v$ and the floor, and differ in $Q$ and in the excess $\Delta W$.

For entanglement the three classes behave alike.  The components are products, so $s_2=0$, and the reduced states of two independent components overlap on average as $2^{-|A|}$, the maximal orthogonality rate $c_\perp=\ln2$.  The $k=2$ law then gives $S_2(m)\simeq\log_2m$, with the full window $m^\ast=2^{|A|}$.

\subsection{Haar product components: orthogonal for the non-stabilizer witness}
\label{app:haarprod}
Let each component be a product $\ket{\psi}=\bigotimes_x\ket{\phi_x}$ of independent Haar single-site states. Each site is described by its Bloch vector $\vec r_x$, uniform on the unit sphere, with $\braket{X_x},\braket{Y_x},\braket{Z_x}$ its three components.  For $P_x\neq\openone$ the uniform measure gives
\begin{equation*}
\E\braket{P_x}^2=\tfrac13,\qquad \E\braket{P_x}^4=\tfrac15 ,
\end{equation*}
and a Pauli string $P$ of weight $|P|$, the number of its nontrivial factors, has $\braket{P}=\prod_{x\in P}\braket{P_x}$, so its diagonal moments are $\mu_2=(1/3)^{|P|}$ and $\mu_4=(1/5)^{|P|}$. Summing over the $4^N$ strings site by site, with one identity and three Paulis per site,
\begin{equation}
\begin{aligned}
\langle W_{\rm stab}(1)\rangle&=\sum_P\mu_4=\bigl(1+3\cdot\tfrac15\bigr)^N=\Bigl(\tfrac85\Bigr)^{\!N},\\
Q&=\sum_P\mu_2^2=\bigl(1+3\cdot\tfrac19\bigr)^N=\Bigl(\tfrac43\Bigr)^{\!N},
\end{aligned}
\label{eq:prod_inputs}
\end{equation}
where $\langle W_{\rm stab}(1)\rangle$ is averaged over the components.  At the level of this average a single component has $M_2(1)\simeq\log_2\bigl[2^N/(8/5)^N\bigr]=N\log_2\tfrac54\approx0.32N$ at $S_2(1)=0$.

The excess is $\Delta W=\langle W_{\rm stab}(1)\rangle-4\approx(8/5)^N$, and the fourth cumulants $\kappa_4=\mu_4-3\mu_2^2=5^{-|P|}-3\cdot9^{-|P|}$ summed over the nonidentity strings give
\begin{equation*}
\sum_{P\in\widetilde{\mathbb P}_N}\kappa_4=\Bigl[\Bigl(\tfrac85\Bigr)^{\!N}-1\Bigr]
-3\Bigl[\Bigl(\tfrac43\Bigr)^{\!N}-1\Bigr]
\approx\Bigl(\tfrac85\Bigr)^{\!N}.
\end{equation*}
With $b=6(4/3)^N-12$ and $\Delta W-b=(8/5)^N-6(4/3)^N+8$, the equal-weight law of Eq.~\eqref{eq:app_growth} becomes
\begin{equation}
\langle W_{\rm stab}(m)\rangle=4+\frac{6\bigl(\tfrac43\bigr)^N-12}{m^2}
+\frac{\bigl(\tfrac85\bigr)^N-6\bigl(\tfrac43\bigr)^N+8}{m^3}.
\label{eq:prod_law}
\end{equation}

For large $N$ the $m^{-3}$ term of Eq.~\eqref{eq:prod_law}, carried by the fourth cumulants, dominates, and the non-stabilizerness climbs at slope $3$ from $(0,\,0.32N)$ on the plane.  The $m^{-2}$ term takes over only at $m_2\simeq\Delta W/b\sim(6/5)^N/6$, close to the Haar value, after which the flow bends to slope $2$.  This slope-$2$ stage is the residual decay of the $b$ term near the maximum, and it vanishes on the log scale as $N\to\infty$, like every second-moment effect in this paper.

For the fermionic witness each Majorana bilinear is a Pauli string, and its Haar average factorises over sites with $\E\braket{\sigma}^2=1/3$ for each non-identity factor.  The $N$ on-site bilinears are $\pm Z_x$, and the four bilinears joining sites $x<y$ carry $n=y-x+1$ non-identity factors, so that, up to corrections of order $N3^{-N}$,
\begin{equation}
\langle W_{\rm ferm}(1)\rangle=\frac N3+4\sum_{n=2}^{N}\frac{N-n+1}{3^{n}}=N-1 .
\label{eq:haarprod_ferm}
\end{equation}

\subsection{\texorpdfstring{$T$-state product components: not orthogonal for the non-stabilizer witness}{T-state product components: not orthogonal for the non-stabilizer witness}}
\label{app:tframe}
In a $T$-state product each site carries the single-qubit $T$-type magic state of Ref.~\cite{Bravyi2005Feb}, the state of maximal single-qubit non-stabilizerness, with Bloch vector $(1,1,1)/\sqrt3$, rotated by an independent random single-qubit Clifford.  The Cliffords take the Bloch vector to the eight directions $(\pm1,\pm1,\pm1)/\sqrt3$ with equal weight, so every expectation value has a fixed magnitude and a random sign, $\braket{P}=\pm3^{-|P|/2}$, and $\mu_2=3^{-|P|}$.  Summing site by site,
\begin{align*}
Q&=\sum_P\mu_2^2=\bigl(1+3\cdot\tfrac19\bigr)^N=\Bigl(\tfrac43\Bigr)^{\!N},\\
\langle W_{\rm stab}(1)\rangle&=\sum_P\braket{P}^4=Q ,
\end{align*}
exactly and state by state, so a single component has $M_2(1)=N\log_2\tfrac32$, the largest non-stabilizerness a product state can carry. On every nonidentity string the fourth cumulant of a fixed-magnitude random sign is $\mu_4-3\mu_2^2=-2\mu_2^2$, so $\sum\kappa_4=-2(Q-1)$ and the $m^{-3}$ coefficient $a-(b+c)=8-5Q$ are both negative.  The $b$ term therefore dominates from the first added component, and there is no slope-$3$ window at all.  With $a=Q$, $b=6Q-12$ and $a-(b+c)=8-5Q$ the equal-weight law becomes $\langle W_{\rm stab}(m)\rangle=4+(6Q-12)/m^2+(8-5Q)/m^3$, and for $m\gg1$
\begin{equation}
M_2(m)\approx N\log_2\tfrac32+2\log_2m-\log_26 ,
\label{eq:tframe_law}
\end{equation}
a climb of slope two. With $S_2=\log_2m$ this flow runs $\log_26$ bits below the line $M_2=N\log_2\tfrac32+2S_2$.  The Haar products of App.~\ref{app:haarprod} start lower and climb at slope $3$, and they reach the Haar value before they cross this line.  The line itself reaches the Haar value only at extensive $S_2\approx0.21N$.

\subsection{Computational-basis components: not orthogonal for the non-stabilizer witness}
\label{app:zbasis}
Let $\ket{\Psi_m}=\sum_a\lambda_a\ket{z_a}$ on $m$ distinct bitstrings, $\lambda_a=e^{i\varphi_a}\sqrt{p_a}$.  Every component is a stabilizer state and a $\pm1$ eigenstate of the same $2^N$ $Z$-strings, so for random bitstrings $\mu_2=1$ on these strings and $\mu_2=0$ on all others, far from the flat value $v=2^{-N}$.  Then $Q=2^N$, $b=6(2^N-2)$ and the $m^{-3}$ coefficient $a-(b+c)=8-5\cdot2^N$ is negative, and at equal weights
\begin{equation}
M_2(m)=2\log_2m-\log_2\!\Bigl(6-\tfrac5m\Bigr),
\label{eq:aligned_law}
\end{equation}
a climb of slope two, exact when the pair sums $z_a\oplus z_b$ are all distinct~\cite{Heath2026}, which random bitstrings satisfy with probability at least about $1-m^4/2^{N+3}$.  For general weights the same terms give $M_2=-\log_2\bigl[6\|p\|_2^4-5\|p\|_4^4\bigr]$, which Ref.~\cite{ChuKharel2026} obtained independently by averaging over local rephasings of the qubits rather than over the phases of the components.

For entanglement the computational-basis states are the exact case of the statement at the start of this appendix.  The restrictions of the components to $A$ and $B$ are generically distinct, so $\rho_A$ is exactly diagonal and $S_2=\log_2m$ exactly.  On the non-stabilizerness--entanglement plane [Fig.~\ref{fig:faces}(a)] this family traces the slope-two line $M_2=2S_2-\log_26$ at large $m$.

The fermionic witness depends on the same superposition only through its covariance matrix, $W_{\rm ferm}=\sum_{i<j}\braket{\mathrm{i}\gamma_i\gamma_j}^2$ [Eq.~\eqref{eq:app_Wferm}].  Under Jordan--Wigner each Majorana flips one site, so a bilinear flips either no site or exactly two.  The $N$ on-site bilinears $\mathrm{i}\gamma_{2x-1}\gamma_{2x}=-Z_x$ flip none. They are diagonal in the basis, with $\braket{Z_x}=\sum_ap_as^a_x$ for the signs $s^a_x=\pm1$ that the bitstrings carry on site $x$.  Every other bilinear flips a pair of sites $x<y$, and it connects $\ket{z_a}$ to $\ket{z_b}$ only when the two bitstrings differ on exactly these two sites. For such a pair the four bilinears joining $x$ and $y$ have squared expectation values summing to $8p_ap_b$, whatever the phases.  Hence
\begin{equation}
W_{\rm ferm}=\sum_x\braket{Z_x}^2
+8\!\!\sum_{d(z_a,z_b)=2}\!\!p_ap_b ,
\label{eq:zb_ferm}
\end{equation}
where the second sum runs over the pairs of bitstrings at Hamming distance two.  The equation is exact when no two such pairs differ on the same two sites, and holds on average over the phases otherwise.

For random bitstrings a given pair is at Hamming distance two with probability $N(N{-}1)/2^{N+1}$, so for $mN\ll2^{N/2}$ no such pair occurs and only the site magnetisations remain.  Their mean square is $\E\braket{Z_x}^2=\|p\|_2^2$, so $\langle W_{\rm ferm}\rangle=N\|p\|_2^2$, and at equal weights $G_2=\log_2m$, the same slope-one climb as for Gaussian components.  For bitstrings with a single occupied site, on the other hand, every pair is at Hamming distance two, and Eq.~\eqref{eq:zb_ferm} gives $\braket{\varepsilon^2}=1$ for every weight vector.  The superposition is then a one-particle Slater determinant, a Gaussian state, with $G_2=0$. At the other extreme, a balanced set, in which every site is occupied in exactly half of the bitstrings, has $\braket{Z_x}=0$ at every site.  If it also has no pair at Hamming distance two, $W_{\rm ferm}=0$ and $G_2$ sits at its ceiling $G_2^{\rm stab}$ for every $m$.  The $m=2$ member is the phased GHZ pair of Sec.~\ref{sec:ghz}, and the balanced sets with no pair at Hamming distance two are, at fixed filling, the block and cyclic-orbit states of Ref.~\cite{Gupta2026}, which classifies their fillings.

\end{document}